\documentclass{article}
\usepackage{iclr2027_conference,times}
\usepackage[T1]{fontenc}
\usepackage{amsmath,amssymb,graphicx,booktabs,hyperref,url}
\hypersetup{hypertexnames=false}
\usepackage{wrapfig}
\usepackage{algorithm,algpseudocode}

\usepackage{multirow}
\usepackage{makecell}
\usepackage{colortbl}
\usepackage{capt-of}

\newcommand{\corref}{%
  \textsuperscript{\hyperlink{corr-authors}{$\dagger$}}%
}

\definecolor{bestgreen}{HTML}{B7D7A8}
\definecolor{secondgreen}{HTML}{E2F0D9}
\definecolor{bamboogreen}{HTML}{5B8C51}
\newcommand{\best}[1]{\cellcolor{bestgreen}\textbf{#1}}
\newcommand{\second}[1]{\cellcolor{secondgreen}#1}

\newcommand{\method}{BambooSR}

\title{
\vspace{-0.6em}
\rule{\linewidth}{2.2pt}
\vspace{0.35em}
{\normalfont\bfseries
\textcolor{bamboogreen}{BambooSR}: Super-Resolving Dark Matter Detection with
Physics-Aware Implicit Neural Representation
}
\vspace{0.35em}
\rule{\linewidth}{0.6pt}
\vspace{-0.55em}
}

\author{
\textbf{
Xiaoyan Fan\textsuperscript{1},
Lin Gu\textsuperscript{2},
Youhui Yun\textsuperscript{3},
Chencheng Han\textsuperscript{3},
Xun Chen\textsuperscript{3},
Jiamin Wang\textsuperscript{3}
}
\\
\textbf{
Xu Wang\textsuperscript{3},
Shibo Zhang\textsuperscript{3},
Yuhan Xie\textsuperscript{3},
Shuhong Liu\textsuperscript{4}\corref,
Ning Zhou\textsuperscript{3}\corref,
Ziteng Cui\textsuperscript{1}\corref
}
\\[0.55em]
{\normalfont\small
\begin{minipage}{0.94\textwidth}
\centering
\textsuperscript{1}The Hong Kong University of Science and Technology (Guangzhou)
\\[0.15em]
\textsuperscript{2}Tohoku University
\qquad
\textsuperscript{3}Shanghai Jiao Tong University
\qquad
\textsuperscript{4}The University of Tokyo
\\[0.25em]
\end{minipage}
}
}

\iclrfinalcopy
\begin{document}
\maketitle
\begingroup
\renewcommand{\thefootnote}{}
\footnotetext{%
\hypertarget{corr-authors}{}%
\textsuperscript{$\dagger$}Corresponding authors
}
\endgroup
\fancyhead{}
\renewcommand{\headrulewidth}{0pt}

\begin{abstract}
Dark matter direct-detection experiments reconstruct rare particle interactions from faint optical signals. In the PandaX-4T detector, the transverse position of an interaction is encoded in a secondary-scintillation (S2) light pattern that is sparsely and irregularly sampled by 169 top-array photomultiplier tubes, with inactive channels and incomplete coverage further degrading reconstruction near the detector wall. We introduce \textbf{BambooSR}, which formulates this readout as a continuous-field super-resolution problem. Rather than mapping sensor counts directly to a position, BambooSR reconstructs an event-conditioned light field over the readout plane, guided by physics priors on direct propagation and boundary reflection, and integrates it over finite sensor footprints to produce readouts on a denser virtual layout, including responses at non-operational sensors. To enable supervised training and evaluation, we construct the first signal super-resolution benchmark for a large liquid-xenon time-projection chamber, comprising 112,890 paired low- and high-resolution readouts from photon-level simulation, together with 5,583 real PandaX-4T Run~2 wall events for downstream evaluation. BambooSR outperforms implicit neural representation and geometric baselines, with the largest gains near the detector wall and around the inactive sensor. On real PandaX-4T wall events, BambooSR improves
calibrated position-reconstruction resolution by 39.6\%. We plan to release the code and dataset.
\end{abstract}

\begin{figure}[H]
    \centering
    \includegraphics[width=0.90\linewidth]{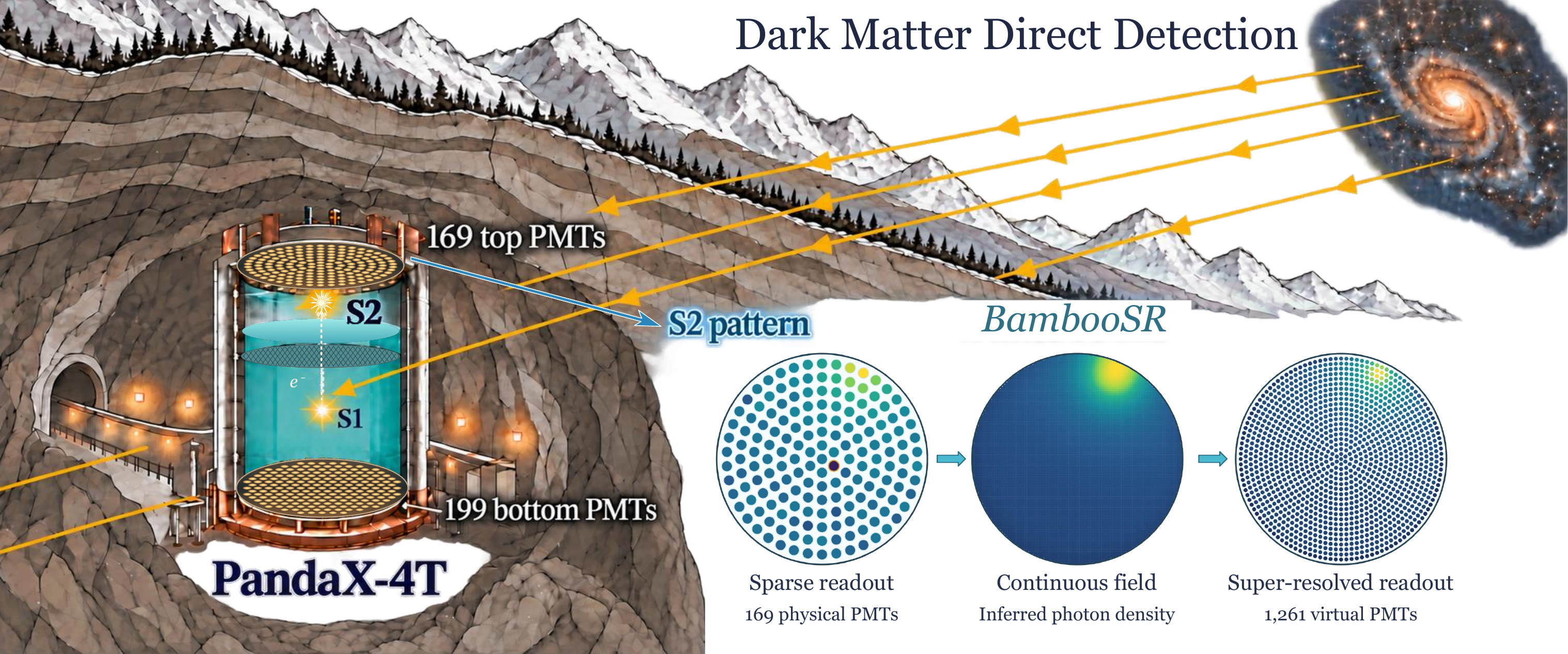}
    \caption{
    Overview of the scientific setting and the \method{} pipeline. Sparse top-array S2 readout is reconstructed as a continuous light field and integrated over a virtual dense PMT layout. Detector geometry and signal amplitudes are schematic.
    }
    \label{fig:overview}
\end{figure}

\section{Introduction}


Astronomical and cosmological observations indicate that dark matter constitutes roughly 85\% of the matter in the Universe~\citep{2020plank}, yet a confirmed direct detection of dark-matter particles remains elusive~\citep{aalbers2022nextgenerationliquidxenonobservatory,Meng_2021}. Searching for these rare interactions requires reconstructing faint signals recorded by large scientific instruments, a challenge shared with other rare-event measurements~\citep{aalbers2022nextgenerationliquidxenonobservatory}. These experiments motivate a broader computational problem: recovering a continuous signal field from weak measurements collected by sparse, irregular sensor arrays. Unlike images, such readouts lie on no regular grid, and the target sensor layout may differ from the physical one in sensor size, number, and placement, which rules out grid-based super-resolution (SR). Implicit neural representation (INR) instead model signals as continuous functions that can be queried at arbitrary locations~\citep{Chen_2021_CVPR,pmlr-v267-zhu25af,jiao2024ffeinr}, making them a natural fit for this setting. We study this AI for Science task in PandaX-4T, using its detector readouts as a concrete setting for signal SR. Fig.~\ref{fig:overview} summarizes the scientific setting and reconstruction pipeline.

\begin{wrapfigure}{r}{0.55\linewidth}
    \centering
    \includegraphics[width=1.00\linewidth]
    {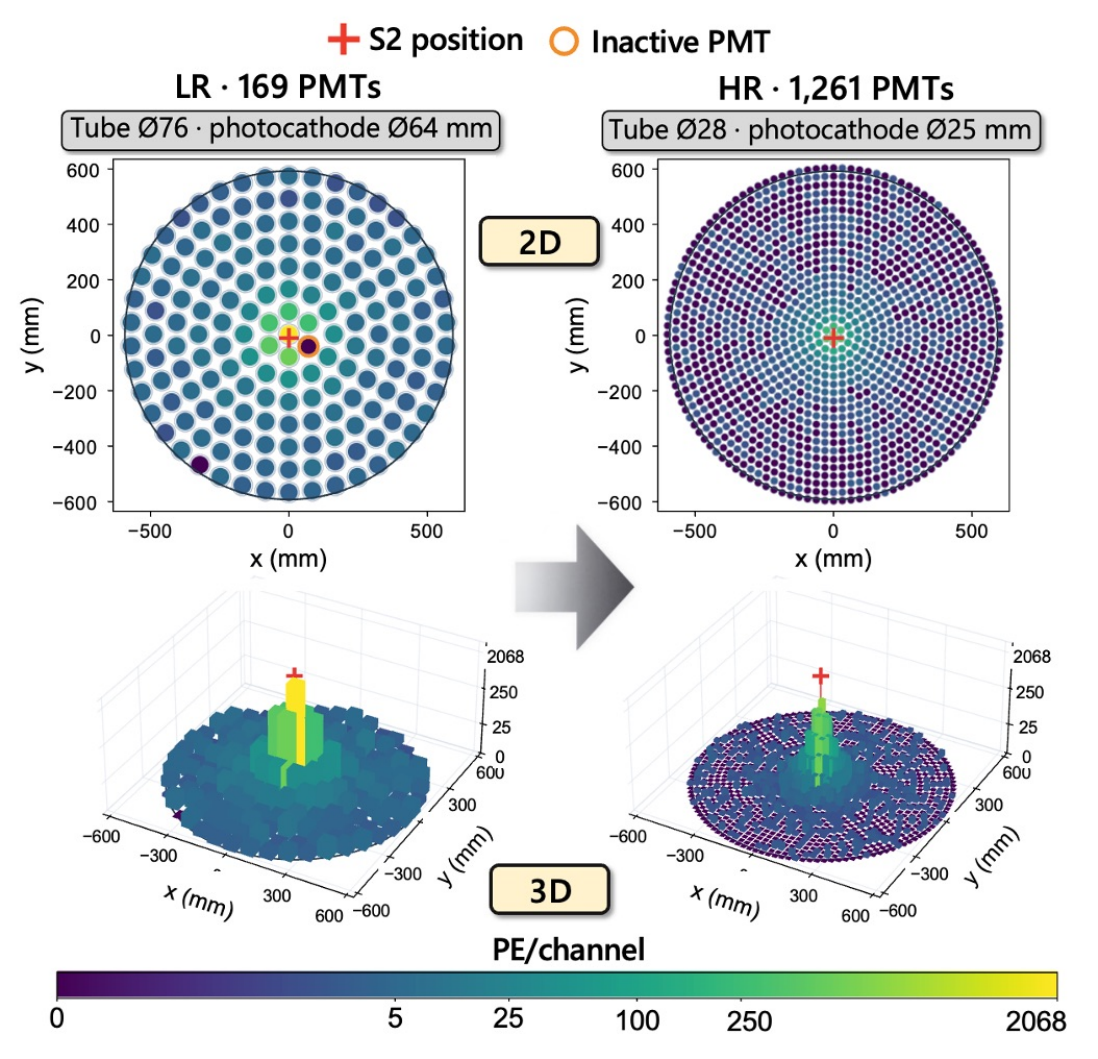}
    \vspace{-5mm}
    \caption{
    Heterogeneous LR--HR sensing geometry.
    The physical 169-PMT LR array and the virtual 1,261-PMT HR layout differ in sensor size, number, and placement rather than forming nested grids.
    \textbf{\textit{Top:}} 2D layouts. \textbf{\textit{Bottom:}} 3D views.
    Colors indicate PE/channel; the red cross and orange circle mark the S2 position and the inactive PMT.
    }
    \label{fig:detector_physics}
\end{wrapfigure}

In PandaX-4T, weak secondary scintillation (S2) signals are recorded by the
169 top-array photomultiplier tubes (PMTs)~\citep{Li_2024,Qian_2025}.
These measurements are spatially sparse and aggregated over finite photocathodes,
and the physical low-resolution (LR) and virtual high-resolution (HR) layouts
do not form nested pixel grids, as illustrated in Fig.~\ref{fig:detector_physics}.
Counting fluctuations, inactive channels, and boundary reflections further
challenge reconstruction~\citep{Meng_2021,Qian_2025}.
With hardware replacement or expansion impractical during ongoing operation,
these limitations motivate a physics-aware INR
that decouples the continuous signal from heterogeneous sensor layouts and uses
physical priors to guide recovery in weakly observed regions.

Our goal is to estimate the expected S2 signal density as a continuous field and integrate it over a denser virtual layout to produce a 1,261-channel HR readout. More faithful readouts can benefit position reconstruction, which supports background rejection and spatial-response corrections used in energy estimation~\citep{PhysRevD.100.052014,Qian_2025,pandax2024signal}. We evaluate signal fidelity in simulation and downstream position reconstruction on real data.

Existing approaches address related but distinct reconstruction targets. Response-model and neural estimators infer interaction positions directly from measured patterns, rather than returning HR signal representations for subsequent analysis~\citep{Qian_2025,Akerib_2018,PhysRevD.111.062006,10.3389/frai.2022.832909}. INRs support continuous SR and scientific field reconstruction, including approaches that incorporate physical structure~\citep{Chen_2021_CVPR,pmlr-v267-zhu25af,pmlr-v267-shen25a}. Particle-detector studies have also explored INR-based forward-response surrogates and SR of discrete sensor or calorimeter outputs~\citep{lei2022implicitneuralrepresentationdifferentiable,PhysRevD.111.L041301,Erdmann2023}. However, adopting a continuous representation alone does not specify how weak counts, incomplete coverage, and heterogeneous receiving areas should guide reconstruction. The challenge is to combine the measurement geometry with informative physics priors while retaining the flexibility needed to model event-dependent signal structure.

To address these challenges, we introduce \method{}, a physics-aware framework for continuous-field signal super-resolution. It conditions an INR on the observed event and incorporates physics priors describing direct propagation and boundary reflection into the learned representation. These priors provide structure without restricting the output to a fixed analytical template, while integration over virtual photocathodes converts the nonnegative field into HR count predictions. Since real HR readouts cannot be measured, we train on paired LR--HR readouts derived from the same photon realizations in photon-level simulation, and reserve real PandaX-4T wall events for evaluation. Our contributions are summarized as follows:
\begin{itemize}
    \setlength{\itemsep}{3pt}
    \setlength{\parsep}{0pt}

    \item We propose \textbf{\method{}}, the first framework
    incorporating physics priors into implicit neural representations
    for particle-detector signal super-resolution.

    \item We construct a PandaX-4T signal SR benchmark comprising
    112,890 paired simulated LR--HR readouts, documented sensor
    geometries, and real wall-event observations for downstream
    evaluation. We plan to release the benchmark and evaluation
    protocols to support reproducible research on sparse, heterogeneous
    detector measurements.

    \item Experiments demonstrate that our method achieves superior performance on HR count-reconstruction error. 
    Controlled ablations validate the contribution of physics priors,
    and evaluation on real PandaX-4T data yields a narrower calibrated
    wall-event distribution as a proxy for downstream position
    reconstruction performance.
\end{itemize}

\section{Related Work}

\subsection{Implicit Neural Representations for Continuous Super-Resolution}

Implicit neural representations (INRs) model signals as continuous coordinate-based functions, and their ability to recover fine spatial structure has been improved through several complementary directions. Early work addressed spectral bias through Fourier-feature coordinate encodings and periodic activations~\citep{NEURIPS2020_55053683,NEURIPS2020_53c04118}, followed by multiplicative filtering, band-limited architectures, wavelet and variable-periodic activations, spatial adaptation, and optimization strategies for high-frequency recovery~\citep{fathony2021multiplicative,lindell2021bacon,Saragadam_2023_CVPR,10655302,Feng_2026_CVPR,pmlr-v267-shi25a}. Continuous implicit functions have also become a practical representation for arbitrary-scale super-resolution, with LIIF providing an influential formulation for querying signals beyond a fixed output grid~\citep{Chen_2021_CVPR}. This paradigm has since expanded across scientific domains, including spatial transcriptomics, volumetric and biomedical imaging, and continuous reconstruction of physical flow fields and time-varying simulation data~\citep{pmlr-v267-zhu25af,arssr,10015091,Ye_2023,Fang_2024_CVPR,9355293,jiao2024ffeinr,TANG2024103874,pmlr-v267-shen25a}. Together, these studies establish INR-based super-resolution and continuous reconstruction as a broadly useful paradigm for scientific measurements; our work extends this direction to weak, sparse particle-detector signals acquired under heterogeneous sensing layouts and incomplete observations.

\subsection{Particle-Detector Signal Reconstruction and Super-Resolution}

Large xenon time-projection chambers have become established rare-event observatories, enabling leading dark-matter searches and measurements of other rare processes~\citep{Liu2017,Aprile2019,Ning2023}. Position reconstruction in these detectors has traditionally relied on calibrated photon- or light-response models~\citep{Akerib_2018,Zhang_2021,Qian_2025}, while learned approaches directly infer interaction positions from S2 patterns using fully connected, convolutional, and graph-constrained neural architectures~\citep{PhysRevD.100.052014,PhysRevD.111.062006,10.3389/frai.2022.832909}. These methods primarily target downstream position reconstruction rather than reconstructing a denser signal representation. Related work in particle detection has also explored INRs as differentiable forward surrogates for photon propagation and super-resolution models that predict virtual sensor responses or finer calorimeter images~\citep{lei2022implicitneuralrepresentationdifferentiable,PhysRevD.111.L041301,Erdmann2023}. These approaches respectively model forward detector response or discrete sensor/image outputs. In contrast, \method{} reconstructs an event-conditioned continuous signal field from sparse PMT measurements, incorporates physics priors directly into the INR, and integrates the recovered field over a heterogeneous virtual sensor layout for super-resolution.

\section{PandaX-4T Signal Super-Resolution Benchmark}
\label{sec:benchmark}

Existing public data resources from large liquid-xenon time-projection chambers (TPCs) primarily support physics analyses and reinterpretation rather than sensor-level super-resolution~\citep{PhysRevLett.134.111802,Meng_2021,PhysRevLett.131.041002}. To our knowledge, we introduce the first benchmark specifically designed for signal super-resolution in a large liquid-xenon TPC, providing paired event-level LR--HR sensor readouts together with real detector data for downstream evaluation. PandaX-4T records S2 signals with a fixed top array of 169 three-inch Hamamatsu R11410-23 PMTs~\citep{Yan2026,Luo_2024}; therefore, a corresponding real HR measurement cannot be acquired for the same physical event. We instead construct paired supervision using BambooMC~\citep{Chen2021BambooMC}, the Geant4-based simulation framework developed for the PandaX experiments.\footnote{\method{} is named after BambooMC~\citep{Chen2021BambooMC}, which provides the photon-level simulation used to construct its paired supervision.} For each simulated event, photon landing positions at the readout plane are aggregated independently over the physical LR and virtual HR photocathode geometries. The HR target is therefore obtained from the same photon realization rather than through interpolation or synthetic downsampling of an LR detector image. Moreover, the virtual HR layout follows the footprint of a physically available smaller PMT, the Hamamatsu R7057~\citep{HamamatsuR7057}, yielding 1,261 channels over the same readout region instead of imposing a conventional $2\times$ or $4\times$ image-scale factor.

The resulting benchmark contains 112,890 paired events over 11,289 simulated source positions, with ten independent photon realizations per position. We split the data by source position into 90,330 training, 11,280 validation, and 11,280 test events, preventing repeated realizations from the same spatial location from crossing data partitions. To complement simulated supervision, we additionally include 5,583 selected PandaX-4T Run~2 wall events for downstream position reconstruction. These events contain real 169-channel detector measurements but have neither HR readout ground truth nor truth interaction coordinates, and are therefore reserved for real-data evaluation rather than supervised training. We plan to release the paired LR--HR data, the selected real wall-event sample, sensor geometries, fixed data splits, and evaluation protocols.


\begin{table}[t]
\centering
\caption{
Comparison with representative data resources from large liquid-xenon TPC experiments.
Our paired LR--HR supervision is constructed from photon-level simulation.
Real PandaX-4T wall events have neither HR nor position ground truth and are used only for downstream evaluation.
}
\label{tab:benchmark_comparison}
\small
\setlength{\tabcolsep}{5pt}
\begin{tabular}{lcccc}
\toprule
Resource & Main use & Real data & Paired LR--HR & Signal SR \\
\midrule
XENONnT~\citep{PhysRevLett.134.111802}
    & Physics analysis & Yes & No & No \\
PandaX-4T~\citep{Meng_2021}
    & Physics analysis & Yes & No & No \\
LZ~\citep{PhysRevLett.131.041002}
    & Physics analysis & Yes & No & No \\
\textbf{Ours}
    & \textbf{Signal SR} & \textbf{Yes} & \textbf{Yes} & \textbf{Yes} \\
\bottomrule
\end{tabular}
\end{table}

\section{BambooSR}
\label{sec:method}

\begin{figure}[t]
    \centering
    \includegraphics[width=\linewidth]{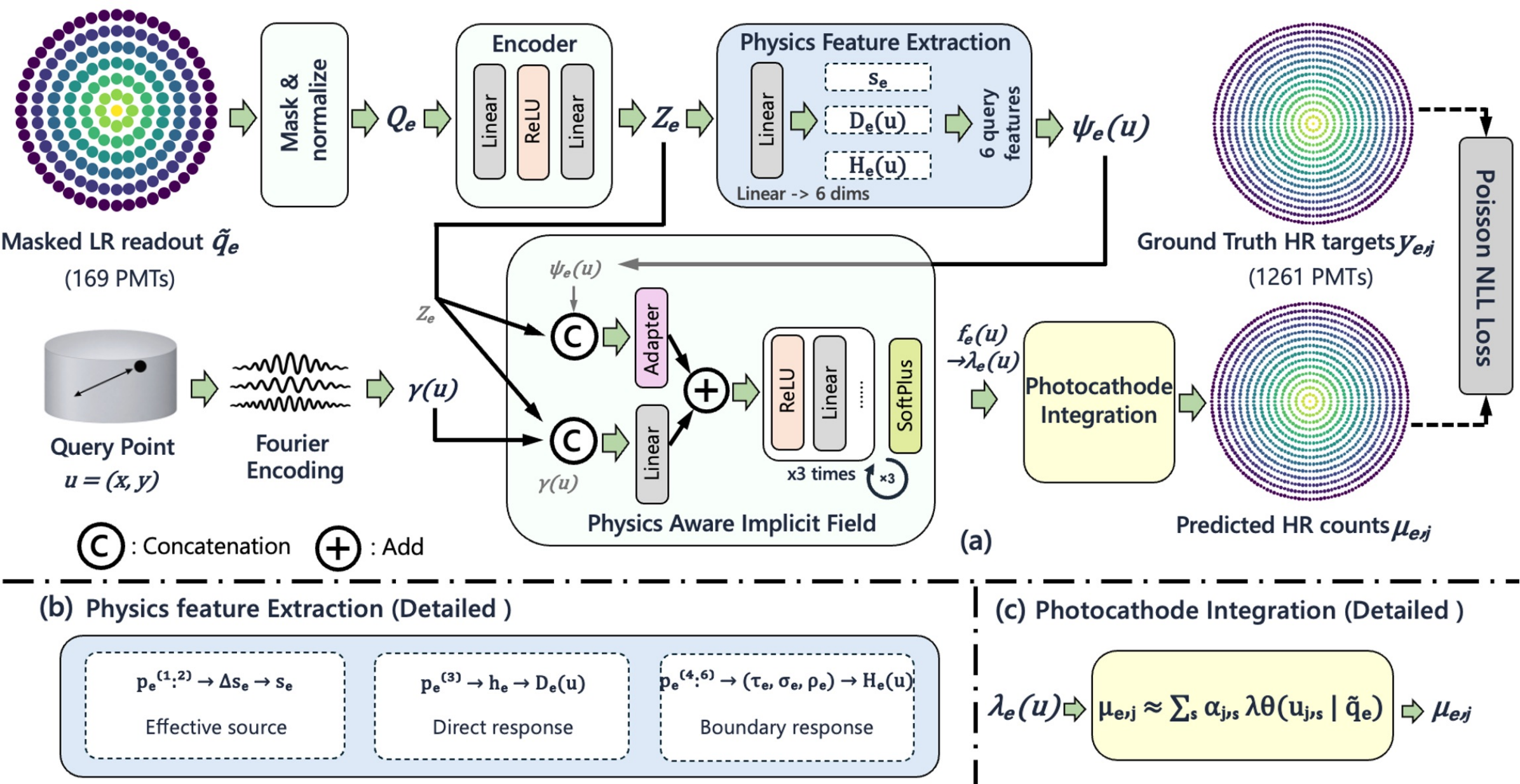}
    \vspace{-3mm}
    \caption{
    Overview of \method{}.
    The physics branch constructs effective-source, direct-response, and
    boundary-response features that adapt the implicit field, while
    finite-area photocathode integration produces HR count predictions.
    Detailed model design is provided in Appendix~\ref{app:model_details}.
    }
    \label{fig:architecture}
    \vspace{-2mm}
\end{figure}

\method{} combines an event-conditioned INR with a physics-feature
branch and a finite-area readout operator.
Fig.~\ref{fig:architecture} summarizes the model and its training
with HR count supervision.

\subsection{Problem Formulation}
\label{sec:formulation}

For event $e$, let $\widetilde{\mathbf q}_e=\mathbf m\odot\mathbf q_e$
denote the LR readout after applying the fixed operational mask
$\mathbf m$, and let $Q_e=\sum_i\widetilde q_{ei}$ denote its total
observed signal.
We seek a nonnegative, event-conditioned signal density
$\lambda_\theta(\mathbf u\mid\widetilde{\mathbf q}_e)$ over the
readout plane, measured in PE/mm$^2$.
For a virtual sensor with photocathode region $\mathcal B_j$,
the expected count is
\begin{equation}
    \mu_{e,j}
    =
    \int_{\mathcal B_j}
    \lambda_\theta(\mathbf u\mid\widetilde{\mathbf q}_e)
    \,\mathrm dA .
    \label{eq:observation}
\end{equation}
The target $y_{e,j}$ is the simulated photon count within the same
region.
Supervision therefore constrains finite-area measurements rather
than pointwise ground-truth field values, separating the continuous
representation from the discrete layout on which it is read out.
Throughout this section, $\theta$ denotes all trainable model
parameters.

\subsection{Physics-Aware Conditional Implicit Field}
\label{sec:physics_field}

\paragraph{Event conditioning.}
A shared encoder combines normalized channel measurements with
the log-transformed total signal,
\begin{equation}
    \mathbf z_e
    =
    E_\phi\!\left(
        \left[
            \frac{\widetilde{\mathbf q}_e}{\max(Q_e,\epsilon)},
            \frac{\log(1+Q_e)}{10}
        \right]
    \right).
    \label{eq:event_encoding}
\end{equation}
Spatial queries use fixed Gaussian Fourier features
$\gamma(\mathbf u)$~\citep{NEURIPS2020_55053683}.
The event representation $\mathbf z_e$ conditions both the coordinate
decoder and the physics-feature branch.
The same network is shared across events, rather than fitted
separately to each event.

\paragraph{Physics features.}
Sparse observations provide limited guidance in weakly measured
regions.
We augment the coordinate representation with event-dependent
features describing source geometry, direct response, and
boundary response.
A linear head followed by fixed output transformations predicts
a componentwise bounded source correction, positive response scales
$h_e,\tau_e,\sigma_e$, and a mixing coefficient
$\rho_e\in(0,1)$.
The effective source is anchored to the observed charge centroid:
\begin{equation}
    \mathbf s_e
    =
    \frac{\sum_i\widetilde q_{ei}\mathbf c_i}
         {\max(Q_e,\epsilon)}
    +
    \Delta\mathbf s(\mathbf z_e),
    \label{eq:effective_source}
\end{equation}
where $\mathbf c_i$ is the center of LR sensor $i$.
These are learned effective parameters; no ground-truth source
coordinates are supplied as inputs or supervision.

The direct-response and boundary-response features are
\begin{equation}
\begin{aligned}
    D_e(\mathbf u)
    &=
    \frac{h_e}
    {2\pi\left(\|\mathbf u-\mathbf s_e\|^2+h_e^2\right)^{3/2}},
    \\
    \pi_{e,k}
    &=
    \operatorname{softmax}_k\!\left(
        -\frac{\|\mathbf b_k-\mathbf s_e\|^2}{2\tau_e^2}
    \right),
    \\
    H_e(\mathbf u)
    &=
    (1-\rho_e)
    \sum_{k=1}^{K}
    \pi_{e,k}
    \frac{
        \exp\!\left[-\|\mathbf u-\mathbf b_k\|^2/(2\sigma_e^2)\right]
    }{2\pi\sigma_e^2}
    +
    \frac{\rho_e}{\pi R^2}.
\end{aligned}
\label{eq:physics_responses}
\end{equation}
Here, $\mathbf b_k$ are fixed anchors on a reference circle of
radius $R$.
The scales $\tau_e$ and $\sigma_e$ control source-dependent anchor
weighting and spatial spreading, respectively; the final term
provides a spatially constant component.
These are phenomenological features, not calibrated transport
probabilities or imposed boundary conditions.

For each query, we assemble the six-dimensional feature vector
\begin{equation}
    \boldsymbol\psi_e(\mathbf u)
    =
    \left[
        \frac{\mathbf u-\mathbf s_e}{S},
        \log\!\left(1+S^2D_e(\mathbf u)\right),
        \log\!\left(1+S^2H_e(\mathbf u)\right),
        d_R(\mathbf u),
        d_R(\mathbf s_e)
    \right],
    \label{eq:features}
\end{equation}
where $S$ is a coordinate scale and
$d_R(\mathbf x)=(R-\|\mathbf x\|)/S$ is the signed radial gap
relative to the reference circle.
The features combine source-relative geometry, compressed response
terms, and radial context.

\paragraph{Feature-level adaptation.}
A compact adapter maps the event representation and physics
features to an additive correction at the first hidden
preactivation:
\begin{equation}
\begin{aligned}
    \mathbf a_e(\mathbf u)
    &=
    W_0[\gamma(\mathbf u),\mathbf z_e]
    +\mathbf b_0
    +A_\eta([\mathbf z_e,\boldsymbol\psi_e(\mathbf u)]),
    \\
    f_\theta(\mathbf u\mid\widetilde{\mathbf q}_e)
    &=
    \operatorname{softplus}\!\left(
        G_\omega\!\left(
            \operatorname{ReLU}(\mathbf a_e(\mathbf u))
        \right)
    \right),
\end{aligned}
\label{eq:physics_adaptation}
\end{equation}
where $G_\omega$ comprises the remaining decoder layers.
Only the adapter's final linear layer is zero-initialized,
preserving the base conditional INR at initialization.
Joint optimization subsequently learns the contribution of the
physics-feature branch.
Because the priors modify hidden features rather than prescribe
the output profile, the decoder retains the flexibility to
compensate for their approximations.

\subsection{Finite-Area Readout and Training Loss}
\label{sec:readout_objective}

The internal field $f_\theta$ is nonnegative but is not constrained
to integrate to one.
Its physical density is
$\lambda_\theta=(Q_e/A_{\mathrm{ref}})f_\theta$, where
$A_{\mathrm{ref}}$ is the fixed total nominal LR photocathode area,
including the masked channel.
Using precomputed quadrature points $\mathbf u_{js}$ and area
weights $\alpha_{js}$, we evaluate Equation~\ref{eq:observation} as
\begin{equation}
\begin{aligned}
    \mu_{e,j}
    &\simeq
    \sum_s
    \alpha_{js}\,
    \lambda_\theta(\mathbf u_{js}\mid\widetilde{\mathbf q}_e)
    \\
    &=
    Q_e\sum_s
    w_{js}\,
    f_\theta(\mathbf u_{js}\mid\widetilde{\mathbf q}_e),
    \qquad
    w_{js}=\frac{\alpha_{js}}{A_{\mathrm{ref}}}.
\end{aligned}
\label{eq:count_quadrature}
\end{equation}
This aggregation accounts for the finite sensor footprints.
Scaling by $Q_e$ does not enforce equality between the predicted
HR total and the observed LR total.

We learn conditional expected counts with an HR Poisson negative log-likelihood (NLL) loss.
For an event minibatch $\mathcal E_b$ and a shared sampled subset
of HR channels $\mathcal J_b$,
\begin{equation}
    \mathcal L_{\mathrm{HR}}
    =
    \frac{1}{|\mathcal E_b|\,|\mathcal J_b|}
    \sum_{e\in\mathcal E_b}
    \sum_{j\in\mathcal J_b}
    \left[
        \mu_{e,j}
        -
        y_{e,j}\log\max(\mu_{e,j},\epsilon)
    \right],
    \label{eq:hr_objective}
\end{equation}
where $\epsilon>0$ ensures numerical stability and the target-only
log-factorial term is omitted.
All trainable components are optimized jointly using HR count
supervision, without an LR-consistency term or auxiliary physics
loss.
Thus, physical information enters through the representation
rather than an additional supervision loss.
Validation evaluates the complete HR layout, and checkpoint
selection uses validation NLL.


\section{Experiments}
\label{sec:experiments}

We evaluate \method{} at two levels: HR signal reconstruction on
paired simulation data and downstream position reconstruction on
real PandaX-4T wall events.
Controlled ablations examine the contributions of the physics
features within the proposed architecture.

\label{sec:experimental_setup}

\paragraph{Implementation details.}
We use the source-position-disjoint benchmark split described in
Section~\ref{sec:benchmark}, evaluating all methods on the same
11,280 test events and 1,261 HR channels.
Geometric baselines comprise area integration, nearest-neighbor
mapping, and inverse-distance weighting (IDW)~\citep{idw}.
The INR baselines are FFN, SIREN, WIRE, and SASNet, adapted to
event-conditioned count prediction with the same target sensing
geometry~\citep{NEURIPS2020_55053683,NEURIPS2020_53c04118,Saragadam_2023_CVPR,Feng_2026_CVPR}.
For \method{} and its ablations, we train from scratch with
Adam at a learning rate of $10^{-4}$, batch size 8, and
32 sampled HR channels per training step.
Training runs for at most 160 epochs, with checkpoint selection
by validation NLL and an early-stopping patience of 15 epochs.
The reported runs use seed 42; the comparisons below are point
estimates rather than averages over repeated training seeds.


\paragraph{Evaluation metrics.}
We report eight complementary metrics.
RMSE, MAE, and mean Poisson deviance quantify channel-level count
accuracy.
Total relative MAE is the mean absolute event-total error divided
by the corresponding target total, expressed as a percentage.
Absolute total bias instead measures the magnitude of the aggregate
signed count error, normalized by the aggregate target count.
Shape TV is the mean total variation distance between predicted
and target channel distributions after event-wise normalization;
events with zero target total are excluded from the relative-total
and shape averages.
PMT3-region RMSE is evaluated over HR channels whose centers lie
within 32\,mm of the inactive LR PMT center.
Edge RMSE is evaluated on events with simulated source radius
$r\geq520$\,mm.
RMSE and MAE, including their regional variants, are reported in
PE/channel; lower values are better for all eight metrics.
Best results are shaded as \colorbox{bestgreen}{first} and  \colorbox{secondgreen}{second}.

\subsection{Signal Super-Resolution}
\label{sec:signal_sr}


\begin{table}[!htbp]
    \centering
    \caption{
    Signal super-resolution on the simulated test set.
    PMT3-region and edge errors measure performance near the inactive
    channel and for near-wall source positions, respectively.
    }
    \label{tab:sr_metrics}
    \renewcommand{\arraystretch}{1.15}
    \setlength{\tabcolsep}{4pt}
    \resizebox{\linewidth}{!}{%
    \begin{tabular}{l ccc ccc cc}
        \toprule
        \multirow{2}{*}{{Method}}
        & \multicolumn{3}{c}{{Pixel-level Fidelity}}
        & \multicolumn{3}{c}{{Event-level Fidelity}}
        & \multicolumn{2}{c}{{Challenging Regions}} \\
        \cmidrule(lr){2-4} \cmidrule(lr){5-7} \cmidrule(lr){8-9}
        & \makecell{{RMSE}$\downarrow$\\{[PE/ch]}}
        & \makecell{{MAE}$\downarrow$\\{[PE/ch]}}
        & \makecell{{Poisson}\\{Dev.}$\downarrow$}
        & \makecell{{Total Rel.}\\{MAE}$\downarrow$ [\%]}
        & \makecell{{$|$Total Bias$|$}$\downarrow$\\{[\%]}}
        & \makecell{{Shape}\\{TV}$\downarrow$}
        & \makecell{{PMT3 RMSE}$\downarrow$\\{[PE/ch]}}
        & \makecell{{Edge RMSE}$\downarrow$\\{[PE/ch]}} \\
        \midrule
        Area Integration  & 15.252 & 1.709 & 16.384 & 53.845 & 53.654 & 0.483 & 18.555 & 13.295 \\
        Nearest Neighbor  & 12.423 & 1.683 & 2.423  & 7.131  & 1.615  & 0.391 & 16.459 & 11.353 \\
        IDW               & 12.227 & 1.581 & 1.922  & 4.882  & 2.418  & 0.369 & 15.033 & 11.027 \\
        \midrule

        SIREN~\cite{NEURIPS2020_53c04118}
            & 3.180
            & 0.690
            & 0.797
            & 3.616
            & \second{0.806}
            & 0.183
            & 4.669
            & 4.296 \\

    
        FFN~\cite{NEURIPS2020_55053683}
            & 2.546
            & 0.664
            & 0.770
            & \second{3.017}
            & 1.139
            & \second{0.175}
            & 3.327
            & \second{2.713} \\

        WIRE~\cite{Saragadam_2023_CVPR}
            & \second{2.411}
            & \second{0.645}
            & \second{0.762}
            & 3.690
            & 1.746
            & \best{0.169}
            & \second{3.096}
            & 2.888 \\

        SASNet~\cite{Feng_2026_CVPR}
            & 3.528
            & 0.703
            & 0.801
            & 4.386
            & 2.645
            & 0.185
            & 4.143
            & 4.617 \\

        \midrule

        \textbf{BambooSR (Ours)}
            & \best{2.185}
            & \best{0.638}
            & \best{0.756}
            & \best{2.580}
            & \best{0.052}
            & \best{0.169}
            & \best{2.745}
            & \best{2.311} \\

        \bottomrule
    \end{tabular}%
    }
\end{table}
\vspace{-0.8em}
\paragraph{Pixel-level fidelity.}
Table~\ref{tab:sr_metrics} compares \method{} with the INR and
geometric baselines.
\method{} achieves an RMSE of 2.185\,PE/channel, compared with
2.411 for WIRE, the strongest competing INR on this metric,
corresponding to an approximately $9.4\%$ reduction.
It also achieves lower MAE and Poisson deviance:
0.638 and 0.756, respectively, compared with 0.645 and 0.762
for WIRE.
The geometric baselines yield substantially larger count errors,
showing that spatial mapping alone is insufficient for the
reconstruction task represented by this benchmark.
\vspace{-0.6em}
\paragraph{Event-level and challenging-region fidelity.}
Event-level metrics evaluate whether the reconstruction preserves both
the total signal and its normalized spatial distribution, complementing
channel-level errors. \method{} achieves the best total relative MAE
and absolute total bias, while tying WIRE for the best Shape TV at
0.169. Challenging-region metrics isolate reconstruction near the
inactive PMT and detector boundary, where sparse or incomplete sensing
is most pronounced; \method{} achieves the lowest RMSE in both regions.

\par\vspace{0.2em}
\noindent
{
To complement these comparisons, we additionally evaluate a direct-count MLP that predicts the fixed HR count vector from LR readouts; its architecture and results are provided in Appendix~\ref{app:direct_count_prediction}. 
We further evaluate frozen models on two additional HR layouts
without retraining; BambooSR achieves the lowest RMSE in both.
See Appendix~\ref{app:hr_layouts} for details. Additional robustness evaluations further support these findings,
as detailed in Appendix~\ref{app:statistical_robustness}.
}


\begin{figure}[!t]
    \centering
    \includegraphics[width=1.0\linewidth]{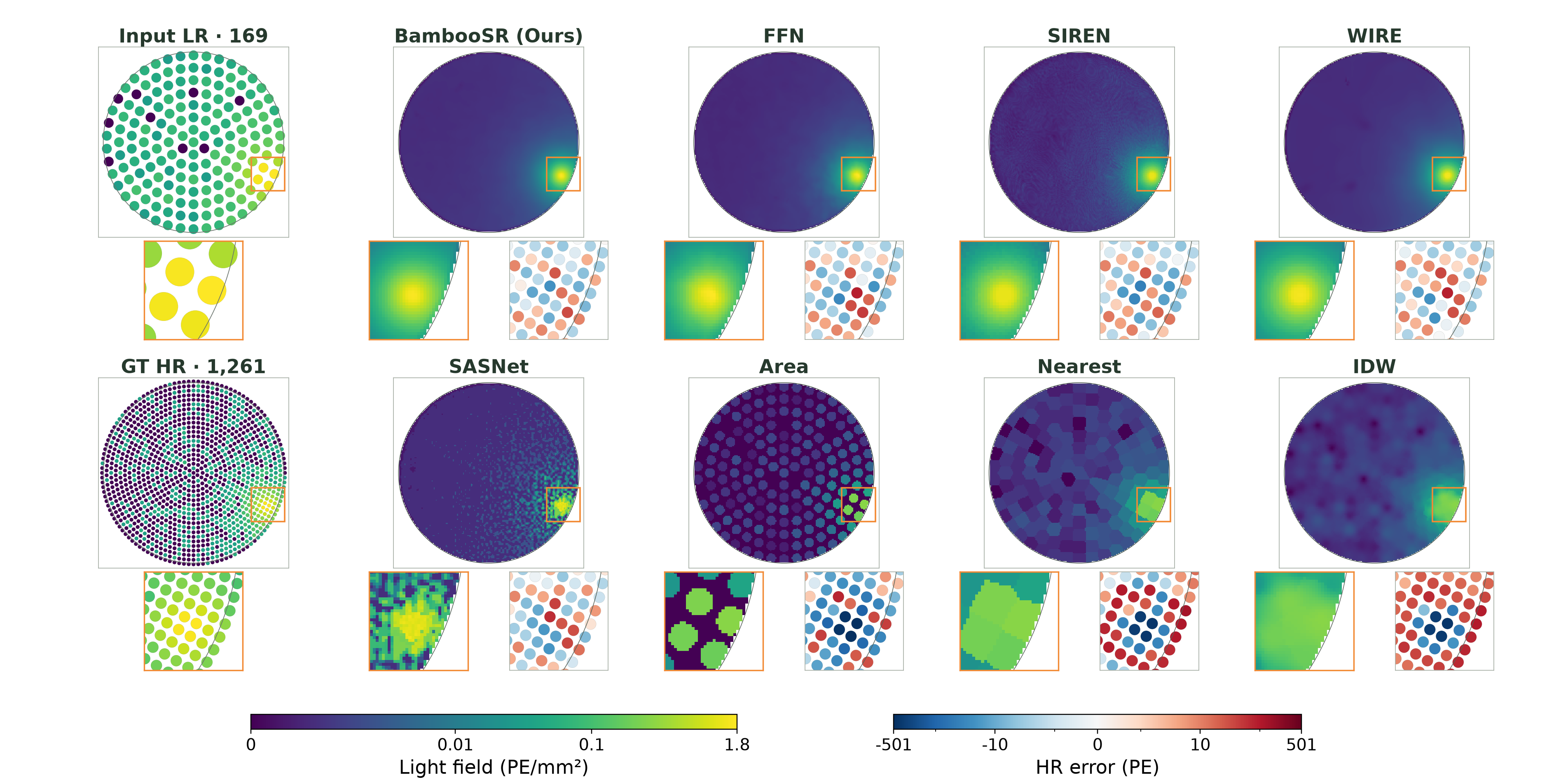}
    \caption{
    Representative boundary event comparing reconstructed signal fields and local HR errors.
    }
    \label{fig:sr_qualitative}
    \vspace{-2.00mm}
\end{figure}

%

\subsection{Real-Data Position Reconstruction}
\label{sec:wall_reconstruction}

We select BambooSR, WIRE, and FFN for downstream evaluation based on
both competitive upstream signal-reconstruction accuracy and coherent
event-level total-PE calibration, including in the low-PE regime
(Appendix~\ref{app:total_pe_calibration}), and evaluate them on 5,583
selected PandaX-4T Run~2 wall events. Their reconstructed HR readouts
are passed to the same charge-centroid (COG) position estimator and
compared with the original 169-channel LR readout.

Because interaction-position ground truth is unavailable, we assess
wall-position resolution from the calibrated radial wall-residual
distribution rather than a supervised two-dimensional position error.
With two-fold, 24-sector radial cross-calibration, we define
$\Delta r_e=r_{e,\mathrm{corr}}-R_{\mathrm{wall}}(\varphi_e)$.
We use the calibrated inward width $\sigma_{\mathrm L}$ obtained from
a split-normal fit as the primary resolution metric. To complement
this fit-based measure, we additionally report the fit-free 68\%
containment half-width
$w_{68}=(Q_{84}-Q_{16})/2$ and the mean absolute error (MAE), both
computed from the same calibrated residuals.

\begin{figure}[!htbp]
    \centering
    \vspace{-2mm}
    \begin{minipage}[t]{0.58\linewidth}
        \vspace{0pt}
        \centering
        \includegraphics[width=\linewidth]{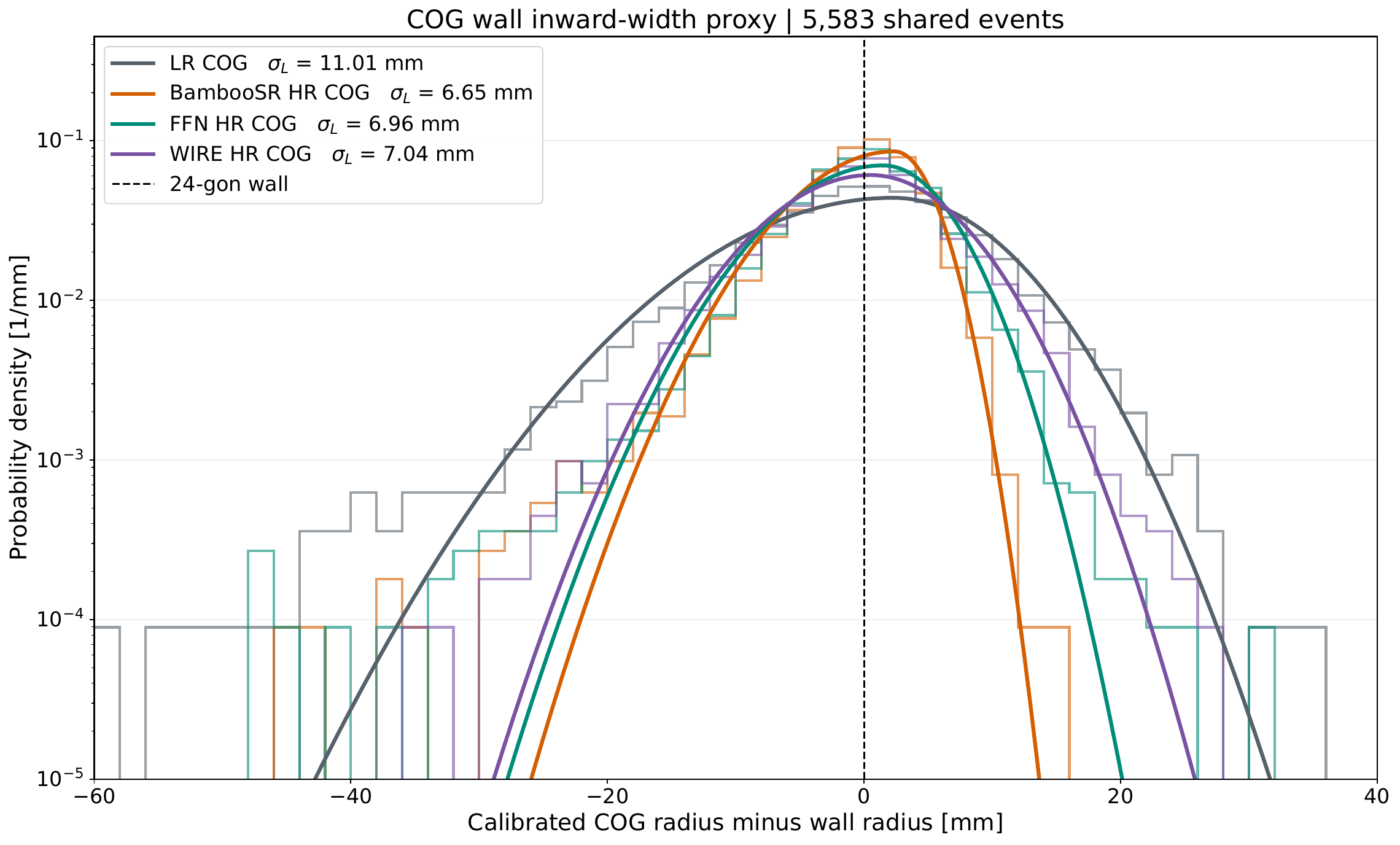}
        \vspace{-8mm}
        \caption{
            Calibrated wall-residual distributions of 4 readouts
            for 5,583 shared PandaX-4T Run~2 wall events.
        }
        \label{fig:wall_resolution}
    \end{minipage}\hfill
    \begin{minipage}[t]{0.40\linewidth}
        \vspace{0pt}
        \centering
        \captionof{table}{
            Real-data wall-position resolution after two-fold,
            24-sector radial cross-calibration.
            $\sigma_{\mathrm L}$ red.\ is relative to LR COG.
        }
        \label{tab:wall_resolution}
        \vspace{4mm}
        \scriptsize
        \renewcommand{\arraystretch}{1.6}
        \setlength{\tabcolsep}{3.5pt}
        \begin{tabular}{lcccc}
            \toprule
            Readout
            & \makecell{{$\sigma_{\mathrm L}$}\\{[mm]$\downarrow$}}
            & \makecell{{$\sigma_{\mathrm L}$ red.}\\{[\%]$\uparrow$}}
            & \makecell{{$w_{68}$}\\{[mm]$\downarrow$}}
            & \makecell{{MAE}\\{[mm]$\downarrow$}} \\
            \midrule
            LR COG   & 11.01 & --   & 8.16 & 6.88 \\
            WIRE     & 7.04  & 36.1 & 5.85 & 4.95 \\
            FFN      & \second{6.96} & \second{36.8} & \second{4.83} & \second{4.18} \\
            \textbf{Ours} & \best{6.65} & \best{39.6} & \best{4.19} & \best{3.57} \\
            \bottomrule
        \end{tabular}
    \end{minipage}
    \vspace{-4mm}
\end{figure}

Fig.~\ref{fig:wall_resolution} compares the calibrated wall-residual
distributions. All three SR readouts produce narrower inward
distributions than the original LR readout. Table~\ref{tab:wall_resolution}
reports the corresponding resolution metrics and
$\sigma_{\mathrm L}$ reductions relative to LR COG. BambooSR achieves
the smallest $\sigma_{\mathrm L}$, reducing it from 11.01 to
6.65~mm (39.6\%), while also yielding the smallest fit-free
68\% containment half-width of 4.19~mm and the lowest MAE of
3.57~mm. These calibrated wall-residual metrics should be interpreted
as proxies for wall-position resolution rather than absolute
two-dimensional position errors.
{
To further contextualize this two-stage reconstruction pipeline,
we additionally evaluate a direct-position MLP that maps the
original LR readout directly to two-dimensional positions;
its setup and results are provided in Appendix~\ref{app:direct_position_prediction}.
}

\section{Ablation Study}
\label{sec:ablations}

We compare the full model with two controlled variants to assess
the explicit boundary-response feature and the use of physical
rather than generic learned features.
All three variants are trained from scratch using the same
data split and training protocol.

\begin{table}[!htbp]
    \centering
    \caption{
    \textbf{Ablation of the physics-feature branch.}
    Lower is better for all metrics.
    \emph{Direct-only} removes the explicit boundary-response feature
    while retaining the other geometric features.
    \emph{Neural control} replaces the physical features with generic
    event- and coordinate-dependent features while preserving the head
    and adapter dimensions.
    }
    \label{tab:ablation_physics}
    \renewcommand{\arraystretch}{1.15}
    \setlength{\tabcolsep}{4pt}
    \resizebox{\linewidth}{!}{%
    \begin{tabular}{l ccc ccc cc}
        \toprule
        \multirow{2}{*}{Variant}
        & \multicolumn{3}{c}{{Pixel-level Fidelity}}
        & \multicolumn{3}{c}{{Event-level Fidelity}}
        & \multicolumn{2}{c}{{Challenging Regions}} \\
        \cmidrule(lr){2-4} \cmidrule(lr){5-7} \cmidrule(lr){8-9}
        & \makecell{{RMSE}$\downarrow$\\{[PE/ch]}}
        & \makecell{{MAE}$\downarrow$\\{[PE/ch]}}
        & \makecell{{Poisson}\\{Dev.}$\downarrow$}
        & \makecell{{Total Rel.}\\{MAE}$\downarrow$ [\%]}
        & \makecell{{$|$Total Bias$|$}$\downarrow$\\{[\%]}}
        & \makecell{{Shape}\\{TV}$\downarrow$}
        & \makecell{{PMT3 RMSE}$\downarrow$\\{[PE/ch]}}
        & \makecell{{Edge RMSE}$\downarrow$\\{[PE/ch]}} \\
        \midrule
        Direct-only    & 2.576 & 0.669 & 0.769 & 2.699 & 0.628 & 0.178 & 2.965 & 2.707 \\
        Neural control & 2.421 & 0.650 & 0.766 & 2.785 & 0.609 & 0.172 & 3.093 & 2.501 \\
        \midrule
        \textbf{BambooSR (Full)} & \best{2.185} & \best{0.638} & \best{0.756} & \best{2.580} & \best{0.052} & \best{0.169} & \best{2.745} & \best{2.311} \\
        \bottomrule
    \end{tabular}%
    }
\end{table}


\paragraph{Boundary-response feature.}
Direct-only retains the effective-source construction, direct
propagation, source-relative coordinates, and radial-gap features,
but removes the explicit boundary-response term.
As shown in Table~\ref{tab:ablation_physics}, restoring this term
reduces overall RMSE from 2.576 to 2.185\,PE/channel,
edge RMSE from 2.707 to 2.311\,PE/channel, and PMT3-region
RMSE from 2.965 to 2.745\,PE/channel.
These results support the value of the boundary-response feature
within the proposed representation, without implying that its
phenomenological kernels constitute an exact transport model.

\paragraph{Physics features vs. generic adaptation.}
Neural control retains the same head and adapter dimensions but replaces
the six physics-derived features with generic event- and
coordinate-dependent features.
The full model reduces RMSE from 2.421 to 2.185\,PE/channel and
improves all eight reported metrics relative to this control.
Because the adaptation capacity is preserved, these gains indicate
that the physics-informed feature content itself contributes beyond
the addition of an auxiliary adaptation branch.
Together with the Direct-only comparison, this supports the importance
of both the explicit boundary-response term and the broader
physics-aware representation.

\section{Conclusion}

We presented \method{}, a physics-aware implicit neural representation for
signal super-resolution from sparse and heterogeneous particle-detector
readouts.
\method{} reconstructs an event-conditioned continuous signal field,
incorporates physics priors through feature-level adaptation, and integrates
the recovered field over finite virtual photocathodes to predict HR sensor
counts.
We further introduced the PandaX-4T Signal Super-Resolution Benchmark,
combining photon-level paired LR--HR simulation with real Run~2 wall events
for downstream evaluation.

On the simulated test set, \method{} reduces RMSE by approximately $9.4\%$
relative to the strongest evaluated INR baseline and reduces edge RMSE by
approximately $14.8\%$ relative to the strongest competing baseline in the
near-wall regime.
On 5,583 real PandaX-4T wall events, \method{} improves the wall-event
position resolution from $\sigma_{\mathrm L}=11.01$~mm for the original
LR readout to $6.65$~mm, corresponding to a $39.6\%$ reduction.
Together, these results show that improved signal reconstruction in simulation
transfers to enhanced position reconstruction on real detector data.

\paragraph{Limitations.}
The physics features are phenomenological rather than a calibrated transport
model.
For the real wall events, event-level ground-truth interaction coordinates are
unavailable; therefore, the reported position resolution is determined from
the calibrated radial spread of wall events rather than direct two-dimensional
position errors.
\begingroup

Future work will extend the evaluation to broader real-detector settings.
\endgroup


\section*{Acknowledgments}

The authors would like to express their heartfelt gratitude to their families and partners for their unwavering love, patience, understanding, and encouragement throughout this journey. Their constant support has been a source of strength and motivation throughout the course of this research.

The first author would especially like to thank Qiaoqiao, Hongbo Liao, Fei Gao, Roger \mbox{Alexandre} Wendell, Shiu-Hang (Herman) Lee, Yasuhiro Nakajima, and Ka Ming Tsui for their generous support, encouragement, and guidance throughout this journey.

This work is supported by a Start-up Grant from The Hong Kong University of Science and Technology (Guangzhou). We thank the university for its generous support.

This project is supported in part by grants from National Key R\&D Program of China (Nos. 2023YFA1606200, 2023YFA1606201), National Natural Science Foundation of China (Nos. 12325505, U23B2070, U25B2093), and by Office of Science and Technology, Shanghai Municipal Government (grant No. ZJ2023-ZD-003). We are grateful for the support by the Fundamental Research Funds for the Central Universities. We also thank the sponsorship from Thomas and Linda Lau Family Foundation, New Cornerstone Science Foundation, Tencent Foundation in China, and Yangyang Development Fund. Finally, we thank the CJPL administration and the Yalong River Hydropower Development Company Ltd. for indispensable logistical support and other help.

This research is partly supported by A*STAR under the NRF AI4S Catalytic Grant \mbox{(NRF-AI4SCT\_2025-0010)}. We sincerely thank A*STAR for its generous support.

\section*{AI Use Statement}

Generative AI tools were used to assist with research ideation and
experimental planning, literature discovery, code development and
debugging, scientific figure preparation, manuscript drafting, and
language polishing.
All AI-assisted outputs were reviewed and verified by the authors
against the underlying source code, experimental results, and cited
literature where applicable.
The authors take full responsibility for the final content of this work.

\bibliographystyle{iclr2027_conference}
\bibliography{references}

@article{pandax2024signal,
  title={Signal response model in {PandaX-4T}},
  author={{PandaX Collaboration}},
  journal={Physical Review D},
  volume={110},
  pages={023029},
  year={2024},
  doi={10.1103/PhysRevD.110.023029}
}

@inproceedings{NEURIPS2020_55053683,
 author = {Tancik, Matthew and Srinivasan, Pratul and Mildenhall, Ben and Fridovich-Keil, Sara and Raghavan, Nithin and Singhal, Utkarsh and Ramamoorthi, Ravi and Barron, Jonathan and Ng, Ren},
 booktitle = {Advances in Neural Information Processing Systems},
 editor = {H. Larochelle and M. Ranzato and R. Hadsell and M.F. Balcan and H. Lin},
 pages = {7537--7547},
 publisher = {Curran Associates, Inc.},
 title = {Fourier Features Let Networks Learn High Frequency Functions in Low Dimensional Domains},
 url = {https://proceedings.neurips.cc/paper_files/paper/2020/file/55053683268957697aa39fba6f231c68-Paper.pdf},
 volume = {33},
 year = {2020}
}

@inproceedings{NEURIPS2020_53c04118,
 author = {Sitzmann, Vincent and Martel, Julien and Bergman, Alexander and Lindell, David and Wetzstein, Gordon},
 booktitle = {Advances in Neural Information Processing Systems},
 editor = {H. Larochelle and M. Ranzato and R. Hadsell and M.F. Balcan and H. Lin},
 pages = {7462--7473},
 publisher = {Curran Associates, Inc.},
 title = {Implicit Neural Representations with Periodic Activation Functions},
 url = {https://proceedings.neurips.cc/paper_files/paper/2020/file/53c04118df112c13a8c34b38343b9c10-Paper.pdf},
 volume = {33},
 year = {2020}
}

@InProceedings{Saragadam_2023_CVPR,
    author    = {Saragadam, Vishwanath and LeJeune, Daniel and Tan, Jasper and Balakrishnan, Guha and Veeraraghavan, Ashok and Baraniuk, Richard G.},
    title     = {WIRE: Wavelet Implicit Neural Representations},
    booktitle = {Proceedings of the IEEE/CVF Conference on Computer Vision and Pattern Recognition (CVPR)},
    month     = {June},
    year      = {2023},
    pages     = {18507-18516}
}

@InProceedings{Feng_2026_CVPR,
    author    = {Feng, Haoan and Aldana, Diana and Novello, Tiago and De Floriani, Leila},
    title     = {SASNet: Spatially-Adaptive Sinusoidal Networks for INRs},
    booktitle = {Proceedings of the IEEE/CVF Conference on Computer Vision and Pattern Recognition (CVPR)},
    month     = {June},
    year      = {2026},
    pages     = {41964-41973}
}

@InProceedings{Chen_2021_CVPR,
    author    = {Chen, Yinbo and Liu, Sifei and Wang, Xiaolong},
    title     = {Learning Continuous Image Representation With Local Implicit Image Function},
    booktitle = {Proceedings of the IEEE/CVF Conference on Computer Vision and Pattern Recognition (CVPR)},
    month     = {June},
    year      = {2021},
    pages     = {8628-8638}
}

@InProceedings{pmlr-v267-zhu25af,
  title = 	 {{SUICA}: Learning Super-high Dimensional Sparse Implicit Neural Representations for Spatial Transcriptomics},
  author =       {Zhu, Qingtian and Zheng, Yumin and Sang, Yuling and Zhan, Yifan and Zhu, Ziyan and Ding, Jun and Zheng, Yinqiang},
  booktitle = 	 {Proceedings of the 42nd International Conference on Machine Learning},
  pages = 	 {80448--80462},
  year = 	 {2025},
  editor = 	 {Singh, Aarti and Fazel, Maryam and Hsu, Daniel and Lacoste-Julien, Simon and Berkenkamp, Felix and Maharaj, Tegan and Wagstaff, Kiri and Zhu, Jerry},
  volume = 	 {267},
  series = 	 {Proceedings of Machine Learning Research},
  month = 	 {13--19 Jul},
  publisher =    {PMLR},
  url = 	 {https://proceedings.mlr.press/v267/zhu25af.html},
}

@ARTICLE{arssr,
  author={Wu, Qing and Li, Yuwei and Sun, Yawen and Zhou, Yan and Wei, Hongjiang and Yu, Jingyi and Zhang, Yuyao},
  journal={IEEE Journal of Biomedical and Health Informatics}, 
  title={An Arbitrary Scale Super-Resolution Approach for 3D MR Images via Implicit Neural Representation}, 
  year={2023},
  volume={27},
  number={2},
  pages={1004-1015},
  doi={10.1109/JBHI.2022.3223106}}

@InProceedings{Fang_2024_CVPR,
    author    = {Fang, Wei and Tang, Yuxing and Guo, Heng and Yuan, Mingze and Mok, Tony C. W. and Yan, Ke and Yao, Jiawen and Chen, Xin and Liu, Zaiyi and Lu, Le and Zhang, Ling and Xu, Minfeng},
    title     = {CycleINR: Cycle Implicit Neural Representation for Arbitrary-Scale Volumetric Super-Resolution of Medical Data},
    booktitle = {Proceedings of the IEEE/CVF Conference on Computer Vision and Pattern Recognition (CVPR)},
    month     = {June},
    year      = {2024},
    pages     = {11631-11641}
}

@InProceedings{pmlr-v267-shen25a,
  title = 	 {{PEINR}: A Physics-enhanced Implicit Neural Representation for High-Fidelity Flow Field Reconstruction},
  author =       {Shen, Liming and Deng, Liang and Bi, Chongke and Wang, Yu and Chen, Xinhai and Wang, Yueqing and Liu, Jie},
  booktitle = 	 {Proceedings of the 42nd International Conference on Machine Learning},
  pages = 	 {54364--54380},
  year = 	 {2025},
  editor = 	 {Singh, Aarti and Fazel, Maryam and Hsu, Daniel and Lacoste-Julien, Simon and Berkenkamp, Felix and Maharaj, Tegan and Wagstaff, Kiri and Zhu, Jerry},
  volume = 	 {267},
  series = 	 {Proceedings of Machine Learning Research},
  month = 	 {13--19 Jul},
  publisher =    {PMLR},
  url = 	 {https://proceedings.mlr.press/v267/shen25a.html},
}

@article{jiao2024ffeinr,
  title={{FFEINR}: Flow Feature-Enhanced Implicit Neural Representation for Spatiotemporal Super-Resolution},
  author={Jiao, Chenyue and Bi, Chongke and Yang, Lu},
  journal={Journal of Visualization},
  volume={27},
  number={2},
  pages={273--289},
  year={2024},
  doi={10.1007/s12650-024-00959-1},
  url={https://doi.org/10.1007/s12650-024-00959-1}
}

@article{aalbers2022nextgenerationliquidxenonobservatory,
    doi = {10.1088/1361-6471/ac841a},
    url = {https://doi.org/10.1088/1361-6471/ac841a},
    year = {2022},
    month = {dec},
    publisher = {IOP Publishing},
    volume = {50},
    number = {1},
    pages = {013001},
    author = {Aalbers, J and others},
    title = {A next-generation liquid xenon observatory for dark matter and neutrino physics},
    journal = {Journal of Physics G: Nuclear and Particle Physics},
}

@article{2020plank,
   title={Planck 2018 results: VI. Cosmological parameters},
   volume={641},
   ISSN={1432-0746},
   url={http://dx.doi.org/10.1051/0004-6361/201833910},
   DOI={10.1051/0004-6361/201833910},
   journal={Astronomy \& Astrophysics},
   publisher={EDP Sciences},
   author={{Planck Collaboration}},
   year={2020},
   month={Sept}, pages={A6}
}

@article{Qian_2025,
   title={Position reconstruction and surface background model for the PandaX-4T detector},
   volume={1077},
   ISSN={0168-9002},
   url={http://dx.doi.org/10.1016/j.nima.2025.170548},
   DOI={10.1016/j.nima.2025.170548},
   journal={Nuclear Instruments and Methods in Physics Research Section A: Accelerators, Spectrometers, Detectors and Associated Equipment},
   publisher={Elsevier BV},
   author={Qian, Zhicheng and others},
   year={2025},
   month=Aug, pages={170548} 
}

@article{Meng_2021,
   title={Dark Matter Search Results from the PandaX-4T Commissioning Run},
   volume={127},
   ISSN={1079-7114},
   url={http://dx.doi.org/10.1103/PhysRevLett.127.261802},
   DOI={10.1103/physrevlett.127.261802},
   number={26},
   journal={Physical Review Letters},
   publisher={American Physical Society (APS)},
   author={{PandaX-4T Collaboration}},
   year={2021},
   month=Dec 
}

@article{2022lowradioactive,
  author    = {{PandaX-4T Collaboration}},
  title     = {Low radioactive material screening and background control for the PandaX-4T experiment},
  journal   = {Journal of High Energy Physics},
  volume    = {2022},
  number    = {6},
  pages     = {147},
  year      = {2022},
  month     = {June},
  doi       = {10.1007/JHEP06(2022)147}
}

@article{Li_2024,
  title={Waveform simulation in PandaX-4T},
  author={Li, Jiafu and others},
  journal={Chinese Physics C},
  volume={48},
  number={7},
  pages={073001},
  year={2024},
  doi={10.1088/1674-1137/ad380f}
}

@article{PhysRevD.100.052014,
  title = {XENON1T dark matter data analysis: Signal reconstruction, calibration, and event selection},
  author = {{XENON Collaboration}},
  collaboration = {XENON Collaboration},
  journal = {Phys. Rev. D},
  volume = {100},
  issue = {5},
  pages = {052014},
  numpages = {18},
  year = {2019},
  month = {Sep},
  publisher = {American Physical Society},
  doi = {10.1103/PhysRevD.100.052014},
  url = {https://link.aps.org/doi/10.1103/PhysRevD.100.052014}
}

@article{PhysRevD.111.062006,
  title = {XENONnT analysis: Signal reconstruction, calibration, and event selection},
  author = {{XENON Collaboration}},
  collaboration = {XENON Collaboration},
  journal = {Phys. Rev. D},
  volume = {111},
  issue = {6},
  pages = {062006},
  numpages = {27},
  year = {2025},
  month = {Mar},
  publisher = {American Physical Society},
  doi = {10.1103/PhysRevD.111.062006},
  url = {https://link.aps.org/doi/10.1103/PhysRevD.111.062006}
}

@article{Akerib_2018,
doi = {10.1088/1748-0221/13/02/P02001},
url = {https://doi.org/10.1088/1748-0221/13/02/P02001},
year = {2018},
month = {feb},
publisher = {},
volume = {13},
number = {02},
pages = {P02001},
author = {{LUX Collaboration}},
title = {Position reconstruction in LUX},
journal = {Journal of Instrumentation},
}

@ARTICLE{10.3389/frai.2022.832909,
    
AUTHOR={Liang, Shixiao  and Higuera, Aaron  and Peters, Christina  and Roy, Venkat  and Bajwa, Waheed U.  and Shatkay, Hagit  and Tunnell, Christopher D. },
           
TITLE={Domain-Informed Neural Networks for Interaction Localization Within Astroparticle Experiments},
          
JOURNAL={Frontiers in Artificial Intelligence},
          
VOLUME={Volume 5 - 2022},
  
YEAR={2022},
  
URL={https://www.frontiersin.org/journals/artificial-intelligence/articles/10.3389/frai.2022.832909},
  
DOI={10.3389/frai.2022.832909},
  
ISSN={2624-8212},
}

@misc{lei2022implicitneuralrepresentationdifferentiable,
      title={Implicit Neural Representation as a Differentiable Surrogate for Photon Propagation in a Monolithic Neutrino Detector}, 
      author={Minjie Lei and Ka Vang Tsang and Sean Gasiorowski and Chuan Li and Youssef Nashed and Gianluca Petrillo and Olivia Piazza and Daniel Ratner and Kazuhiro Terao},
      year={2022},
      eprint={2211.01505},
      archivePrefix={arXiv},
      primaryClass={physics.ins-det},
      url={https://arxiv.org/abs/2211.01505}, 
}

@article{PhysRevD.111.L041301,
  title = {Enhancing events in neutrino telescopes through deep-learning-driven superresolution},
  author = {Yu, Felix J. and Kamp, Nicholas and Arg\"uelles, Carlos A.},
  journal = {Phys. Rev. D},
  volume = {111},
  issue = {4},
  pages = {L041301},
  numpages = {6},
  year = {2025},
  month = {Feb},
  publisher = {American Physical Society},
  doi = {10.1103/PhysRevD.111.L041301},
  url = {https://link.aps.org/doi/10.1103/PhysRevD.111.L041301}
}

@article{Erdmann2023,
  author  = {Erdmann, Johannes and van der Graaf, Aaron and Mausolf, Florian and Nackenhorst, Olaf},
  title   = {{SR-GAN for SR-gamma}: Super Resolution of Photon Calorimeter Images at Collider Experiments},
  journal = {The European Physical Journal C},
  volume  = {83},
  number  = {11},
  pages   = {1001},
  year    = {2023},
  doi     = {10.1140/epjc/s10052-023-12178-3},
  url     = {https://doi.org/10.1140/epjc/s10052-023-12178-3}
}

@inproceedings{
fathony2021multiplicative,
title={Multiplicative Filter Networks},
author={Rizal Fathony and Anit Kumar Sahu and Devin Willmott and J Zico Kolter},
booktitle={International Conference on Learning Representations},
year={2021},
url={https://openreview.net/forum?id=OmtmcPkkhT}
}

@inproceedings{lindell2021bacon,
author = {Lindell, David B. and Van Veen, Dave and Park, Jeong Joon and Wetzstein, Gordon},
title = {BACON: Band-limited coordinate networks for multiscale scene representation},
booktitle = {CVPR},
year={2022}
}

@INPROCEEDINGS{10655302,
  author={Liu, Zhen and Zhu, Hao and Zhang, Qi and Fu, Jingde and Deng, Weibing and Ma, Zhan and Guo, Yanwen and Cao, Xun},
  booktitle={2024 IEEE/CVF Conference on Computer Vision and Pattern Recognition (CVPR)}, 
  title={FINER: Flexible Spectral-Bias Tuning in Implicit NEural Representation by Variableperiodic Activation Functions}, 
  year={2024},
  volume={},
  number={},
  pages={2713-2722},
  doi={10.1109/CVPR52733.2024.00262}
}

@InProceedings{pmlr-v267-shi25a,
  title = 	 {Inductive Gradient Adjustment for Spectral Bias in Implicit Neural Representations},
  author =       {Shi, Kexuan and Chen, Hai and Zhang, Leheng and Gu, Shuhang},
  booktitle = 	 {Proceedings of the 42nd International Conference on Machine Learning},
  pages = 	 {54864--54891},
  year = 	 {2025},
  editor = 	 {Singh, Aarti and Fazel, Maryam and Hsu, Daniel and Lacoste-Julien, Simon and Berkenkamp, Felix and Maharaj, Tegan and Wagstaff, Kiri and Zhu, Jerry},
  volume = 	 {267},
  series = 	 {Proceedings of Machine Learning Research},
  month = 	 {13--19 Jul},
  publisher =    {PMLR},
  url = 	 {https://proceedings.mlr.press/v267/shi25a.html},
}

@ARTICLE{10015091,
  author={Xu, Junshen and Moyer, Daniel and Gagoski, Borjan and Iglesias, Juan Eugenio and Grant, P. Ellen and Golland, Polina and Adalsteinsson, Elfar},
  journal={IEEE Transactions on Medical Imaging}, 
  title={NeSVoR: Implicit Neural Representation for Slice-to-Volume Reconstruction in MRI}, 
  year={2023},
  volume={42},
  number={6},
  pages={1707-1719},
  doi={10.1109/TMI.2023.3236216}}

@article{Ye_2023,
doi = {10.1088/1361-6560/acfdf1},
url = {https://doi.org/10.1088/1361-6560/acfdf1},
year = {2023},
month = {oct},
publisher = {IOP Publishing},
volume = {68},
number = {20},
pages = {205020},
author = {Ye, Siqi and Shen, Liyue and Islam, Md Tauhidul and Xing, Lei},
title = {Super-resolution biomedical imaging via reference-free statistical implicit neural representation},
journal = {Physics in Medicine \& Biology},
}

@INPROCEEDINGS{9355293,
  author={Jiang, Chiyu “Max” and Esmaeilzadeh, Soheil and Azizzadenesheli, Kamyar and Kashinath, Karthik and Mustafa, Mustafa and Tchelepi, Hamdi A. and Marcus, Philip and Prabhat, Mr and Anandkumar, Anima},
  booktitle={SC20: International Conference for High Performance Computing, Networking, Storage and Analysis}, 
  title={MESHFREEFLOWNET: A Physics-Constrained Deep Continuous Space-Time Super-Resolution Framework}, 
  year={2020},
  volume={},
  number={},
  pages={1-15},
}

@article{TANG2024103874,
title = {STSR-INR: Spatiotemporal super-resolution for multivariate time-varying volumetric data via implicit neural representation},
journal = {Computers \& Graphics},
volume = {119},
pages = {103874},
year = {2024},
issn = {0097-8493},
doi = {https://doi.org/10.1016/j.cag.2024.01.001},
url = {https://www.sciencedirect.com/science/article/pii/S0097849324000013},
author = {Kaiyuan Tang and Chaoli Wang},
}

@article{Zhang_2021,
doi = {10.1088/1748-0221/16/11/P11040},
url = {https://doi.org/10.1088/1748-0221/16/11/P11040},
year = {2021},
month = {nov},
publisher = {IOP Publishing},
volume = {16},
number = {11},
pages = {P11040},
author = {{PandaX Collaboration}},
title = {Horizontal position reconstruction in PandaX-II},
journal = {Journal of Instrumentation},
}

@article{Liu2017,
  author  = {Liu, Jianglai and Chen, Xun and Ji, Xiangdong},
  title   = {Current Status of Direct Dark Matter Detection Experiments},
  journal = {Nature Physics},
  volume  = {13},
  number  = {3},
  pages   = {212--216},
  year    = {2017},
  doi     = {10.1038/nphys4039},
  url     = {https://doi.org/10.1038/nphys4039}
}

@article{Aprile2019,
  author  = {{XENON Collaboration}},
  title   = {Observation of Two-Neutrino Double Electron Capture in {$^{124}$Xe} with XENON1T},
  journal = {Nature},
  volume  = {568},
  number  = {7753},
  pages   = {532--535},
  year    = {2019},
  doi     = {10.1038/s41586-019-1124-4},
  url     = {https://doi.org/10.1038/s41586-019-1124-4}
}

@article{Ning2023,
  author  = {{PandaX Collaboration}},
  title   = {Limits on the Luminance of Dark Matter from Xenon Recoil Data},
  journal = {Nature},
  volume  = {618},
  number  = {7963},
  pages   = {47--50},
  year    = {2023},
  doi     = {10.1038/s41586-023-05982-0},
  url     = {https://doi.org/10.1038/s41586-023-05982-0}
}

@article{Chen2021BambooMC,
  author = {Chen, X. and Cheng, C. and Fu, M. and Giuliani, F. and Liu, J. and Lu, X. and Ji, X. and Qian, Z. and Qiao, H. and Wang, Q. and Xia, J. and Xie, P. and Yao, Y. and Zhang, H.},
  title   = {{BambooMC}---A {Geant4}-based Simulation Program for the {PandaX} Experiments},
  journal = {Journal of Instrumentation},
  volume  = {16},
  pages   = {T09004},
  year    = {2021},
  month   = {Sep},
  doi     = {10.1088/1748-0221/16/09/T09004},
  url     = {https://doi.org/10.1088/1748-0221/16/09/T09004}
}

@article{Luo_2024,
doi = {10.1088/1748-0221/19/05/P05021},
url = {https://doi.org/10.1088/1748-0221/19/05/P05021},
year = {2024},
month = {may},
publisher = {IOP Publishing},
volume = {19},
number = {05},
pages = {P05021},
author = {Luo, Lingyin and Fang, Deqing and Han, Ke and Huang, Di and Shang, Xiaofeng and Wang, Anqing and Wang, Qiuhong and Wang, Shaobo and Wang, Siguang and Xiao, Xiang and Yan, Binbin and Yan, Xiyu},
title = {Improvement on the linearity response of PandaX-4T with new photomultiplier tube bases},
journal = {Journal of Instrumentation},
}

@article{PhysRevLett.134.111802,
  title = {First Search for Light Dark Matter in the Neutrino Fog with XENONnT},
  author = {{XENON Collaboration}},
  collaboration = {XENON Collaboration},
  journal = {Phys. Rev. Lett.},
  volume = {134},
  issue = {11},
  pages = {111802},
  numpages = {9},
  year = {2025},
  month = {Mar},
  publisher = {American Physical Society},
  doi = {10.1103/PhysRevLett.134.111802},
  url = {https://link.aps.org/doi/10.1103/PhysRevLett.134.111802}
}

@article{PhysRevLett.131.041002,
  title = {First Dark Matter Search Results from the LUX-ZEPLIN (LZ) Experiment},
  author = {{LUX-ZEPLIN Collaboration}},
  collaboration = {LUX-ZEPLIN Collaboration},
  journal = {Phys. Rev. Lett.},
  volume = {131},
  issue = {4},
  pages = {041002},
  numpages = {11},
  year = {2023},
  month = {Jul},
  publisher = {American Physical Society},
  doi = {10.1103/PhysRevLett.131.041002},
  url = {https://link.aps.org/doi/10.1103/PhysRevLett.131.041002}
}

@article{Yan2026,
  author  = {Yan, Binbin and Huang, Di and Liu, Jianglai and Lu, Xiaoying and Wang, Anqing and Xiao, Mengjiao},
  title   = {Characterization of {Hamamatsu R11410-23} Photomultiplier Tubes and Performance in the {PandaX-4T} Detector},
  journal = {Radiation Detection Technology and Methods},
  year    = {2026},
  month   = {Aug},
  doi     = {10.1007/s41605-026-00709-x},
  url     = {https://doi.org/10.1007/s41605-026-00709-x}
}

@misc{HamamatsuR7057,
  author = {{Hamamatsu Photonics}},
  year = {n.d.},
  title  = {Photomultiplier Tube {R7057}},
  url    = {https://www.hamamatsu.com/us/en/product/optical-sensors/pmt/pmt_tube-alone/head-on-type/R7057.html},
  note   = {Accessed: 2026-09-22}
}

@article{PhysRevLett.130.261001,
  author  = {{PandaX Collaboration}},
  title   = {Search for Light Dark Matter with Ionization Signals in the
             PandaX-4T Experiment},
  journal = {Physical Review Letters},
  volume  = {130},
  pages   = {261001},
  year    = {2023},
  doi     = {10.1103/PhysRevLett.130.261001}
}

@inproceedings{idw,
author = {Shepard, Donald},
title = {A two-dimensional interpolation function for irregularly-spaced data},
year = {1968},
isbn = {9781450374866},
publisher = {Association for Computing Machinery},
address = {New York, NY, USA},
url = {https://doi.org/10.1145/800186.810616},
doi = {10.1145/800186.810616},
booktitle = {Proceedings of the 1968 23rd ACM National Conference},
pages = {517–524},
numpages = {8},
series = {ACM '68}
}

@misc{HamamatsuR13089,
  author = {{Hamamatsu Photonics}},
  year = {n.d.},
  title  = {Photomultiplier Tube {R13089}},
  url    = {https://www.hamamatsu.com/us/en/product/optical-sensors/pmt/pmt_tube-alone/head-on-type/R13089.html},
  note   = {Accessed: 2026-11-12}
}

@misc{HamamatsuR4998,
  author = {{Hamamatsu Photonics}},
  year = {n.d.},
  title  = {Photomultiplier Tube {R4998}},
  url    = {https://www.hamamatsu.com/us/en/product/optical-sensors/pmt/pmt_tube-alone/head-on-type/R4998.html},
  note   = {Accessed: 2026-11-12}
}
\appendix
\section*{Appendix}

This appendix supplements the benchmark construction in
Section~\ref{sec:benchmark}, the method in
Section~\ref{sec:method}, and the evaluation in
Sections~\ref{sec:experiments} and~\ref{sec:ablations}.


\section{Detector and Benchmark Details}
\label{app:detector_benchmark}


\subsection{Signal Formation and Detector Readout}
\label{app:signal_formation}

PandaX-4T is a dual-phase liquid-xenon time-projection chamber (TPC)
designed for rare-event searches, with weakly interacting massive
particles (WIMPs) among its primary physics targets.
The detector response itself, however, is not specific to dark matter:
energy depositions in liquid xenon can arise from candidate dark-matter
interactions as well as ordinary radioactive backgrounds, neutrons,
calibration sources, and neutrino-induced interactions
~\citep{aalbers2022nextgenerationliquidxenonobservatory}.
BambooSR therefore operates on the detector signal representation rather
than on a particular particle identity.

An interaction in liquid xenon produces both prompt scintillation photons
and ionization electrons.
The prompt scintillation forms the primary signal, S1, whereas the
ionization electrons drift upward under the electric field and are
extracted into the gaseous xenon, where proportional electroluminescence
produces the delayed secondary signal, S2
~\citep{aalbers2022nextgenerationliquidxenonobservatory}.
The S1--S2 time separation provides information along the drift direction,
while the S2 light distribution is used to reconstruct the transverse
interaction position~\citep{Meng_2021,Qian_2025}.

\begin{figure}[!htbp]
    \centering
    \includegraphics[width=0.58\linewidth]{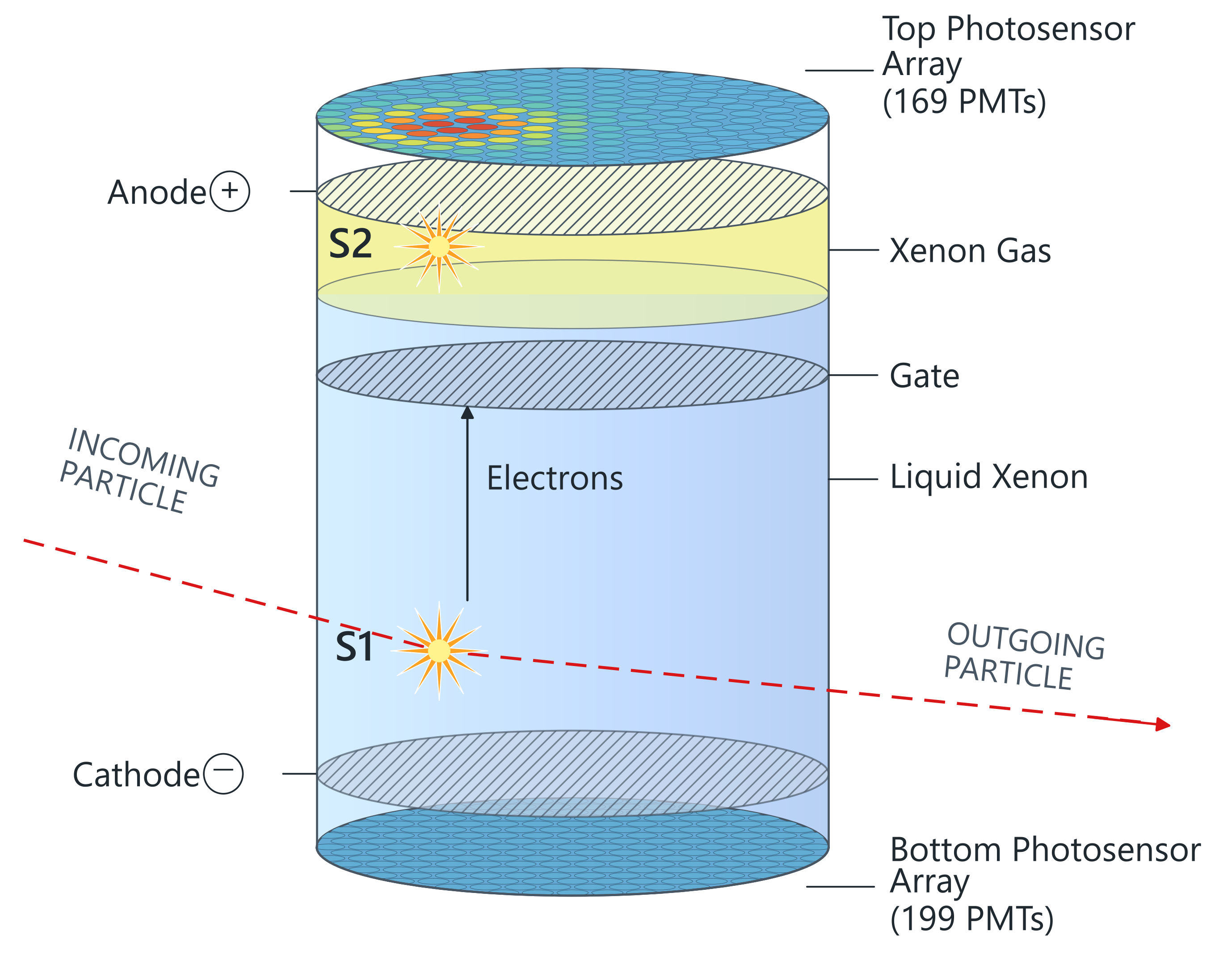}
    \caption{
    S1 and S2 signal formation in the PandaX-4T TPC. Adapted from \citet{aalbers2022nextgenerationliquidxenonobservatory},
    Fig.~4, under the
    \href{https://creativecommons.org/licenses/by/4.0/}
    {CC BY 4.0 license}.
    }
    \label{fig:app_s1s2}
\end{figure}

For transverse position reconstruction, S2 provides the relevant spatial
signature for this work.
The ionization electrons drift approximately along the vertical electric
field while retaining the transverse coordinates of the original
interaction.
After extraction into the gas phase, the resulting electroluminescence is
generated near the liquid--gas interface above the interaction position,
producing a localized light pattern across the top photosensor array.
PandaX-4T consequently reconstructs the horizontal position from the
top-array S2 charge pattern~\citep{Meng_2021,Qian_2025}.
Fig.~\ref{fig:app_s1s2} summarizes the signal-formation process underlying
the input representation used by BambooSR.


\subsection{PandaX-4T Detector and Sensing Geometry}
\label{app:detector_geometry}

\begin{figure}[!htbp]
    \centering
    \includegraphics[width=0.60\linewidth]{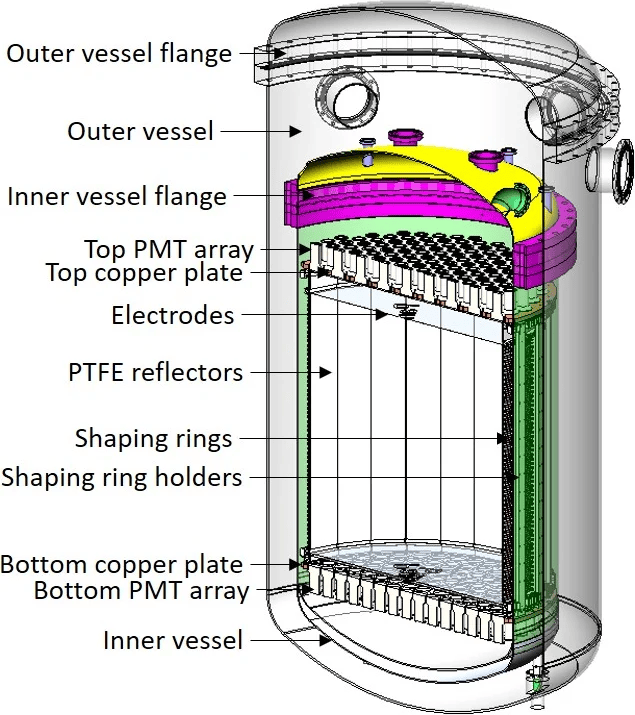}
    \caption{
    Layout of the PandaX-4T detector.
    Reproduced from \citet{2022lowradioactive}, Fig.~1,
    under the \href{https://creativecommons.org/licenses/by/4.0/}
    {CC BY 4.0 license}.
    }
    \label{fig:app_pandax_structure}
\end{figure}

The PandaX-4T TPC contains approximately 3.7 tonnes of liquid xenon in
its sensitive volume and is bounded by reflective PTFE panels and
electrodes that establish the drift and extraction fields
~\citep{Luo_2024}.
Three-inch Hamamatsu R11410-23 PMTs are installed above and below the
active xenon volume, with 169 PMTs in the top array and 199 PMTs in the
bottom array~\citep{Luo_2024}.
An overview of the detector structure is shown in
Fig.~\ref{fig:app_pandax_structure}.

Although both PMT arrays collect scintillation light, their roles in
event reconstruction are different.
The S2 light pattern is more concentrated on the top array and varies
strongly with the transverse interaction position, making it the primary
input for horizontal position reconstruction.
The bottom array receives a more spatially uniform S2 response and is
used primarily for energy reconstruction~\citep{Luo_2024}.
Accordingly, the present study uses the 169-channel top-array S2 readout
as its observed detector input.

The physical LR and virtual HR configurations considered in this work
form \emph{co-centered heterogeneous sensing layouts} over the same
circular readout region.
They share the detector center and sensing domain but differ in sensor
footprint, channel count, sensor-center locations, and spatial sampling
density.
In particular, the HR configuration is not a nested pixel grid or a
fixed $2\times$/$4\times$ magnification of the LR layout.
This distinction motivates representing the underlying S2 response as a
continuous field that can be integrated over different finite-area
sensor geometries.
The construction of the paired LR--HR measurements is detailed in
Section~\ref{app:pair_construction}.

\subsection{Photon-Level LR--HR Pair Construction}
\label{app:pair_construction}

The physical PandaX-4T top array provides only one fixed sensing
configuration, so a denser sensor readout cannot be acquired
simultaneously for the same real interaction.
We therefore construct paired LR--HR supervision from photon-level
BambooMC simulation rather than from image-space interpolation.

For each simulated event, photon landing positions on the top readout
plane are retained before channel aggregation.
The same propagated photon realization is then read out under two
sensor geometries.
Photons falling within the physical 169-PMT photocathodes form the LR
observation, while the same stored photon coordinates are independently
aggregated over a virtual 1,261-channel geometry to form the HR target.
LR and HR are therefore two geometry-derived finite-area readouts of
the same propagated photon realization, rather than a low-resolution
image and an interpolated or synthetically resized counterpart.

The virtual HR geometry is anchored to a physically available smaller
photosensor rather than to an arbitrary image-scale factor.
We use the Hamamatsu R7057 as a geometric reference.
Its manufacturer specification gives a 28-mm tube diameter and a
25-mm active photocathode diameter, substantially smaller than the
76-mm tube and approximately 64-mm active photocathode of the
R11410 family used in PandaX-4T
~\citep{HamamatsuR7057,Yan2026}.
Packing this smaller active footprint over the same circular readout
region yields 1,261 virtual channels.
The resulting HR configuration is therefore determined by a
physically realizable sensor scale rather than by choosing a
conventional $2\times$ or $4\times$ image magnification factor.

Importantly, the R7057 is used only to define the virtual sensor
footprint and layout.
The HR labels do not simulate a separate R7057-specific
photo-detection chain.
Instead, they are obtained by counting the same propagated photon
coordinates within the virtual photocathode regions.
R7057-specific quantum efficiency, collection efficiency, gain, and
electronics response are therefore not modeled in the HR target.
The HR labels should consequently be interpreted as geometry-derived
virtual sensor counts rather than as a complete simulation of a
small-PMT detector readout.

Because the physical LR and virtual HR layouts have different
photocathode footprints and spatial coverage, their total sensor counts
are not constrained to be identical for the same photon realization.
Together, the two arrays form co-centered heterogeneous sensing layouts
that share the detector center and readout domain but differ in sensor
footprint, channel count, and sampling locations.

This construction motivates the continuous representation adopted by
BambooSR.
Rather than predicting a fixed HR vector directly, the model
reconstructs an event-conditioned signal field and obtains each sensor
response by integrating the field over its finite photocathode region.

\subsection{Masking, Signal-Yield Variation, and Dataset Splits}
\label{app:data_alignment}

A fixed channel ordering is used throughout data preparation,
training, and evaluation so that PMT counts, sensor coordinates,
and detector identities remain aligned.
The non-operational physical PMT is masked only in the observed LR
input, before the event total and charge centroid used by BambooSR
are computed.
The corresponding spatial region remains fully supervised in the
virtual HR target, and all 1,261 HR channels contribute to training.
The masked region therefore provides a direct test of whether the
model can infer signal structure that is not locally observed by the
physical LR array.

The simulated benchmark contains 11,289 source positions.
At each position, we generate ten independent events with stochastic
photon realizations and varying signal strength.
For each event, a nominal PE-equivalent light-yield scale is sampled
uniformly from 100 to 5,000~PE.
This nominal scale is converted to the number of emitted optical
photons using the empirical 6.5\% conversion adopted in the simulation
before photon propagation.

The 100--5,000~PE interval therefore specifies the simulation input
scale rather than a hard bound on the final LR or virtual HR sensor
counts.
After propagation, the realized readouts are determined by the
stochastic photon landing coordinates together with the corresponding
photocathode geometry.
Consequently, the final LR or HR total can fall outside the nominal
generation interval, and the LR and HR totals need not match for the
same propagated photon realization.

The lower end of this nominal light-yield range is deliberately
included to expose the model to weak-signal conditions, where limited
photon statistics make spatial reconstruction more difficult.
This regime is scientifically relevant to low-energy rare-event
searches.
For context, the PandaX-4T light-dark-matter analysis selected
ionization-only events with S2 signals of only 60--200~PE
~\citep{PhysRevLett.130.261001}.
The nominal generation scale used in our simulation is not defined as
the same detector-level observable interval.
Rather, its lower end is intended to provide substantial exposure to
weak-signal realizations, while the broader range prevents the learned
representation from being restricted to a single signal scale.

Generating multiple realizations at each spatial location also
prevents the benchmark from reducing to a deterministic mapping
between source position and sensor pattern.
Events generated at the same coordinate can differ in signal scale,
photon propagation, and resulting sensor counts.
However, because these events share the same underlying spatial
condition, randomly splitting individual events would allow nearly
identical source locations to appear in both training and evaluation.
We therefore partition the benchmark by source position rather than by
event.
The resulting split contains 90,330 training events, 11,280 validation
events, and 11,280 held-out test events, with no source position shared
across partitions.

Simulated interaction coordinates are retained only as evaluation
metadata and are never supplied to the SR model as an inference input
or position-supervision target.
The real PandaX-4T Run~2 wall events are likewise excluded from
supervised SR training and are reserved for downstream real-data
position-reconstruction evaluation.
\section{Model Details and Design Insights}
\label{app:model_details}


\subsection{Event Conditioning and INR Backbone}
\label{app:event_conditioning}

BambooSR is a shared conditional implicit neural representation (INR)
across events, rather than a separate network fitted independently to
each event.
Let $\widetilde{\mathbf q}_e\in\mathbb{R}_{\geq 0}^{169}$ denote the
masked LR readout of event $e$, and define the observed event total as
\begin{equation}
    Q_e = \sum_{i=1}^{169} \widetilde q_{e,i}.
\end{equation}
The event encoder receives the normalized channel fractions together
with a compressed representation of the total signal,
\begin{equation}
    \mathbf z_e =
    E_{\phi}
    \left(
    \left[
    \frac{\widetilde{\mathbf q}_e}{\max(Q_e,\epsilon)},
    \frac{\log(1+Q_e)}{10}
    \right]
    \right),
\end{equation}
where $\mathbf z_e\in\mathbb{R}^{32}$.
The encoder consists of a $170\!\rightarrow\!128$ linear layer,
a ReLU activation, and a $128\!\rightarrow\!32$ linear layer.

Spatial coordinates are represented using fixed Gaussian Fourier
features following \citet{NEURIPS2020_55053683}.
For a query coordinate $\mathbf u=(x,y)$ in millimeters, the coordinate
is normalized by $S=650$~mm and projected using 64 fixed Gaussian
frequencies with standard deviation 3.
The sine and cosine responses are concatenated to form a
128-dimensional coordinate representation $\gamma(\mathbf u)$.

The base conditional INR takes
$[\gamma(\mathbf u),\mathbf z_e]$ as input and uses three
width-128 ReLU hidden layers followed by a scalar Softplus output.
The network parameters are shared across all events, while
$\mathbf z_e$ conditions the reconstructed field on the observed
S2 pattern.


\subsection{Event-Dependent Physics Context}
\label{app:physics_context}

The physics branch first predicts an event-dependent context from the
latent representation $\mathbf z_e$.
A linear head
\begin{equation}
    P_{\xi}:\mathbb{R}^{32}\rightarrow\mathbb{R}^{6}
\end{equation}
produces six values $\mathbf p_e$.
These six head outputs should be distinguished from the six
query-dependent physics features introduced below.

The first two head outputs define a bounded correction to the
charge-weighted center of gravity (COG), yielding an effective source
location
\begin{equation}
    \mathbf s_e =
    \sum_i
    \frac{\widetilde q_{e,i}}
         {\max(Q_e,\epsilon)}
    \mathbf c_i
    +
    120\,
    \tanh
    \left(
    \mathbf p_e^{(1:2)}
    \right),
\end{equation}
where $\mathbf c_i$ denotes the center of LR sensor $i$.
The simulated truth interaction coordinate is not used in this
construction.

The remaining four head outputs are mapped to positive or bounded
event-dependent response parameters,
\begin{align}
    h_e &=
    10+100\,\mathrm{softplus}(p_e^{(3)}),\\
    \tau_e &=
    10+100\,\mathrm{softplus}(p_e^{(4)}),\\
    \sigma_e &=
    10+100\,\mathrm{softplus}(p_e^{(5)}),\\
    \rho_e &=
    \mathrm{sigmoid}(p_e^{(6)}).
\end{align}
Here $h_e$ controls the effective direct-response height,
$\tau_e$ controls the source-to-boundary mixing scale,
$\sigma_e$ controls the spatial spread of the boundary response,
and $\rho_e$ controls the mixture between localized and diffuse
boundary components.

The physics head is initialized so that the learned source correction
is initially zero and the transformed response parameters are
approximately
\begin{equation}
    h_e=50~\mathrm{mm},
    \qquad
    \tau_e=200~\mathrm{mm},
    \qquad
    \sigma_e=230~\mathrm{mm},
    \qquad
    \rho_e\simeq0.10.
\end{equation}
These quantities are learnable effective parameters and are not
interpreted as independently calibrated detector constants.


\subsection{Query-Dependent Physics Features}
\label{app:physics_features}

Given the effective source $\mathbf s_e$ and a query location
$\mathbf u$, BambooSR constructs six query-dependent physics features.
The direct-response component is
\begin{equation}
    D_e(\mathbf u)
    =
    \frac{h_e}
    {2\pi
    \left(
    \|\mathbf u-\mathbf s_e\|^2+h_e^2
    \right)^{3/2}}.
\end{equation}

To describe boundary-dependent behavior, we place 24 fixed reference
anchors uniformly on a circle of radius
$R=592.5$~mm.
The source-to-anchor mixing weights are
\begin{equation}
    \pi_{e,k}
    =
    \frac{
    \exp
    \left(
    -\|\mathbf b_k-\mathbf s_e\|^2/
    (2\tau_e^2)
    \right)}
    {\sum_{\ell}
    \exp
    \left(
    -\|\mathbf b_{\ell}-\mathbf s_e\|^2/
    (2\tau_e^2)
    \right)},
\end{equation}
where $\mathbf b_k$ denotes boundary anchor $k$.
Each anchor contributes a Gaussian spatial kernel,
\begin{equation}
    K_{e,k}(\mathbf u)
    =
    \frac{
    \exp
    \left(
    -\|\mathbf u-\mathbf b_k\|^2/
    (2\sigma_e^2)
    \right)}
    {2\pi\sigma_e^2}.
\end{equation}
The localized boundary response is
\begin{equation}
    H^{\mathrm{local}}_e(\mathbf u)
    =
    \sum_k
    \pi_{e,k}
    K_{e,k}(\mathbf u),
\end{equation}
and the full phenomenological boundary response is
\begin{equation}
    H_e(\mathbf u)
    =
    (1-\rho_e)
    H^{\mathrm{local}}_e(\mathbf u)
    +
    \frac{\rho_e}{\pi R^2}.
\end{equation}

The final six-dimensional physics feature vector is
\begin{equation}
\boldsymbol{\psi}_e(\mathbf u)
=
\left[
\frac{u_x-s_{e,x}}{S},
\frac{u_y-s_{e,y}}{S},
\log\!\left(1+D_e(\mathbf u)S^2\right),
\log\!\left(1+H_e(\mathbf u)S^2\right),
\frac{R-\|\mathbf u\|}{S},
\frac{R-\|\mathbf s_e\|}{S}
\right],
\label{eq:app_physics_features}
\end{equation}
with $S=650$~mm.

The six components therefore correspond to:
(i) source-relative displacement in $x$,
(ii) source-relative displacement in $y$,
(iii) compressed direct response,
(iv) compressed boundary response,
(v) the signed radial gap of the query location to the reference circle,
and
(vi) the signed radial gap of the effective source to the same reference
circle.

These features are phenomenological inductive biases rather than a
calibrated photon-acceptance function or a complete optical transport
model.
In particular, $R$ defines a reference geometry for constructing the
features; it is not imposed as a hard boundary on the reconstructed
continuous field.


\subsection{Feature-Level Physics Adaptation}
\label{app:feature_adapter}

The physics information is injected into the INR through an additive
feature adapter rather than through a multiplicative output template
or a hard physical constraint.
For each event and query point, the adapter receives
\begin{equation}
    [\mathbf z_e,\boldsymbol{\psi}_e(\mathbf u)]
    \in \mathbb{R}^{38}
\end{equation}
and applies
\begin{equation}
    A_{\eta}:
    38
    \rightarrow
    32
    \xrightarrow{\mathrm{SiLU}}
    128.
\end{equation}

Let the first linear transformation of the conditional INR be
\begin{equation}
    \mathbf h^{(0)}_e(\mathbf u)
    =
    W_0
    [\gamma(\mathbf u),\mathbf z_e]
    +
    \mathbf b_0.
\end{equation}
BambooSR adds the adapter output directly to this first hidden
preactivation,
\begin{equation}
    \widetilde{\mathbf h}^{(0)}_e(\mathbf u)
    =
    \mathbf h^{(0)}_e(\mathbf u)
    +
    A_{\eta}
    \left(
    [\mathbf z_e,\boldsymbol{\psi}_e(\mathbf u)]
    \right),
\end{equation}
before the first ReLU activation.

Only the final linear layer of the adapter is initialized to zero.
Consequently, at initialization the adapter contributes zero and the
network reproduces the behavior of the underlying conditional INR.
During joint optimization, the model can learn how strongly the
physics-derived features should alter the hidden representation.

This construction treats physics as a soft inductive bias:
the analytical features provide structured information about
source-relative geometry, direct response, and boundary response,
while the learned INR remains free to compensate for discrepancies
between the phenomenological features and the simulated detector
response.


\subsection{Finite-Area Sensor Readout}
\label{app:finite_area_readout}

The INR produces a nonnegative continuous response
$f_{\theta}(\mathbf u\mid\widetilde{\mathbf q}_e)$.
For continuous-field visualization in physical units, we define
\begin{equation}
    \lambda_{\theta}
    (\mathbf u\mid\widetilde{\mathbf q}_e)
    =
    \frac{Q_e}{A_{\mathrm{ref}}}
    f_{\theta}
    (\mathbf u\mid\widetilde{\mathbf q}_e),
\end{equation}
where
\begin{equation}
    A_{\mathrm{ref}}
    =
    169\pi(32~\mathrm{mm})^2.
\end{equation}
Thus $\lambda_{\theta}$ has units of PE/mm$^2$, whereas the internal
network response $f_{\theta}$ is a normalized nonnegative field.

A PMT measurement is not treated as a point sample at the sensor
center.
Instead, each virtual HR photocathode is represented by 128
precomputed deterministic quadrature points
$\mathbf u_{j,s}$ with physical area weights $\alpha_{j,s}$.
Defining
\begin{equation}
    w_{j,s}
    =
    \frac{\alpha_{j,s}}{A_{\mathrm{ref}}},
\end{equation}
the predicted count of HR channel $j$ is
\begin{align}
    \mu_{e,j}
    &\approx
    \sum_s
    \alpha_{j,s}
    \lambda_{\theta}
    (\mathbf u_{j,s}\mid\widetilde{\mathbf q}_e)
    \\
    &=
    Q_e
    \sum_s
    w_{j,s}
    f_{\theta}
    (\mathbf u_{j,s}\mid\widetilde{\mathbf q}_e).
\end{align}

The same finite-area readout operator is used for BambooSR and the
continuous neural baselines.
Multiplication by $Q_e$ restores event-level signal scale, but does
not constrain the sum of predicted HR counts to equal the observed
LR total.
Likewise, the continuous response is nonnegative but is not normalized
to integrate to unity.


\subsection{Training Loss and Optimization}
\label{app:optimization}

Training uses the paired simulated HR channel counts.
For a sampled set of event--channel pairs $\mathcal S$, the loss is
the Poisson negative log-likelihood
\begin{equation}
    \mathcal L_{\mathrm{HR}}
    =
    \frac{1}{|\mathcal S|}
    \sum_{(e,j)\in\mathcal S}
    \left[
    \mu_{e,j}
    -
    y_{e,j}
    \log
    \left(
    \max(\mu_{e,j},10^{-8})
    \right)
    \right],
\end{equation}
where the target-only $\log(y_{e,j}!)$ term is omitted because it does
not affect optimization.
No LR-consistency loss, residual penalty, or auxiliary physics loss is
used in the final model; the encoder, INR backbone, physics head, and
adapter are optimized jointly through the HR count loss.

BambooSR is trained with Adam at a learning rate of $10^{-4}$ and a
batch size of 8.
For each training minibatch, 32 of the 1,261 HR channels are sampled
per event to reduce computation and memory use.
Validation evaluates the complete HR layout, processed in chunks of
64 channels.
Gradients are clipped to a maximum norm of 1.

Training uses a maximum budget of 160 epochs.
A ReduceLROnPlateau scheduler reduces the learning rate by a factor of
0.5 after five validation epochs without improvement.
Early stopping uses a patience of 15 epochs, and the best checkpoint is
updated only when the validation Poisson NLL improves by more than
$10^{-4}$.
The reported BambooSR model is selected by validation NLL.
The experiments use random seed 42.

\begin{table}[!htbp]
    \centering
    \caption{
    Main architecture and optimization settings of BambooSR.
    }
    \label{tab:app_bamboo_config}
    \small
    \renewcommand{\arraystretch}{1.08}
    \setlength{\tabcolsep}{7pt}
    \begin{tabular}{ll}
        \toprule
        \textbf{Component} & \textbf{Setting} \\
        \midrule
        Event latent dimension & 32 \\
        INR hidden width & 128 \\
        INR hidden layers & 3 \\
        Fourier frequencies & 64 \\
        Fourier feature dimension & 128 \\
        Fourier scale $\sigma$ & 3 \\
        Coordinate scale $S$ & 650 mm \\
        Physics-head outputs & 6 \\
        Physics-feature dimension & 6 \\
        Boundary anchors & 24 \\
        Reference radius $R$ & 592.5 mm \\
        Adapter & $38\!\rightarrow\!32\!\rightarrow\!128$ \\
        HR quadrature points / channel & 128 \\
        Optimizer & Adam \\
        Learning rate & $10^{-4}$ \\
        Batch size & 8 \\
        Sampled HR channels / event & 32 \\
        Maximum epochs & 160 \\
        Early-stopping patience & 15 \\
        LR-scheduler patience & 5 \\
        LR-scheduler factor & 0.5 \\
        Gradient clipping & 1 \\
        Random seed & 42 \\
        Checkpoint criterion & Validation Poisson NLL \\
        \bottomrule
    \end{tabular}
\end{table}


\section{Baseline Implementations and Controlled Variants}
\label{app:baselines}

We compare BambooSR with two complementary groups of baselines.
The first consists of deterministic geometry-based mappings that do
not learn from paired simulation.
These methods test how much of the LR--HR reconstruction problem can
be explained by sensor geometry alone.
The second group consists of neural implicit representations with
different coordinate parameterizations, allowing us to compare
BambooSR against established INR architectures under the same
event-conditioned continuous-field task.

We additionally construct two controlled variants of BambooSR to
separate the contribution of the proposed physics features from that
of additional learnable capacity.
Unless otherwise stated, all learned methods use the same aligned LR
inputs, source-position-grouped data partitions, masked physical
channel, virtual HR geometry, and HR supervision.
Continuous neural models are converted to HR sensor counts through the
same finite-area observation operator described in
Appendix~\ref{app:finite_area_readout}.


\subsection{Geometry-Based Baselines}
\label{app:geometry_baselines}

We include three training-free geometry-based baselines:
Nearest, inverse-distance weighting (IDW), and Area.
These methods operate directly on the observed LR measurements and the
known LR and HR sensor geometries, without fitting to paired HR
simulation.
They represent two distinct assumptions about the detector readout:
Nearest and IDW treat LR measurements as samples associated with sensor
centers, whereas Area explicitly models the finite spatial support of
the photocathodes.

Let $\mathbf q^{\mathrm{LR}}\in\mathbb{R}^{169}$ denote the aligned LR
readout, let $\mathbf c_i^{\mathrm{LR}}$ and
$\mathbf c_j^{\mathrm{HR}}$ denote LR and HR sensor centers, and let
$\mathcal V$ denote the set of valid LR channels after excluding the
non-operational PMT.
The LR and HR photocathode radii are
\begin{equation}
    r_{\mathrm{LR}}=32~\mathrm{mm},
    \qquad
    r_{\mathrm{HR}}=12.5~\mathrm{mm}.
\end{equation}

\paragraph{Nearest.}
For each HR sensor $j$, Nearest selects the closest valid LR sensor
\begin{equation}
    i_j^{*}
    =
    \arg\min_{i\in\mathcal V}
    \left\|
    \mathbf c_j^{\mathrm{HR}}
    -
    \mathbf c_i^{\mathrm{LR}}
    \right\|_2 .
\end{equation}
The corresponding LR measurement is then rescaled by the photocathode
area ratio,
\begin{equation}
    \widehat q_j^{\mathrm{HR}}
    =
    q_{i_j^{*}}^{\mathrm{LR}}
    \left(
    \frac{r_{\mathrm{HR}}}{r_{\mathrm{LR}}}
    \right)^2 .
\end{equation}
This produces a piecewise-constant spatial reconstruction based only
on the nearest sensor center.

\paragraph{Inverse-distance weighting.}
IDW uses the four nearest valid LR sensors for each HR sensor.
Following the inverse-distance interpolation principle of
\citet{idw}, we use inverse-squared center-to-center distances.
Let $\mathcal N_j^{(4)}$ denote the four nearest LR sensors to HR
sensor $j$ and
\begin{equation}
    d_{ji}
    =
    \left\|
    \mathbf c_j^{\mathrm{HR}}
    -
    \mathbf c_i^{\mathrm{LR}}
    \right\|_2 .
\end{equation}
The normalized interpolation weights are
\begin{equation}
    \alpha_{ji}
    =
    \frac{
    \max(d_{ji},\epsilon_d)^{-2}
    }{
    \sum_{k\in\mathcal N_j^{(4)}}
    \max(d_{jk},\epsilon_d)^{-2}
    },
    \qquad
    \epsilon_d=10^{-6}.
\end{equation}
The HR prediction is
\begin{equation}
    \widehat q_j^{\mathrm{HR}}
    =
    \left(
    \frac{r_{\mathrm{HR}}}{r_{\mathrm{LR}}}
    \right)^2
    \sum_{i\in\mathcal N_j^{(4)}}
    \alpha_{ji}
    q_i^{\mathrm{LR}} .
\end{equation}
Thus, Nearest and IDW both reconstruct the HR readout from
sensor-center proximity and account for the different sensor sizes
through a global photocathode-area scaling factor.

\paragraph{Area.}
The Area baseline instead treats both LR and HR photocathodes as finite
circular sensing regions.
For every LR--HR pair, we compute the geometric intersection area
\begin{equation}
    A_{ji}
    =
    \operatorname{Area}
    \left[
    B
    \left(
    \mathbf c_j^{\mathrm{HR}},
    r_{\mathrm{HR}}
    \right)
    \cap
    B
    \left(
    \mathbf c_i^{\mathrm{LR}},
    r_{\mathrm{LR}}
    \right)
    \right],
\end{equation}
where $B(\mathbf c,r)$ denotes a disk centered at $\mathbf c$ with
radius $r$.
The corresponding transfer coefficient is
\begin{equation}
    M_{ji}^{\mathrm{area}}
    =
    \frac{A_{ji}}
    {\pi r_{\mathrm{LR}}^2}.
\end{equation}
Coefficients associated with the masked LR channel are set to zero,
and the predicted HR count is
\begin{equation}
    \widehat q_j^{\mathrm{HR}}
    =
    \sum_{i\in\mathcal V}
    M_{ji}^{\mathrm{area}}
    q_i^{\mathrm{LR}} .
\end{equation}

This construction corresponds to assuming that the measured signal
within each LR photocathode is spatially uniform and redistributing
that signal according to the fractional photocathode overlap with each
HR sensor.
Unlike Nearest and IDW, Area does not use center-to-center
interpolation and does not require an additional global area-rescaling
factor, because the finite sensor supports enter the mapping directly.

Together, the three baselines provide complementary non-learning
references.
Nearest and IDW test whether point-based spatial interpolation is
sufficient, whereas Area tests whether finite-support geometry alone
can explain the change in sensing layout.
None of the three methods learns event-dependent signal structure or
models event-dependent direct and boundary responses.


\subsection{Neural INR Baselines}
\label{app:neural_baselines}

We further compare BambooSR with four neural implicit representations:
FFN, SIREN, WIRE, and SASNet.
Each model is adapted to the same event-conditioned detector
reconstruction task.
The masked LR event is encoded into an event representation, while the
spatial decoder defines a continuous field over the detector plane.
Predicted HR counts are then obtained through the same finite-area
readout geometry used by BambooSR.

\paragraph{Fourier Feature Network (FFN).}
We use a Fourier Feature Network (FFN) baseline based on the positional
encoding of \citet{NEURIPS2020_55053683}.
FFN is the closest generic INR baseline to BambooSR.
It uses the same conditional event-encoding formulation and fixed
Gaussian Fourier coordinate representation, but contains no physics
head, physics-derived features, or feature adapter.

The event latent and Fourier-encoded query coordinate are concatenated
and decoded by a ReLU MLP into a nonnegative continuous field.
Because BambooSR retains this conditional FFN backbone and augments it
with the physics-aware feature pathway, the FFN comparison directly
tests whether the proposed physics adaptation provides information
beyond the underlying continuous Fourier representation.

\paragraph{SIREN.}
SIREN~\citep{NEURIPS2020_53c04118} represents continuous signals using
sinusoidal activation functions instead of fixed Fourier encoding
followed by a ReLU decoder.
We adapt SIREN to the same conditional setting by coupling its
coordinate representation with the LR-derived event latent.
The resulting model predicts an event-conditioned continuous field,
which is integrated over the same HR photocathodes used for the other
neural baselines.

This comparison therefore changes the coordinate representation and
decoder family while preserving the detector input, HR supervision,
and finite-area observation task.

\paragraph{WIRE.}
WIRE~\citep{Saragadam_2023_CVPR} represents continuous signals using
complex Gabor wavelets, combining oscillatory structure with spatially
localized envelopes.
We adapt WIRE to the same event-conditioned detector reconstruction
setting.

The final implementation uses three complex-Gabor layers with complex
width 90, frequency parameter $\omega=10$, and scale parameter 5.
To prevent large event-conditioning values from excessively
attenuating the Gabor response, the event latent supplied to the WIRE
decoder is bounded as
\begin{equation}
    \widetilde{\mathbf z}_e
    =
    0.25
    \tanh
    \left(
    \frac{\mathbf z_e}{0.25}
    \right).
\end{equation}
The encoder and decoder are optimized with learning rates of
$10^{-4}$ and $5\times10^{-4}$, respectively.
These settings are architecture-specific stabilization choices; the
dataset, masking, HR geometry, supervision, and evaluation protocol
remain unchanged.

\paragraph{SASNet.}
We additionally evaluate SASNet~\citep{Feng_2026_CVPR}, a recent INR
architecture with adaptive spatial representation components.
We port the released SASNet design to our event-conditioned continuous
field interface while retaining its backbone and grid/mask components.
Because our task requires conditioning on a sparse detector event and
prediction through finite-area HR sensors, this implementation is a
task adaptation rather than a bitwise reproduction of the original
code path.

The SASNet backbone is optimized with a learning rate of $10^{-3}$,
while its grid/mask components use a learning rate of
$5\times10^{-3}$.
As with the other neural baselines, the output is evaluated on the
same HR sensing geometry and with the same reconstruction metrics.


\subsection{Controlled Physics-Prior Variants}
\label{app:controlled_variants}

In addition to external baselines, we construct two controlled variants
of BambooSR to distinguish the contribution of the proposed physics
feature content from that of additional model capacity.
Both variants are trained independently from initialization rather than
obtained by fine-tuning a pretrained FFN or BambooSR model.

\paragraph{Direct-only.}
The Direct-only variant removes the explicit boundary-response feature
while retaining the remaining BambooSR architecture.
It still uses the learned effective source, the two source-relative
coordinate features, the direct-response feature, and the query and
source radial-gap features.
In terms of the feature vector in
Eq.~\ref{eq:app_physics_features}, the boundary-response component is
set to zero while the remaining components are preserved.

This is therefore not a geometry-free or physics-free model.
Instead, it specifically tests whether the explicit
boundary-dependent response contributes information beyond
source-relative geometry and the direct-response prior.
Because some boundary-related physics-head outputs become inactive in
this variant, we do not interpret it as having exactly the same active
degrees of freedom as the complete BambooSR model.

\paragraph{Neural control.}
The Neural control preserves the same allocated six-output head and
the same adapter dimensions as BambooSR, but replaces the six
physics-derived features with six generic event- and
coordinate-dependent learned features.
Let $\gamma(\mathbf u)_{1:6}$ denote the first six components of the
coordinate encoding and let $P_{\xi}(\mathbf z_e)\in\mathbb{R}^{6}$
denote the output of the six-dimensional control head.
The replacement features are
\begin{equation}
    \boldsymbol{\psi}^{\mathrm{ctrl}}_e(\mathbf u)
    =
    \tanh
    \left[
    \gamma(\mathbf u)_{1:6}
    +
    P_{\xi}(\mathbf z_e)
    \right].
\end{equation}
They are then passed through the same
$38\!\rightarrow\!32\!\rightarrow\!128$ adapter used by the full
model.

This control preserves an additional event- and coordinate-dependent
feature pathway without providing the structured direct, boundary, and
radial features of BambooSR.
Its purpose is therefore to test whether improvements can be explained
simply by the added head and adapter capacity.
Differences between BambooSR and this control provide evidence, under
the present controlled architecture, for the usefulness of the
physics-derived feature content rather than additional parameters
alone.


\subsection{Comparison Protocol}
\label{app:baseline_protocol}

All learned models use the same paired simulation dataset,
source-position-grouped training, validation, and test partitions,
aligned LR channel ordering, masked non-operational PMT, and
1,261-channel HR target geometry.
The simulated interaction coordinate is never supplied as an inference
input to any neural baseline.

For continuous neural models, predictions are converted to HR sensor
counts using the same finite-area photocathode observation operator
described in Appendix~\ref{app:finite_area_readout}.
Model checkpoints are selected using validation Poisson negative
log-likelihood, and all methods are evaluated using the same
signal-reconstruction metrics described in
Appendix~\ref{app:evaluation_protocol}.

FFN and SIREN use the same Adam learning rate of $10^{-4}$ as
BambooSR.
WIRE and SASNet retain the architecture-specific optimizer settings
described above because their parameterizations require different
optimization scales for stable training.
We therefore control the dataset, sensing geometry, supervision,
checkpoint criterion, and evaluation operator, rather than forcing
architecturally different models to use identical optimizer
hyperparameters.

The geometric baselines contain no trainable parameters and are applied
deterministically to the same masked LR observations.
Consequently, the complete comparison spans three levels of prior
structure: point- or area-based geometric transfer, learned generic
continuous representations, and the physics-aware continuous
representation introduced by BambooSR.

\section{Evaluation Protocol and Metrics}
\label{app:evaluation_protocol}

We evaluate signal super-resolution from several complementary
perspectives rather than relying on a single channel-level error.
For a test event $e$ and virtual HR channel $j$, let
$y_{e,j}$ denote the photon-level simulated HR target and
$\mu_{e,j}$ the corresponding model prediction.
Unless otherwise specified, the reported simulation metrics are
computed over all $N=11{,}280$ test events and all
$M=1{,}261$ HR channels.

The metrics characterize three aspects of reconstruction quality:
local channel-count accuracy, event-level signal magnitude, and the
normalized spatial distribution of the reconstructed signal.
We additionally evaluate two challenging detector regions: simulated
interactions near the detector boundary and the HR sensing region
surrounding the masked physical PMT.


\subsection{Signal-Reconstruction Metrics}
\label{app:signal_metrics}

\paragraph{Channel-level RMSE and MAE.}
The primary reconstruction metric is the root mean squared error
(RMSE),
\begin{equation}
    \mathrm{RMSE}
    =
    \sqrt{
    \frac{1}{NM}
    \sum_{e=1}^{N}
    \sum_{j=1}^{M}
    \left(
    \mu_{e,j}-y_{e,j}
    \right)^2
    }.
\end{equation}
We additionally report the mean absolute error (MAE),
\begin{equation}
    \mathrm{MAE}
    =
    \frac{1}{NM}
    \sum_{e=1}^{N}
    \sum_{j=1}^{M}
    \left|
    \mu_{e,j}-y_{e,j}
    \right|.
\end{equation}
Both quantities are reported in PE/channel.
RMSE places greater emphasis on large local reconstruction errors,
whereas MAE provides a less outlier-sensitive measure of the typical
channel-wise discrepancy.
These metrics quantify HR sensor-count reconstruction and should not
be interpreted as interaction-position errors.

\paragraph{Poisson deviance.}
Because the HR targets are photon counts, we also report the mean
Poisson deviance,
\begin{equation}
    D_{\mathrm{Pois}}
    =
    \frac{2}{NM}
    \sum_{e,j}
    \left[
    \mu_{e,j}
    -
    y_{e,j}
    +
    y_{e,j}
    \log
    \left(
    \frac{y_{e,j}}{\mu_{e,j}}
    \right)
    \right].
\end{equation}
The $y_{e,j}=0$ term is evaluated by its limiting value.
For numerical stability, arguments of the logarithm are floored at
$\epsilon=10^{-8}$.
Poisson deviance is dimensionless and complements RMSE and MAE by
measuring discrepancy under a count-statistical formulation.

This evaluation metric is distinct from the Poisson negative
log-likelihood used during training.
The training loss omits target-only terms that do not affect
optimization, whereas the deviance is used only for evaluation.

\paragraph{Event-total signal accuracy.}
Channel-wise reconstruction quality does not by itself determine
whether the total signal of an event is preserved.
We therefore define the target and predicted HR totals as
\begin{equation}
    Y_e
    =
    \sum_{j=1}^{M} y_{e,j},
    \qquad
    \widehat{Y}_e
    =
    \sum_{j=1}^{M} \mu_{e,j}.
\end{equation}

The event-total mean absolute error is
\begin{equation}
    \mathrm{Total\ MAE}
    =
    \frac{1}{N}
    \sum_{e=1}^{N}
    \left|
    \widehat{Y}_e-Y_e
    \right|,
\end{equation}
and is reported in PE.

To compare events spanning different signal strengths, we additionally
use the event-wise relative total error,
\begin{equation}
    \mathrm{Total\ Relative\ MAE}
    =
    \frac{100}{|\mathcal E_{+}|}
    \sum_{e\in\mathcal E_{+}}
    \frac{
    \left|
    \widehat{Y}_e-Y_e
    \right|
    }{Y_e},
\end{equation}
where
$\mathcal E_{+}=\{e:Y_e>0\}$.
This metric is reported as a percentage and gives each event a
relative contribution rather than allowing high-yield events to
dominate the error.

We further report the signed global total bias,
\begin{equation}
    \mathrm{Total\ Bias}
    =
    100
    \frac{
    \sum_e \widehat{Y}_e-\sum_e Y_e
    }{
    \sum_e Y_e
    }.
\end{equation}
Unlike the event-wise absolute metrics, positive and negative errors
can cancel in this quantity.
It should therefore be interpreted as a measure of global signal
calibration rather than event-wise accuracy.
When $|\mathrm{Total\ Bias}|$ is shown in a comparison table, only the
absolute value of this signed quantity is used for presentation.

\paragraph{Normalized spatial-shape error.}
To evaluate the spatial distribution independently of total signal
magnitude, we normalize the predicted and target HR patterns
event-by-event:
\begin{equation}
    p_{e,j}
    =
    \frac{\mu_{e,j}}
    {\max(\widehat{Y}_e,\epsilon)},
    \qquad
    q_{e,j}
    =
    \frac{y_{e,j}}
    {\max(Y_e,\epsilon)}.
\end{equation}
For each event, we compute their total-variation distance,
\begin{equation}
    d_{\mathrm{TV},e}
    =
    \frac{1}{2}
    \sum_{j=1}^{M}
    \left|
    p_{e,j}-q_{e,j}
    \right|,
\end{equation}
and report
\begin{equation}
    \mathrm{Shape\ TV}
    =
    \frac{1}{|\mathcal E_{+}|}
    \sum_{e\in\mathcal E_{+}}
    d_{\mathrm{TV},e}.
\end{equation}

Shape TV is dimensionless and isolates the reconstructed spatial
pattern from its total PE.
A value of zero indicates identical normalized HR channel
distributions.
Together, the event-total metrics and Shape TV distinguish errors in
\emph{how much} signal is reconstructed from errors in
\emph{where} that signal is distributed.


\subsection{Region-Specific and Spatial Metrics}
\label{app:region_metrics}

Global metrics can obscure reconstruction failures in detector regions
where the LR sensing geometry is particularly sparse or incomplete.
We therefore report dedicated metrics for the detector boundary and the
region surrounding the masked physical PMT.

\paragraph{Edge RMSE.}
We define the near-wall subset using the simulated source coordinate
$\mathbf x_e^{\mathrm{true}}$:
\begin{equation}
    \mathcal E_{\mathrm{edge}}
    =
    \left\{
    e:
    \left\|
    \mathbf x_e^{\mathrm{true}}
    \right\|_2
    \geq
    520~\mathrm{mm}
    \right\}.
\end{equation}
The current test partition contains 2,530 such events.
Edge RMSE is computed over all HR channels of this subset,
\begin{equation}
    \mathrm{Edge\ RMSE}
    =
    \sqrt{
    \frac{1}
    {|\mathcal E_{\mathrm{edge}}|M}
    \sum_{e\in\mathcal E_{\mathrm{edge}}}
    \sum_{j=1}^{M}
    \left(
    \mu_{e,j}-y_{e,j}
    \right)^2
    }.
\end{equation}
The truth coordinate is used only to define this evaluation subset and
is never provided to the reconstruction model as an inference input.

\paragraph{Masked-PMT-region RMSE.}
Let $\mathbf c_{\mathrm{mask}}$ denote the center of the masked
physical LR PMT.
We define the corresponding HR neighborhood as
\begin{equation}
    \mathcal J_{\mathrm{mask}}
    =
    \left\{
    j:
    \left\|
    \mathbf c_j^{\mathrm{HR}}
    -
    \mathbf c_{\mathrm{mask}}
    \right\|_2
    \leq
    32~\mathrm{mm}
    \right\}.
\end{equation}
The masked-region metric is then
\begin{equation}
    \mathrm{PMT3\text{-}region\ RMSE}
    =
    \sqrt{
    \frac{1}
    {N|\mathcal J_{\mathrm{mask}}|}
    \sum_{e=1}^{N}
    \sum_{j\in\mathcal J_{\mathrm{mask}}}
    \left(
    \mu_{e,j}-y_{e,j}
    \right)^2
    }.
\end{equation}

This metric selects HR \emph{sensor locations} surrounding the missing
physical channel across all test events.
It does not select events according to their interaction position.
It therefore directly evaluates reconstruction in a region where the
corresponding LR sensor measurement is unavailable.

\paragraph{Channel-wise spatial diagnostics.}
For additional spatial analysis, we compute an RMSE independently for
each HR channel,
\begin{equation}
    \mathrm{RMSE}_j
    =
    \sqrt{
    \frac{1}{N}
    \sum_{e=1}^{N}
    \left(
    \mu_{e,j}-y_{e,j}
    \right)^2
    }.
\end{equation}
Plotting $\mathrm{RMSE}_j$ at the corresponding HR sensor coordinates
reveals detector regions that are systematically difficult to
reconstruct.

We may additionally visualize the signed mean channel error,
\begin{equation}
    \mathrm{Bias}_j
    =
    \frac{1}{N}
    \sum_{e=1}^{N}
    \left(
    \mu_{e,j}-y_{e,j}
    \right),
\end{equation}
to distinguish systematic over-prediction from under-prediction.
Unlike channel RMSE, this signed bias can take both positive and
negative values.

Single-event residual maps are reported separately as
$\mu_{e,j}-y_{e,j}$ or
$|\mu_{e,j}-y_{e,j}|$ and are not referred to as RMSE maps.


\subsection{Evaluation and Reporting Protocol}
\label{app:statistical_protocol}

All methods are evaluated on the same source-position-disjoint test
partition, with identical HR targets and channel ordering.
For learned models, checkpoints are selected using validation Poisson
negative log-likelihood rather than test performance.
The geometry-based baselines contain no trainable parameters and
therefore require no checkpoint selection.


{
The main-table neural-model metrics are single-run
point estimates. Results across three training seeds
are reported separately in
Appendix~\ref{app:statistical_robustness}.
}
Because the dataset contains ten stochastic realizations
at each simulated source position, events sharing the
same position are also not independent samples of
detector geometry.
{
We therefore use source-position-grouped paired
bootstrap resampling to estimate evaluation-sample
uncertainty, as detailed in
Appendix~\ref{app:statistical_robustness}.
}

The fixed test partition was used only after validation-based
checkpoint selection for each reported model.
However, aggregate test diagnostics were consulted during method
development; we therefore describe the partition as held out under the
fixed source-position split rather than claiming that it remained
completely unseen throughout the entire development process.

{
We additionally evaluate the original frozen models
on a newly generated, independent 10,000-event
simulated test set, using the same simulation
configuration without retraining or checkpoint
reselection. Results are provided in
Appendix~\ref{app:statistical_robustness}.
}

Finally, visualization transforms are used only for presentation.
For example, nonlinear intensity scaling may be applied to make weak
signals visible in qualitative figures, and signed-log scaling may be
used for residual maps.
All quantitative metrics reported above are computed from the original,
untransformed PE predictions and targets.

\section{Additional Signal-Reconstruction Analysis}
\label{app:additional_sr}

Beyond the aggregate metrics reported in the main text, we further
analyze how reconstruction quality varies with event signal strength,
source position, and event-level signal magnitude.
These analyses probe failure modes that can be obscured by a single
test-set average and provide additional context for interpreting the
physical reliability of the reconstructed detector signals.


\subsection{Dependence on Signal Strength}
\label{app:sr_signal_strength}

\begin{figure}[!htbp]
    \centering
    \includegraphics[width=0.96\linewidth]{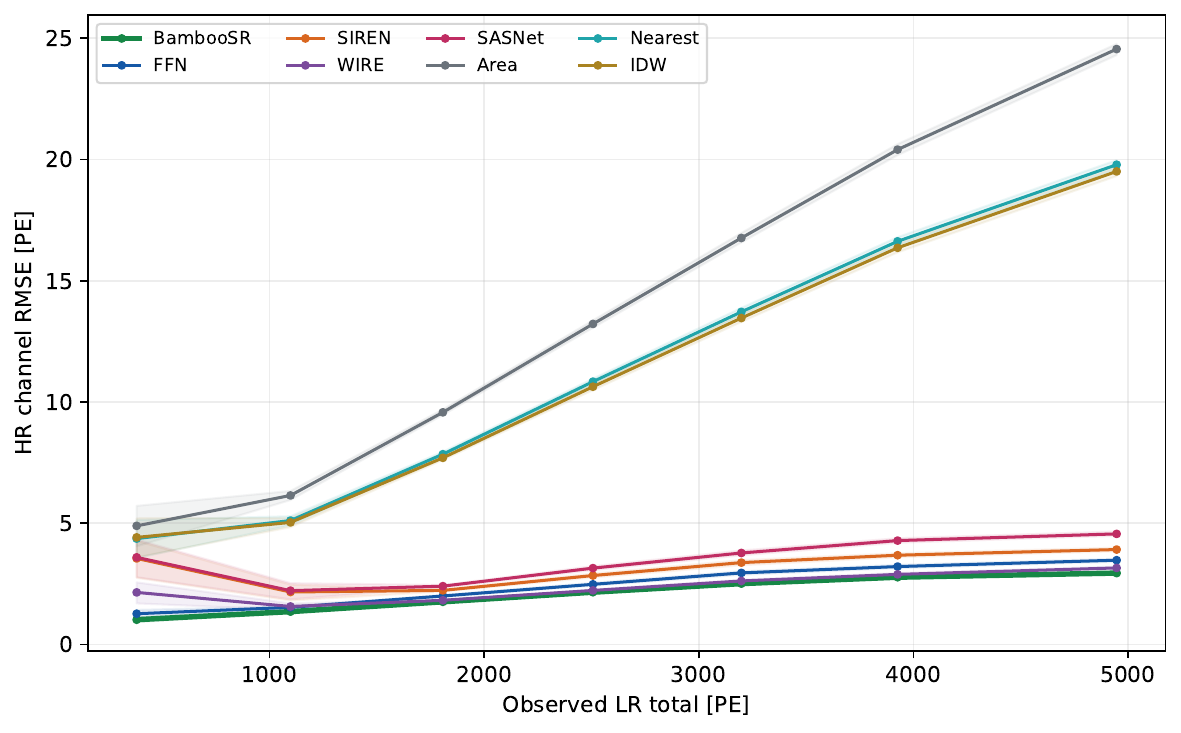}
    \caption{
    HR channel RMSE as a function of observed LR total PE.
    The analysis characterizes reconstruction accuracy across event
    signal strengths, including the weak-signal regime.
    }
    \label{fig:rmse_vs_pe}
\end{figure}

We first stratify the simulated test events by their observed LR total
PE and compute the HR channel RMSE within each signal-strength range.
Fig.~\ref{fig:rmse_vs_pe} shows a clear separation between learned
continuous representations and the training-free geometric mappings.
The geometric baselines exhibit substantially larger absolute errors
and a strong increase in RMSE as the event signal grows, whereas the
neural methods remain considerably more stable across the evaluated
signal range.

Among the learned models, BambooSR maintains the lowest or near-lowest
RMSE across the signal range and exhibits a smooth increase in absolute
error as the total signal grows.
FFN and WIRE show similarly stable trends, while SIREN and SASNet
produce larger reconstruction errors over most of the range.
Because higher-PE events also contain larger channel counts, an
increase in absolute RMSE at high PE should not by itself be interpreted
as evidence that high-energy events are intrinsically more difficult in
relative terms.

Conversely, weak-signal reliability cannot be fully characterized by
absolute channel RMSE alone.
At low PE, even a modest absolute error can represent a substantial
fraction of the available signal, and event-level failure modes can be
partially hidden by an average channel metric.
We therefore examine event-total calibration separately in
Section~\ref{app:total_pe_calibration}.

\subsection{Dependence on Source Radius}
\label{app:sr_radius}

We next evaluate reconstruction error as a function of the true
simulated source radius.
This analysis probes the transition from the better-covered detector
interior toward the boundary, where the relation between the interaction
location, finite sensor supports, and detector geometry becomes more
challenging.

\begin{figure}[!htbp]
    \centering
    \includegraphics[width=0.96\linewidth]{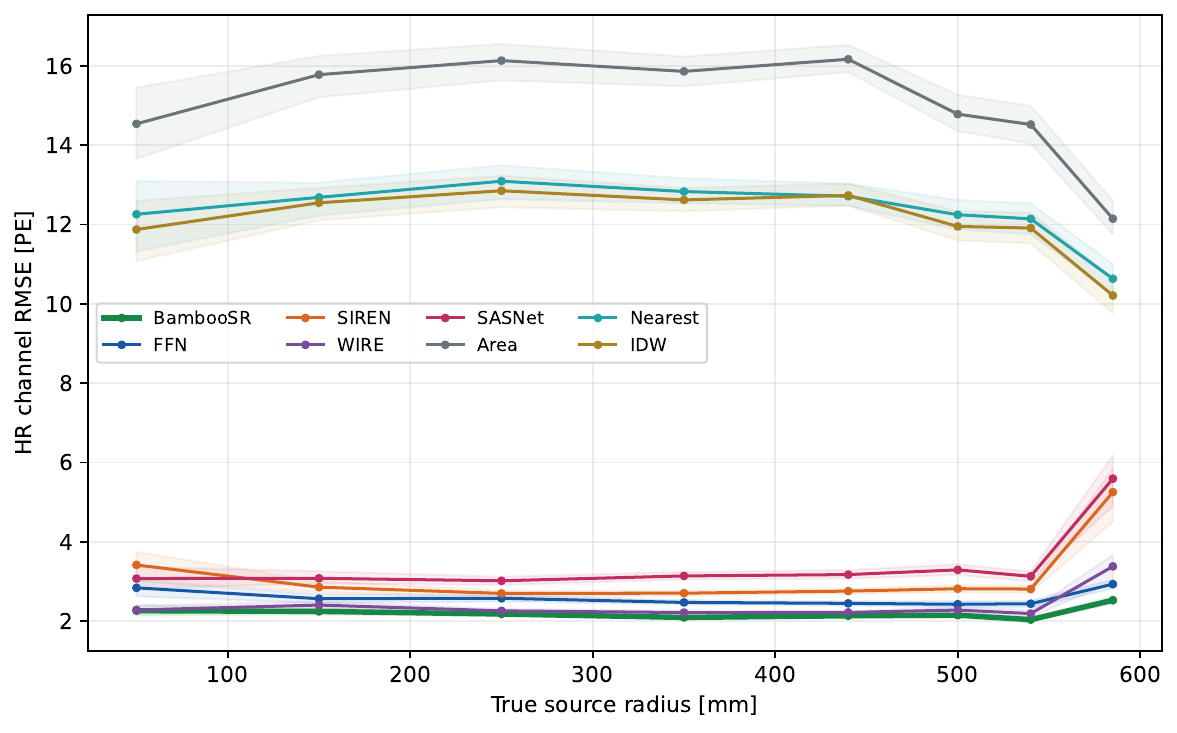}
    \caption{
    HR channel RMSE as a function of the true simulated source radius.
    The outer radial region highlights the increased reconstruction
    difficulty near the detector boundary.
    }
    \label{fig:rmse_vs_radius}
\end{figure}

As shown in Fig.~\ref{fig:rmse_vs_radius}, BambooSR, FFN, and WIRE
remain relatively stable through most of the active region.
The differences between methods become more pronounced in the
outermost radial region, where several learned baselines show a sharper
increase in reconstruction error.
BambooSR also becomes less accurate near the wall, but its degradation
remains comparatively limited.

The geometry-only mappings exhibit substantially larger RMSE throughout
the detector and therefore do not recover the underlying HR signal
structure through sensor geometry alone.
The radial analysis complements the single-number Edge RMSE defined in
Appendix~\ref{app:region_metrics} by showing how reconstruction quality
changes continuously from the detector interior toward the wall.

This behavior is also consistent with the motivation for the
boundary-related features in BambooSR.
Near the wall, reconstruction is affected by both sparse sensing and
the changing spatial relationship between the signal source and the
detector boundary, motivating a representation that includes more than
generic coordinate interpolation.

\subsection{Event-Level Total-PE Calibration}
\label{app:total_pe_calibration}

\begin{figure}[!htbp]
    \centering
    \includegraphics[width=\linewidth]{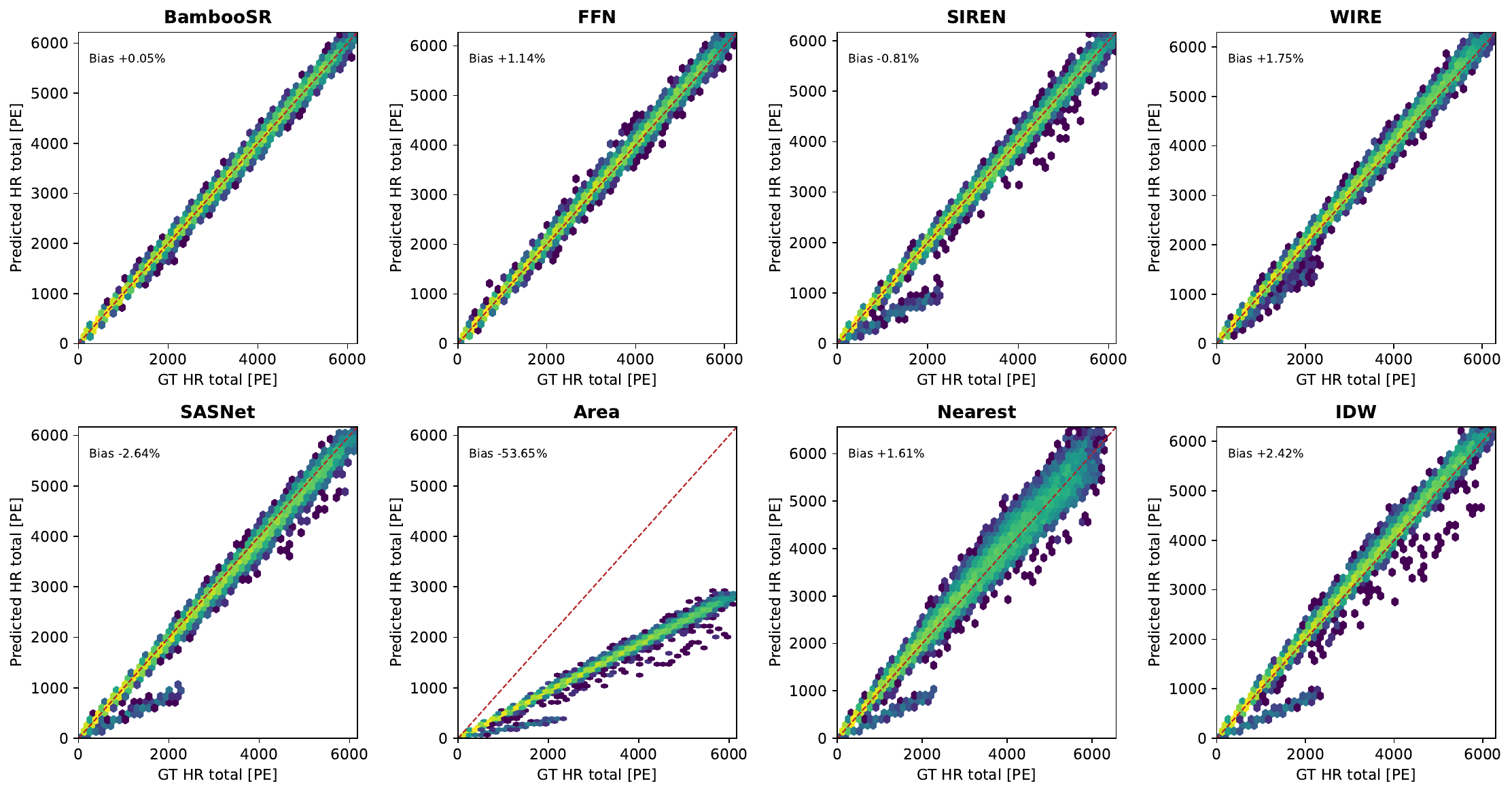}
    \caption{
    Event-level HR total-PE calibration on the simulated test set.
    Each panel compares predicted and ground-truth HR total PE for one
    reconstruction method; the diagonal indicates perfect total-signal
    preservation.
    The two-dimensional distributions expose low-PE failure modes that
    can be obscured by a single aggregate bias value.
    }
    \label{fig:total_pe_calibration}
\end{figure}

Channel-wise accuracy does not necessarily imply reliable preservation
of an event's overall signal magnitude.
We therefore compare the predicted and ground-truth HR total PE for
every simulated test event.
In Fig.~\ref{fig:total_pe_calibration}, the diagonal corresponds to
perfect preservation of the event-level HR signal total.

BambooSR follows a compact, nearly single-valued relation along the
diagonal over the full signal range, with a global signed total bias of
approximately $+0.05\%$.
FFN similarly retains a coherent calibration relation with a bias of
approximately $+1.14\%$, while WIRE also preserves a comparatively
well-defined diagonal trend with a bias of approximately $+1.75\%$.

The two-dimensional calibration plots reveal failure modes that are not
captured by the aggregate signed bias alone.
SIREN, SASNet, Nearest, and IDW exhibit an additional low-prediction
population in the low-PE regime, in which a subset of events separates
from the principal calibration relation.
Area exhibits a different failure mode, substantially underestimating
the event total across the signal range and producing a large negative
global bias.

Importantly, the existence of a secondary low-PE population can remain
hidden behind a small aggregate signed bias.
For example, over-predicted and under-predicted events can cancel when
summed over the complete test set.
The calibration relation therefore provides information complementary
to both the channel-level RMSE and the scalar Total Bias defined in
Appendix~\ref{app:signal_metrics}.

Total S2 PE is a physically meaningful measure of the overall detector
signal magnitude.
Although this study does not evaluate energy reconstruction, a
super-resolution model intended for detector analysis should avoid
introducing artificial event populations or strong signal-dependent
distortions in this quantity, particularly in the weak-signal regime.
We therefore use event-level calibration as an additional indicator of
upstream reconstruction reliability rather than relying solely on
average RMSE.

This consideration is also relevant when selecting representative
upstream reconstruction methods for the subsequent real-data
position-reconstruction study.

\subsection{Representative Reconstructions under Challenging Conditions}
\label{app:representative_events}

We further visualize four representative events spanning two
experimentally relevant sources of difficulty: signal strength and
detector geometry.
The selected examples form a $2\times2$ set of conditions:
low- and high-PE events near the masked physical PMT, and low- and
high-PE events near the detector boundary.

For each example, the visualization contains the physical
169-channel LR observation, the photon-level 1,261-channel HR target,
and the reconstructed fields from all compared methods.
The enlarged local views focus on the region of interest, while the
corresponding HR residual panels display signed prediction errors.
Within each event, the methods share the same visualization scale so
that spatial differences can be compared directly.

\begin{figure}[!htbp]
    \centering
    \includegraphics[width=\linewidth]{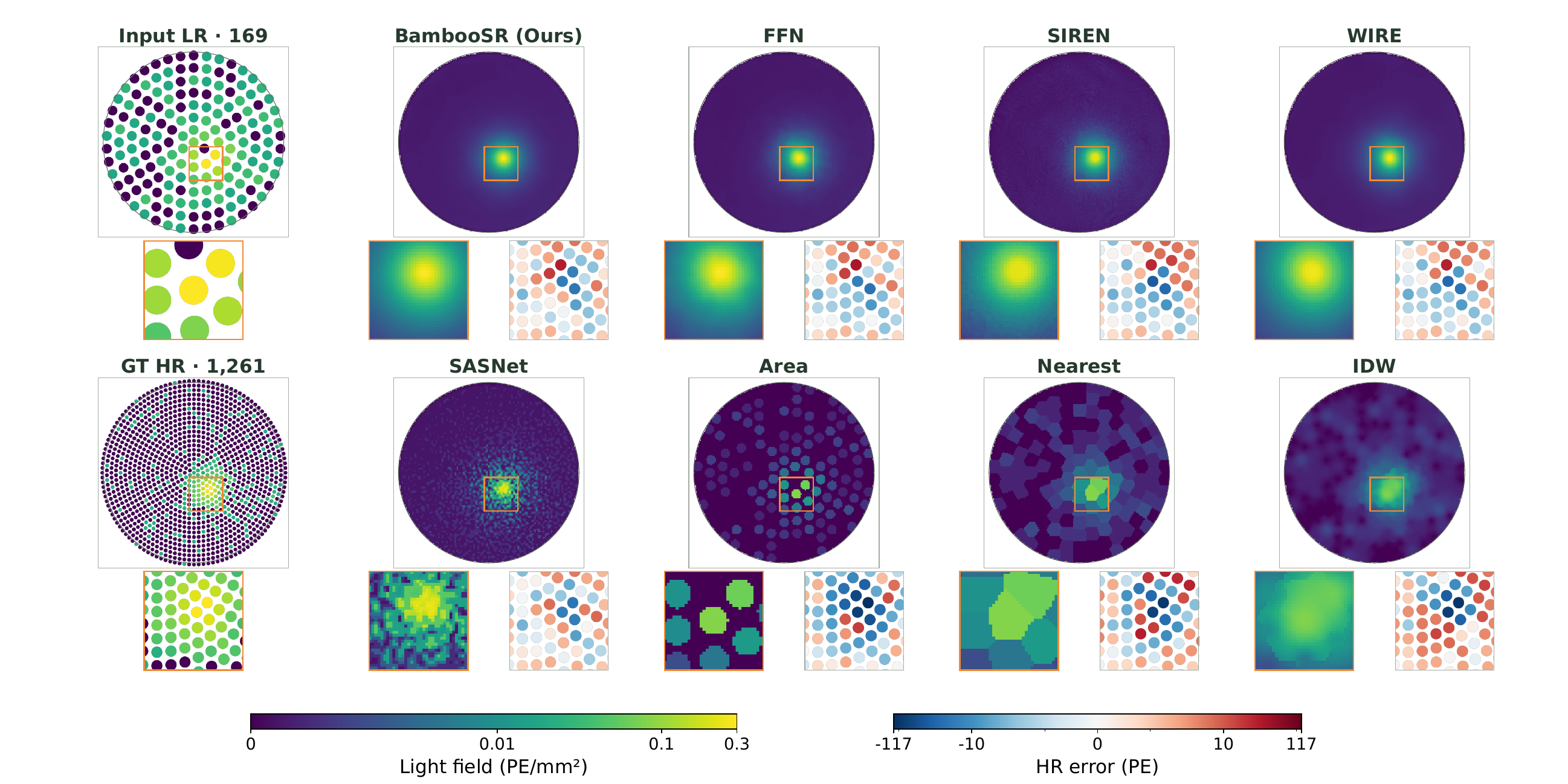}
    \caption{
    Representative low-PE event near the masked physical PMT.
    The panels compare the LR observation, photon-level HR target,
    reconstructed continuous fields, and local HR residuals.
    }
    \label{fig:event_pmt3_low}
\end{figure}

\begin{figure}[!htbp]
    \centering
    \includegraphics[width=\linewidth]{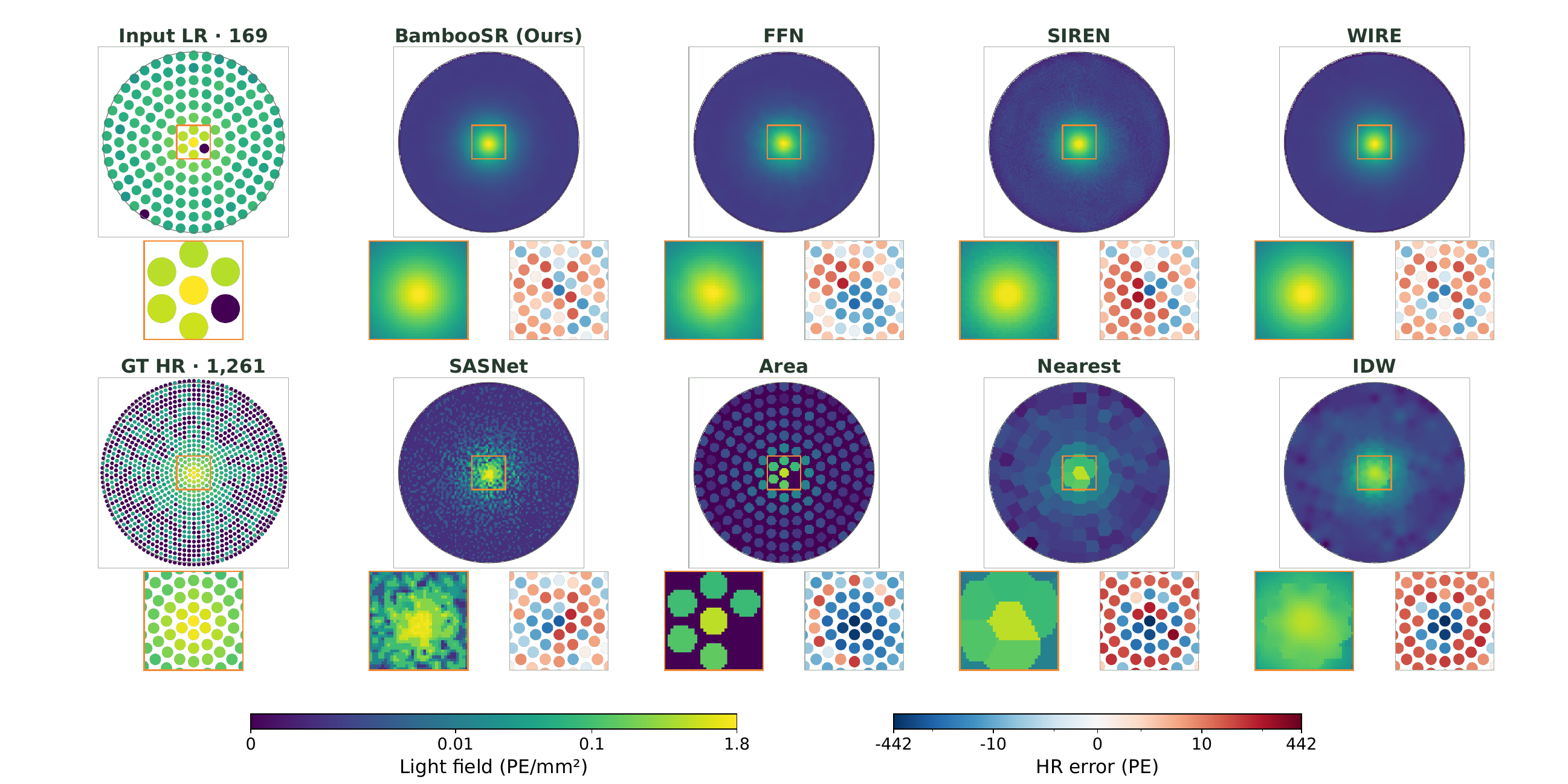}
    \caption{
    Representative high-PE event near the masked physical PMT.
    This example separates the challenge of missing local LR coverage
    from the additional difficulty associated with a weak signal.
    }
    \label{fig:event_pmt3_high}
\end{figure}

\paragraph{Masked-PMT neighborhood.}
Figures~\ref{fig:event_pmt3_low} and
\ref{fig:event_pmt3_high} examine events whose signal pattern lies near
the non-operational physical PMT.
Because the corresponding LR measurement is unavailable, successful
reconstruction must infer the missing local structure from the
surrounding sensor pattern.
The low-PE example combines this missing spatial measurement with weak
photon statistics, whereas the high-PE example provides a stronger
signal under a similar local sensing challenge.

The learned continuous representations recover a localized field in
both cases, while the geometry-only mappings retain visible structures
associated with their point-interpolation or overlap-transfer
assumptions.
These examples qualitatively complement the PMT3-region RMSE reported
in the main evaluation.

\begin{figure}[!htbp]
    \centering
    \includegraphics[width=\linewidth]{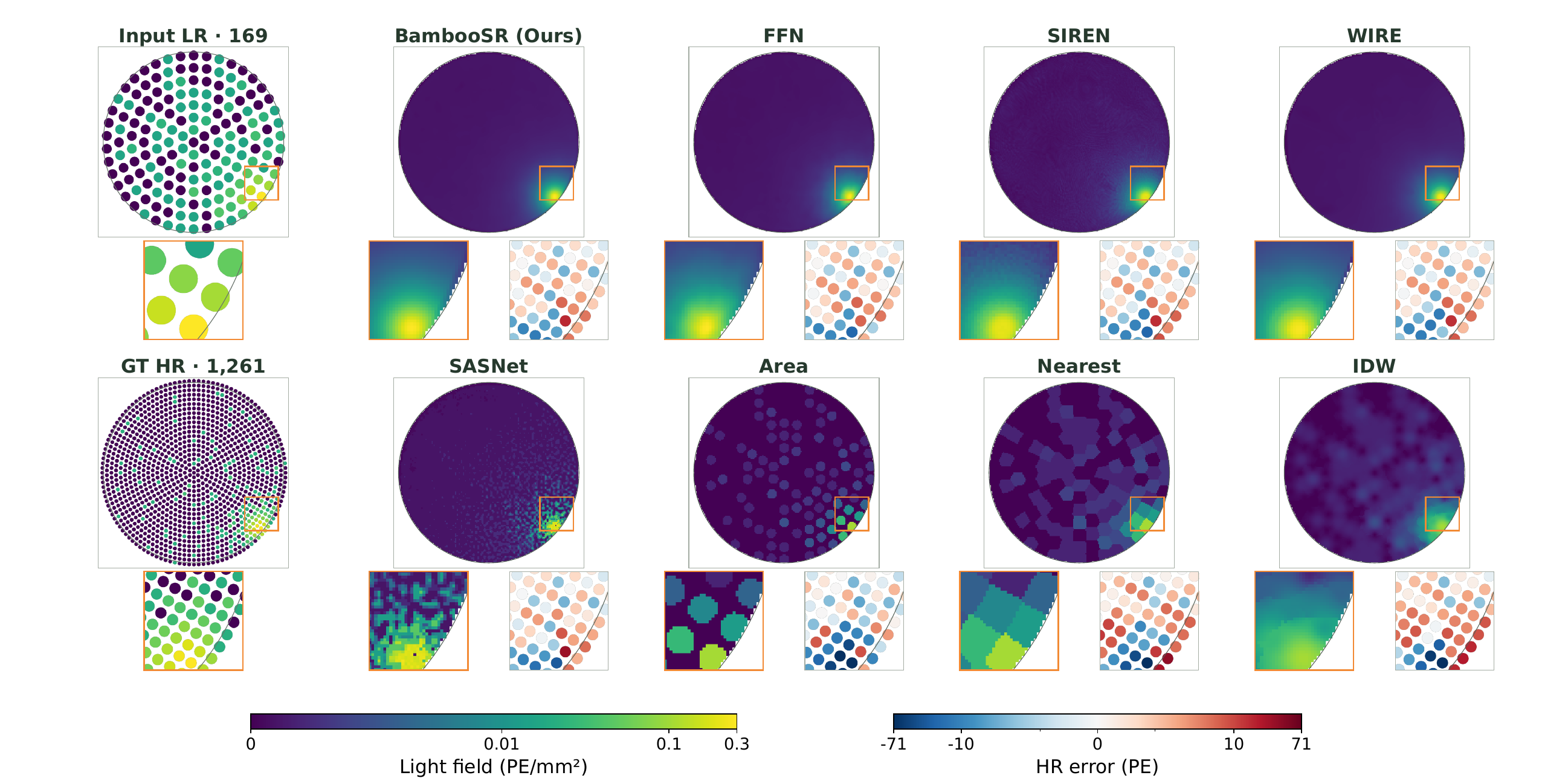}
    \caption{
    Representative low-PE event near the detector boundary.
    The boundary-focused crops emphasize reconstruction behavior where
    sensing coverage is incomplete and the signal pattern is asymmetric.
    }
    \label{fig:event_edge_low}
\end{figure}

\begin{figure}[!htbp]
    \centering
    \includegraphics[width=\linewidth]{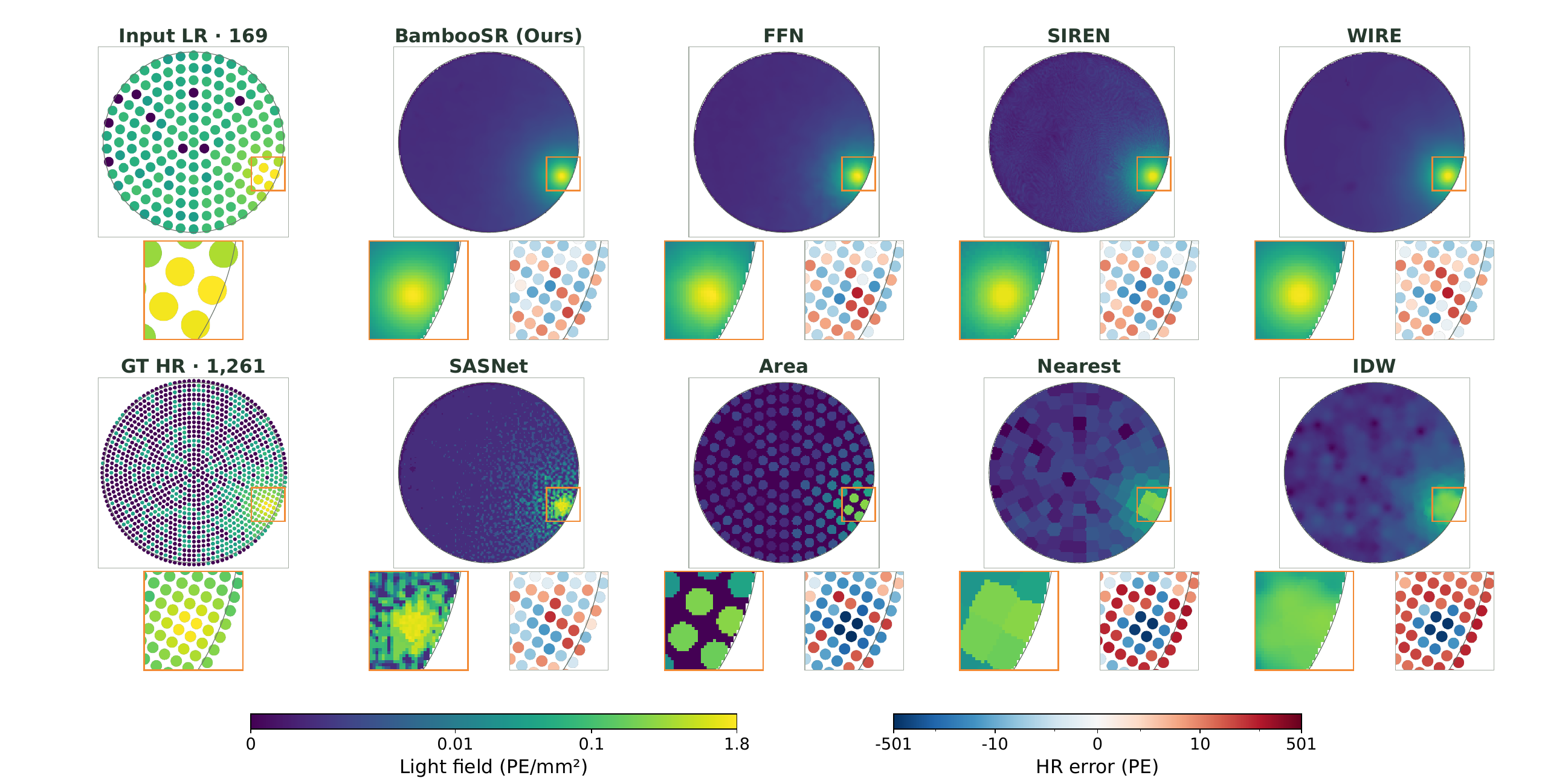}
    \caption{
    Representative high-PE event near the detector boundary.
    The example illustrates reconstruction of a stronger signal under
    the same boundary-related geometric challenge.
    }
    \label{fig:event_edge_high}
\end{figure}

\paragraph{Detector boundary.}
Figures~\ref{fig:event_edge_low} and
\ref{fig:event_edge_high} show low- and high-PE interactions near the
detector boundary.
In this regime the observed spatial pattern becomes asymmetric and is
partially truncated by the available sensing region, making simple
center-based interpolation particularly limited.

The local crops and signed residuals make the differences between
methods more apparent than the global field alone.
The geometry-based baselines retain coarse or piecewise spatial
structures inherited from the sparse LR layout, whereas the learned
continuous representations recover substantially smoother localized
fields.
BambooSR remains consistent with the localized HR structure in both
signal regimes, qualitatively supporting the radial behavior discussed
in Section~\ref{app:sr_radius}.

\begin{figure}[!htbp]
    \centering
    \includegraphics[
        width=0.88\linewidth,
        height=0.58\textheight,
        keepaspectratio
    ]{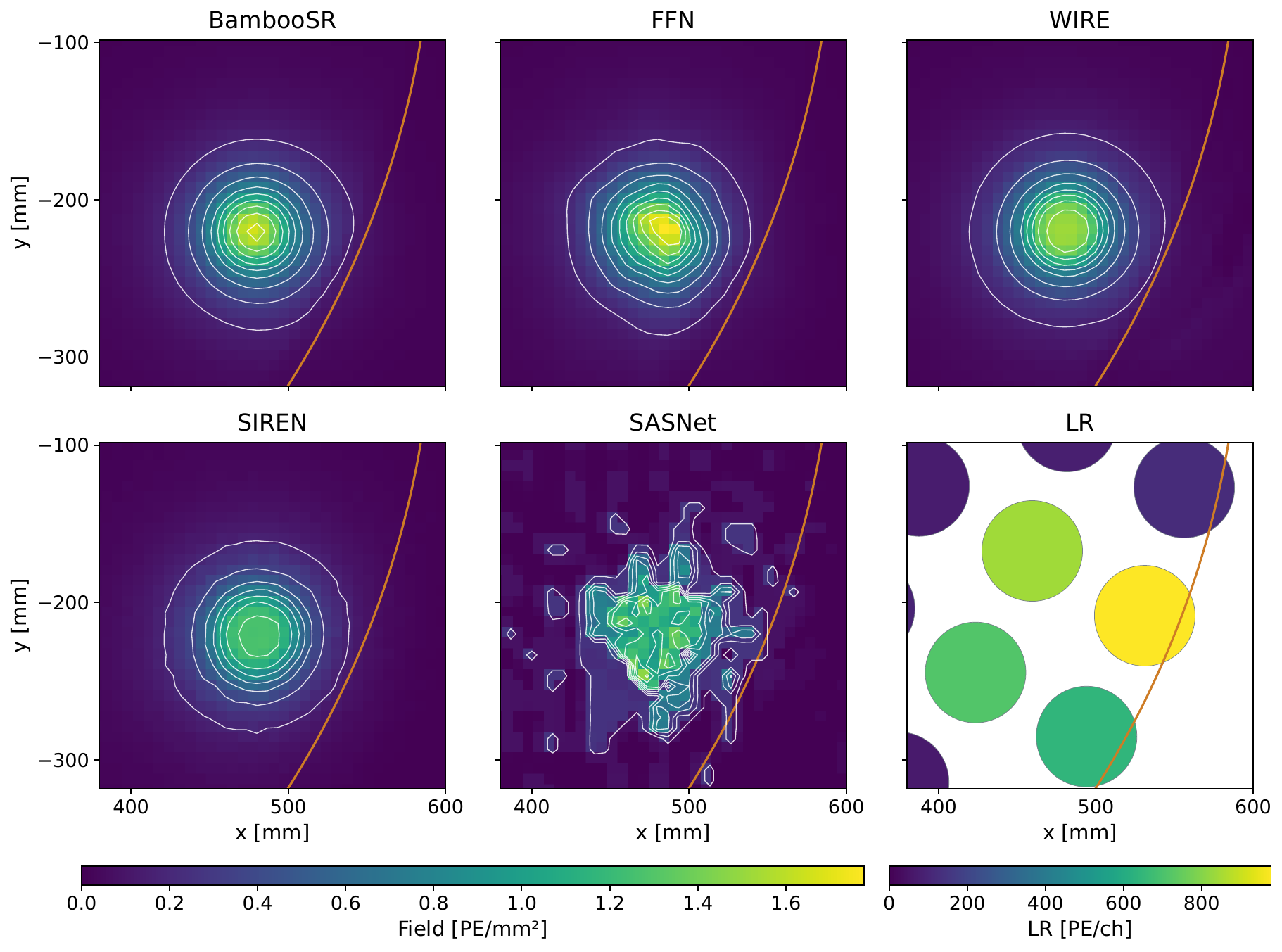}
    \caption{
    Local continuous-field comparison for a representative 
    boundary event. The five reconstructed fields are shown 
    over a common spatial window with shared color and 
    contour levels, alongside the corresponding 169-channel 
    LR observation. The orange curve marks the detector 
    boundary.
    }
    \label{fig:boundary_field_comparison}
\end{figure}

\paragraph{Additional local field comparison.}
To facilitate a closer qualitative comparison, 
Fig.~\ref{fig:boundary_field_comparison} shows the 
reconstructed continuous fields for a representative 
boundary event using BambooSR, FFN, WIRE, SIREN, 
and SASNet, together with the corresponding 169-channel 
LR observation. The five reconstructed fields are displayed 
over a common spatial window with shared color and contour 
levels, while the detector boundary is included as a spatial 
reference. This view allows the peak morphology and local 
spatial variations to be inspected across methods.

\begin{figure}[!htbp]
    \centering
    \includegraphics[width=\linewidth]{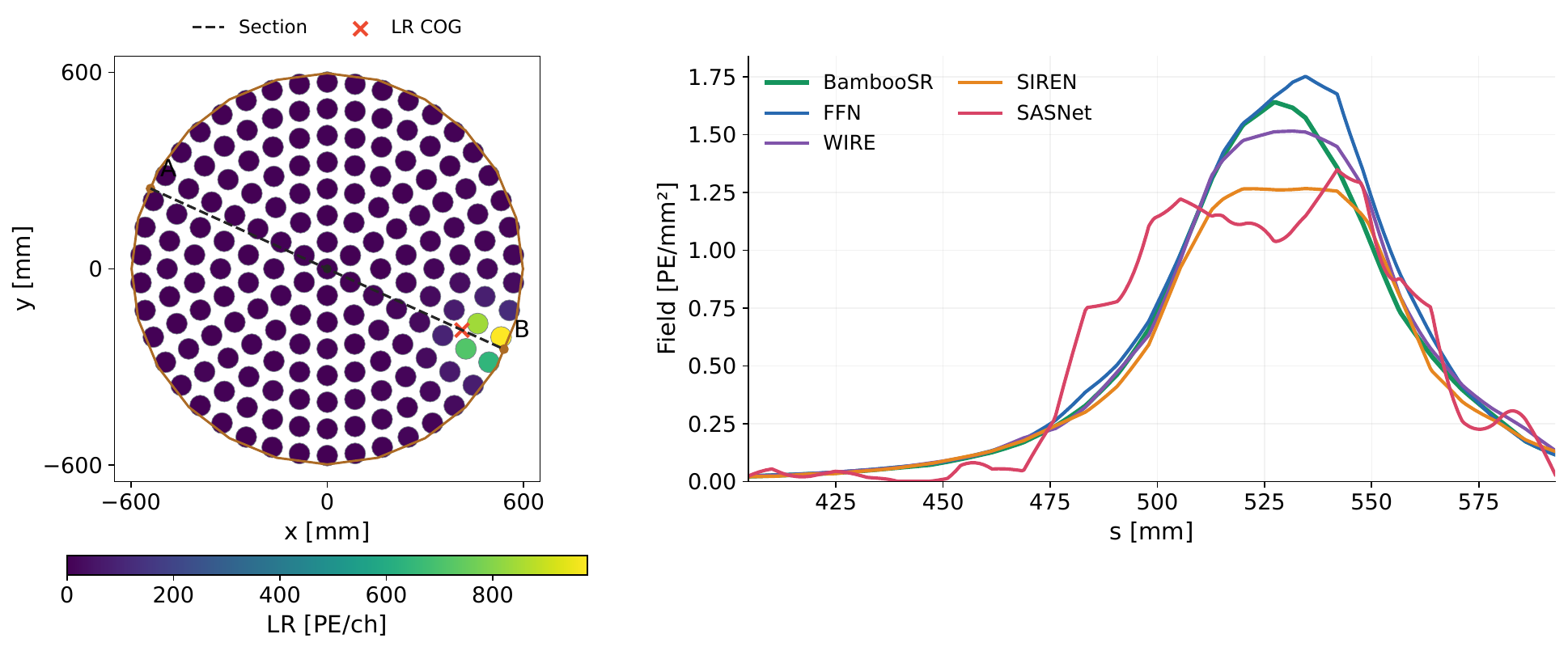}
    \caption{
    One-dimensional profiles of the reconstructed fields 
    for the same boundary event. Left: detector-plane view 
    showing the common section passing through the detector 
    origin and the observed LR charge centroid (red cross). 
    Right: interpolated field profiles along this section, 
    obtained from the cached field grids.
    }
    \label{fig:boundary_field_profile}
\end{figure}

\paragraph{One-dimensional field profile.}
Fig.~\ref{fig:boundary_field_profile} further examines 
the same event along a common section passing through 
the detector origin and the observed LR charge centroid. 
The profiles are extracted by interpolating each method's 
cached field grid along this section, allowing their peak 
shapes and local variations to be compared using a common 
spatial coordinate. Since pointwise ground truth for the 
continuous field is unavailable, these profiles serve as 
qualitative diagnostics rather than a direct accuracy 
comparison.

These representative visualizations are intended as 
qualitative illustrations rather than independent 
statistical evidence.
Quantitative conclusions are based on the complete test partition and
the evaluation protocol described in Appendix~\ref{app:evaluation_protocol}.

\section{Real-Data Wall-Event Position Reconstruction}
\label{app:wall_reconstruction}


\subsection{Physical Motivation and Wall-Event Sample}
\label{app:wall_sample}

Accurate transverse position reconstruction is particularly important
near the PandaX-4T side boundary, where radioactive contaminants on
the PTFE reflector give rise to surface backgrounds.
Previous PandaX-4T studies identify radon-progeny isotopes including
$^{210}$Pb, $^{210}$Bi, and $^{210}$Po as relevant contributors and
use the reconstructed radial distribution of surface events to model
their leakage toward the detector fiducial volume
~\citep{Qian_2025}.
The spatial resolution of such events therefore provides a
physics-motivated probe of reconstruction quality near the detector
boundary.

We use a fixed evaluation sample of 5,583 selected PandaX-4T Run~2
wall events.
The event list is defined before applying any super-resolution method
and is kept identical for the original 169-channel LR readout and all
reconstructed 1,261-channel HR readouts.
The purpose of this sample is not to construct a new surface-background
model, but to test whether a denser reconstructed S2 representation
improves transverse position reconstruction under real detector
conditions.


\begingroup

The selected wall-event sample consists primarily of surface
alpha events associated with $^{210}$Po decays near the PTFE
boundary. Ionization electrons produced near the wall may be
lost during drift, resulting in incomplete charge collection
and suppressed S2 signals. Consequently, events originating
from similar decay processes can exhibit a broad range of
observed S2 intensities, making them suitable for studying
signal-dependent reconstruction performance, consistent with
previous PandaX-4T surface-background studies.
Event selection is performed using event-level S1 and S2
observables, including the characteristic surface-alpha region
in the S1 charge versus
$\log_{10}(Q_{\mathrm{S2b}}/Q_{\mathrm{S1}})$ distribution,
together with standard diffusion-related, S1/S2 signal-quality,
and longitudinal (z-related) selection cuts.
No reconstructed transverse position or radius is used for
event selection, and the outputs of the evaluated SR methods
do not enter the selection procedure.

For model inference, the real Run~2 top-array channel readouts
are arranged according to the physical LR channel geometry
used in simulation. The input corresponding to the inactive
physical PMT3 is set to zero. The observed S2 intensity used
in the following analysis is defined as the sum of the remaining
masked top-array channel charges. The model input is then
constructed from the 169 channel charge fractions and the
total-charge condition, following the same input definition
as in the simulation benchmark.
Importantly, the bottom-array S2 quantity used for event
selection and the masked top-array S2 charge used for model
inference and signal-strength analysis are distinct observables.

\endgroup

Event-level interaction-position ground truth is unavailable for these
data.
The real-data study therefore does not use supervised two-dimensional
position error.
Instead, we characterize the radial spread of the reconstructed wall
population relative to the known detector boundary.

Subject to the corresponding collaboration data-release policy, we
also plan to provide the fixed 5,583-event Run~2 wall-event evaluation
sample used for the real-data downstream study.
This sample will be released as the specific evaluation population
used in this work rather than as the complete PandaX-4T Run~2 dataset.


\subsection{Common COG Reconstruction and Cross-Calibration}
\label{app:wall_calibration}

To isolate the effect of the upstream readout representation, every
readout is passed to the same downstream position estimator.
For either the original LR readout or a reconstructed HR readout, the
charge-centroid (COG) position is

\begin{equation}
    \mathbf r_{\mathrm{COG}}
    =
    \frac{
        \sum_j q_j \mathbf c_j
    }{
        \sum_j q_j
    },
\end{equation}

where $q_j$ is the signal associated with sensor $j$ and
$\mathbf c_j$ is its transverse coordinate.
No method-specific position network or supervised downstream
retraining is introduced.

The PandaX-4T side boundary is represented by a regular 24-sided
polygon with an apothem

\begin{equation}
    R_0 = 592.5~\mathrm{mm}.
\end{equation}

For an event at azimuth $\varphi$, the corresponding radial wall
position is denoted by $R_{\mathrm{wall}}(\varphi)$.
Within each polygon sector,

\begin{equation}
    R_{\mathrm{wall}}(\varphi)
    =
    \frac{R_0}{\cos\delta(\varphi)},
\end{equation}

where $\delta(\varphi)$ is the angular offset from the corresponding
sector normal.

The wall-event sample is randomly divided into two folds using a fixed
seed.
For each readout method and each of the 24 angular sectors, the radial
scale correction for one fold is estimated exclusively from the
opposite fold.
For a calibration fold, we define

\begin{equation}
    a
    =
    \left[
    \operatorname{median}
    \left(
        \frac{r}
             {R_{\mathrm{wall}}(\varphi)}
    \right)
    \right]^{-1},
\end{equation}

and apply

\begin{equation}
    r_{\mathrm{corr}} = a\,r
\end{equation}

to events in the held-out fold.
The procedure is then reversed so that every event is corrected using
calibration information obtained from disjoint events.

\begin{figure}[!htbp]
    \centering
    \includegraphics[width=\linewidth]{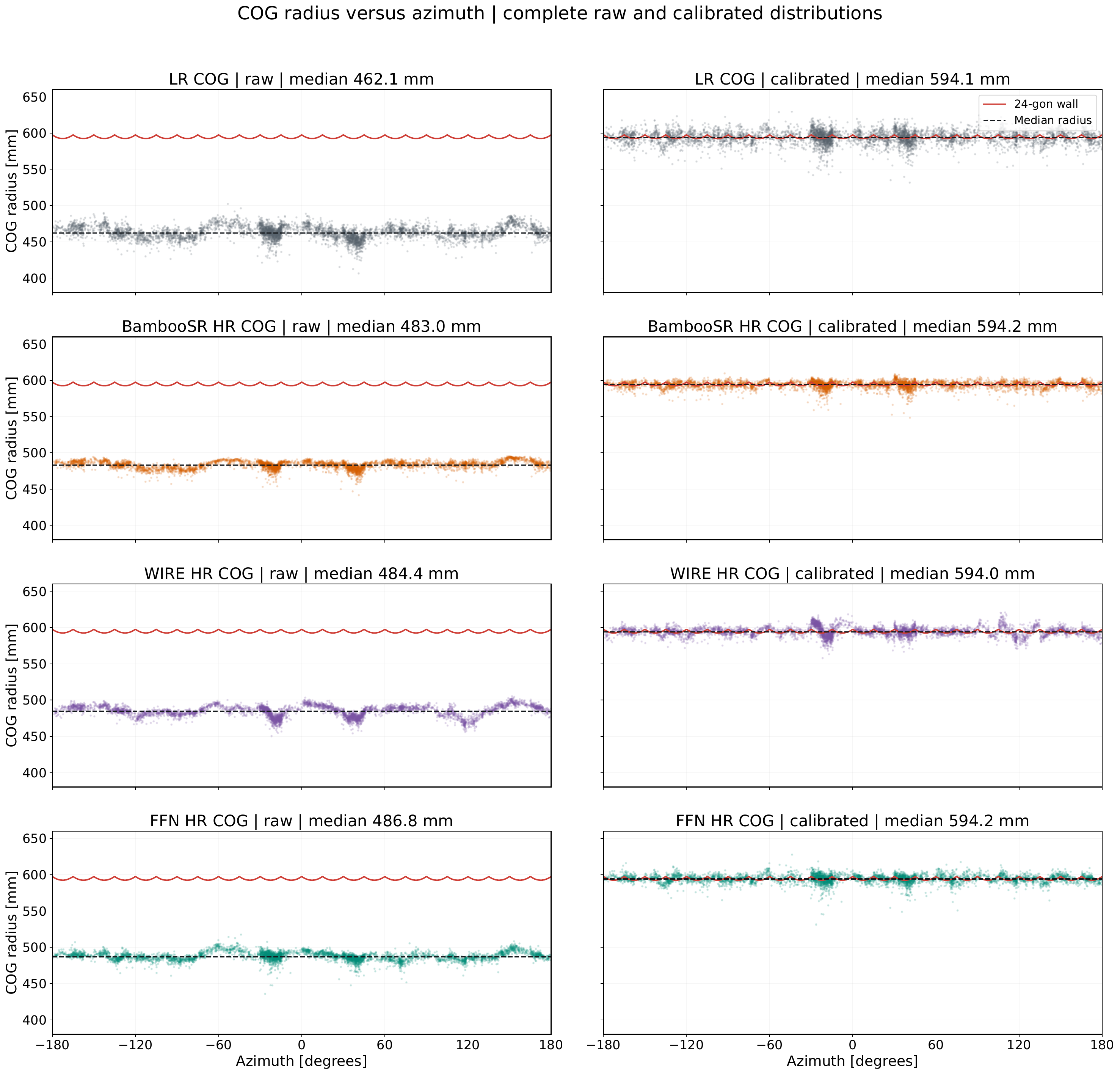}
    \caption{
    COG radius as a function of azimuth before and after the
    two-fold, 24-sector radial calibration.
    The red curve denotes the known 24-sided detector boundary.
    The right panels show that the calibration removes systematic
    radial and azimuthal offsets before wall-width comparison.
    }
    \label{fig:wall_phi_calibration}
\end{figure}

Fig.~\ref{fig:wall_phi_calibration} illustrates the role of this
procedure.
Before calibration, the reconstructed COG radius exhibits both a
method-dependent radial offset and an azimuth-dependent structure.
After sector-wise cross-calibration, the reconstructed wall population
follows the known polygonal boundary for all compared readouts.
The calibration therefore removes systematic radial and angular
distortions before the residual widths are compared; it is not itself
used as the performance metric.

\subsection{Wall Residual and Calibrated Position Resolution}
\label{app:wall_resolution_protocol}

After cross-calibration, the radial residual of event $e$ is defined as

\begin{equation}
    \Delta r_e
    =
    r_{e,\mathrm{corr}}
    -
    R_{\mathrm{wall}}(\varphi_e).
\end{equation}

Negative values correspond to positions reconstructed inside the
nominal detector boundary, whereas positive values correspond to
positions reconstructed outside it.
Because the resulting wall distribution can be asymmetric, we model
the residuals using a split-normal distribution with independent
inward and outward widths,

\begin{equation}
p(\Delta r)
\propto
\begin{cases}
\exp\left[
-\dfrac{(\Delta r-\mu)^2}{2\sigma_{\mathrm L}^{2}}
\right],
&
\Delta r < \mu,
\\[6pt]
\exp\left[
-\dfrac{(\Delta r-\mu)^2}{2\sigma_{\mathrm R}^{2}}
\right],
&
\Delta r \geq \mu.
\end{cases}
\end{equation}

The distribution is fit over
$\Delta r\in[-80,80]$~mm using 1-mm bins and a truncated,
normalized likelihood.
The free parameters are the distribution center $\mu$, the inward
width $\sigma_{\mathrm L}$, and the outward width
$\sigma_{\mathrm R}$.
The center $\mu$ remains a free fit parameter because the preceding
median-based radial calibration does not require the mode or fitted
center of the residual distribution to be exactly zero. Although $\sigma_{\mathrm R}$ is retained as a free parameter to model
the asymmetric residual distribution, we do not use it as a resolution
metric. The outward side is strongly affected by the hard detector
boundary and therefore does not provide the same interpretable measure
of inward migration as $\sigma_{\mathrm L}$. We consequently report
$\sigma_{\mathrm L}$ as the primary fitted wall-resolution metric.

We report the inward width $\sigma_{\mathrm L}$ as the calibrated
wall-event position resolution.
It is the fitted width of the inward side of the wall distribution,
rather than the ordinary standard deviation of only events with
negative residuals.
This inward width is particularly relevant to a surface-event
population because poorer radial reconstruction broadens the apparent
migration of boundary events toward the detector interior. To verify that the comparison does not depend only on the parametric
split-normal fit, we additionally report two fit-free statistics of
the same calibrated residual distribution. The 68\% containment
half-width is defined as

\begin{equation}
    w_{68}
    =
    \frac{
        Q_{84}(\Delta r)
        -
        Q_{16}(\Delta r)
    }{2},
\end{equation}

where $Q_p(\Delta r)$ denotes the $p$th percentile of the calibrated
radial residuals. For a Gaussian distribution, this quantity
corresponds approximately to one standard deviation, while remaining
well defined without assuming a Gaussian residual shape.

We also report the mean absolute error

\begin{equation}
    \mathrm{MAE}
    =
    \frac{1}{N}
    \sum_{e=1}^{N}
    |\Delta r_e|,
\end{equation}

which summarizes the average absolute deviation from the calibrated
detector boundary.

The calibrated residual distributions are shown in
Fig.~\ref{fig:wall_resolution}, and the corresponding metrics are
reported in Table~\ref{tab:wall_resolution}.
Under the common protocol, the original LR COG gives
$\sigma_{\mathrm L}=11.01$~mm, whereas BambooSR reduces the width to
$6.65$~mm.
FFN and WIRE yield $6.96$~mm and $7.04$~mm, respectively.
The fit-free metrics show the same ordering: BambooSR obtains
$w_{68}=4.19$~mm and an MAE of $3.57$~mm, compared with
$8.16$~mm and $6.88$~mm, respectively, for LR COG.



\subsection{{S2-Dependent Wall-Event Evaluation}}
\label{app:wall_s2_dependent}


\paragraph{{S2 distributions and training coverage.}}

\begingroup

To further examine real-data reconstruction performance across
different observed signal strengths, we analyze the S2 intensity
distribution of the fixed 5,583 wall-event sample and compare
it with the corresponding distribution of simulated training
inputs. Throughout this analysis, S2 intensity refers to the
total charge of the masked physical LR top array, consistent
with the model input definition. It characterizes the observed
S2 signal rather than directly representing the deposited
event energy.

\endgroup


\begin{figure}[!htbp]
    \centering
    \includegraphics[width=\linewidth]
    {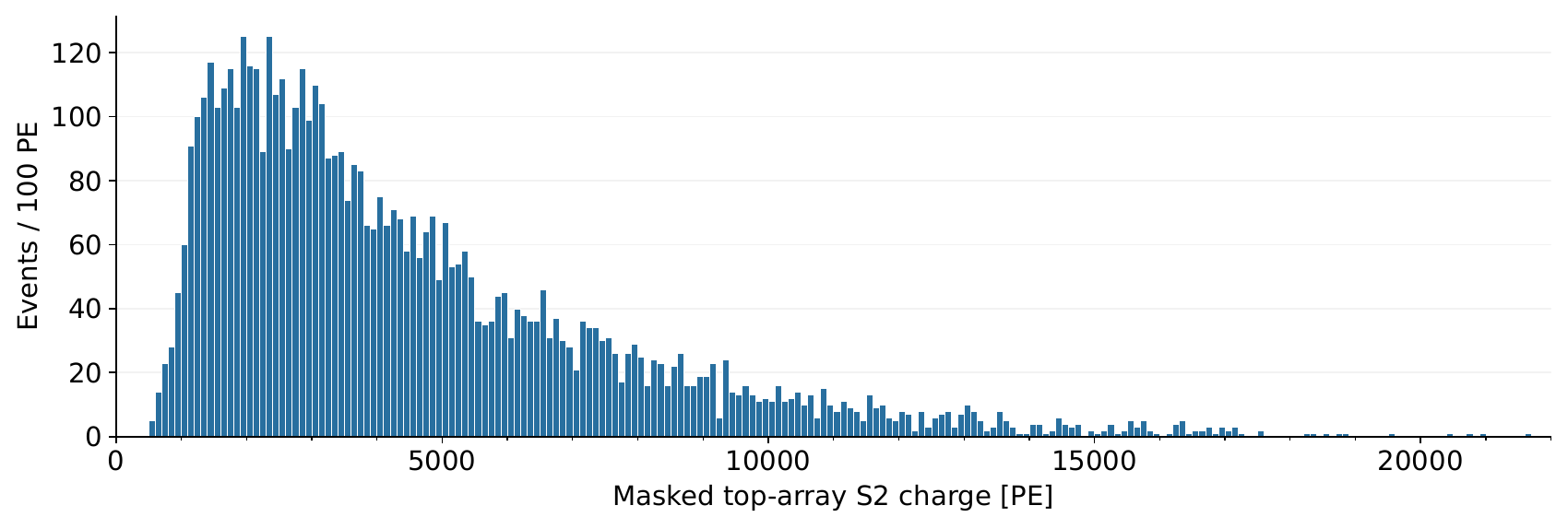}
    \caption{
    {
    Observed S2 intensity distribution of the fixed 5,583 real
    wall events, using 100 PE bins. The horizontal axis
    represents the summed top-array charge after masking
    the inactive physical PMT3, consistent with the
    signal-strength definition used for model inference.
    This quantity describes the observed S2 intensity and
    does not directly correspond to deposited energy.
    }
    }
    \label{fig:real_s2_distribution}
\end{figure}

\begingroup

The simulated training inputs span an observed masked LR
total-charge range of 12--5,849 PE, which differs from the
nominal photon-yield generation range. To characterize
reconstruction performance under different degrees of
training-data coverage, we define four S2 intensity intervals:
below 100 PE, 100--4,000 PE, 4,000--5,900 PE, and at least
5,900 PE. These correspond to a sparsely populated
low-intensity region, the densely populated training region,
a region of decreasing training density, and an intensity
range beyond the observed training inputs, respectively.
The 5,900 PE threshold is a rounded bin boundary; the actual
maximum training input is 5,849 PE. These intervals provide
a descriptive stratification based on training-data coverage
and should not be interpreted as distinct deposited-energy
ranges.

\endgroup


\begin{figure}[!htbp]
    \centering
    \includegraphics[width=\linewidth]
    {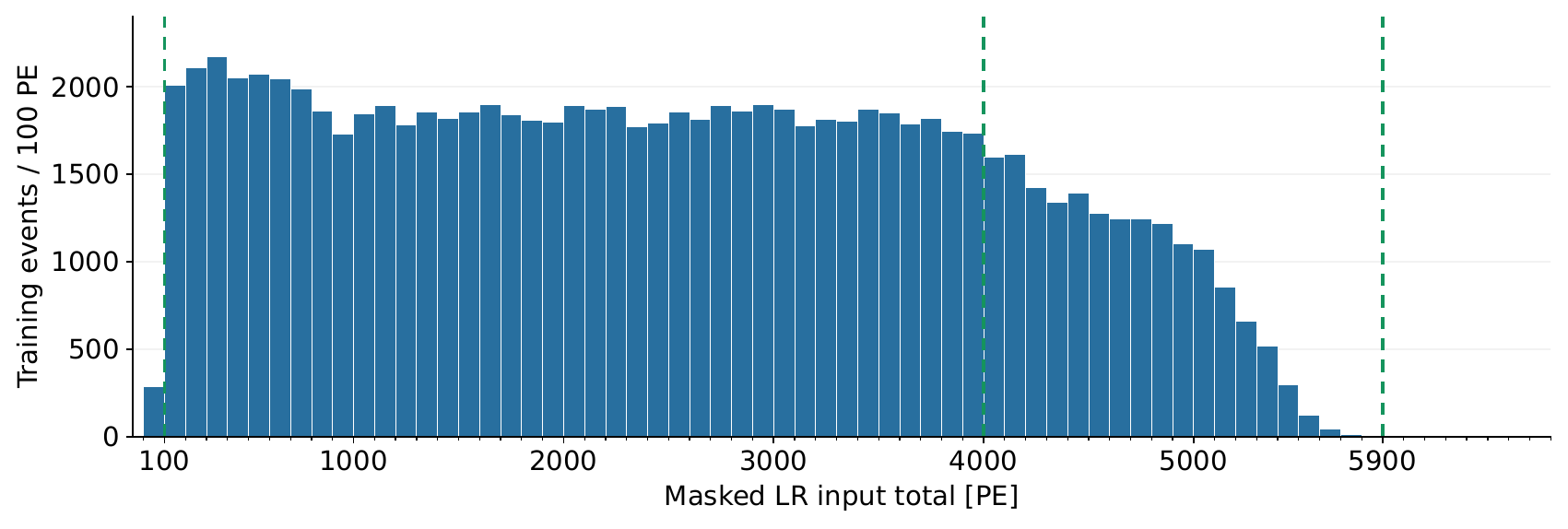}
    \caption{
    {
    Masked LR total-charge distribution in the simulated training set (100 PE bins). Green dashed lines mark the S2 intensity intervals used for stratified evaluation.
    }
    }
    \label{fig:training_s2_coverage}
\end{figure}

\begingroup

No real events fall below 100 PE. The remaining three
intervals contain 3,066, 1,078, and 1,439 events,
respectively, accounting for the entire real-data
evaluation sample.

\endgroup


\paragraph{{Stratified wall-residual performance.}}

\begin{figure}[!htbp]
    \centering
    \includegraphics[width=\linewidth]
    {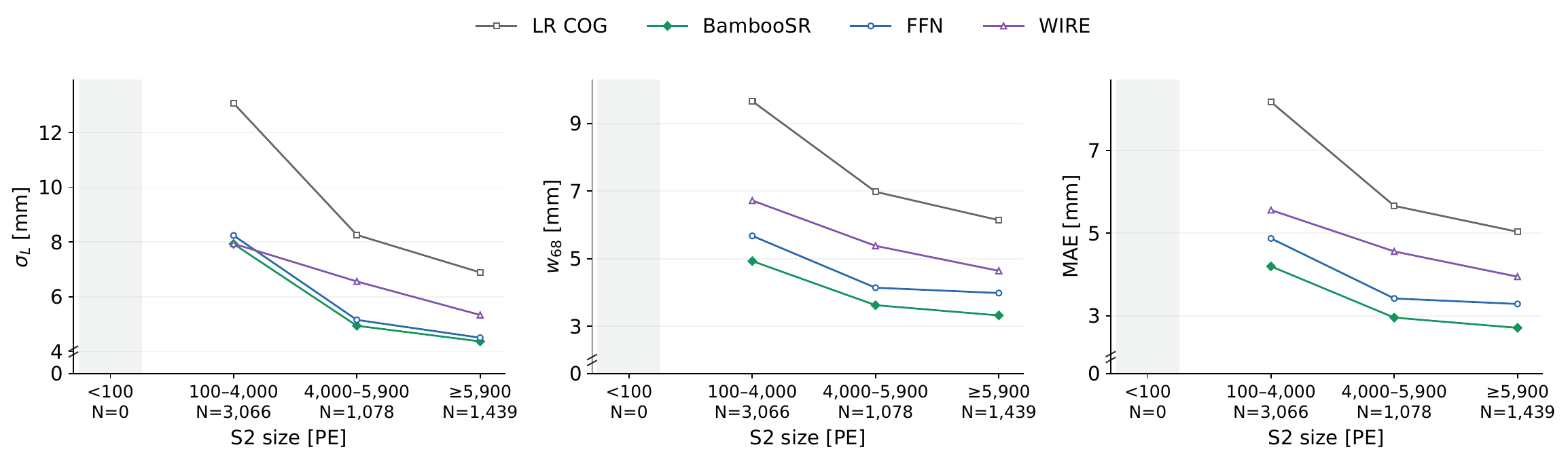}
    \caption{
    {
    Wall-residual metrics across S2 intensity intervals. Event counts are indicated along the horizontal axis; the $<100$ PE interval contains no events. For visualization, the 0--4 mm range of the $\sigma_{\mathrm L}$ axis and the 0--2 mm ranges of the $w_{68}$ and MAE axes are compressed, while the remaining ranges are linear.
    }
    }
    \label{fig:s2_wall_stratified}
\end{figure}

\begingroup

We evaluate LR COG, BambooSR, FFN, and WIRE within each S2
interval using the original fixed model checkpoints and the
common two-fold, 24-sector radial cross-calibration protocol
described in Appendix~\ref{app:wall_calibration}.
The calibration is performed using the full wall-event sample,
with each evaluation event calibrated using the opposite fold.
The resulting calibrated residuals are subsequently grouped
by S2 intensity. Neither the models nor the calibration
procedure are reoptimized for individual intervals.

Figure~\ref{fig:s2_wall_stratified} illustrates the S2-dependent
wall-residual metrics, with the corresponding numerical results
summarized in Table~\ref{tab:s2_wall_stratified}.
We report the fitted inward width $\sigma_{\mathrm L}$,
the fit-free containment half-width $w_{68}$, and MAE.
All three metrics are expressed in millimeters, with lower
values indicating better performance.

\endgroup


\begin{table}[!ht]
    \centering
    \caption{
    {
    Calibrated wall-residual metrics across S2 intensity
    intervals. All values are in mm (lower is better).
    No real events fall below 100 PE.
    }
    }
    \label{tab:s2_wall_stratified}

    \small
    \setlength{\tabcolsep}{6pt}
    \renewcommand{\arraystretch}{1.08}

    \begin{tabular}{llcccc}
        \toprule
        \textbf{S2 interval}
        & \textbf{Metric}
        & \textbf{LR COG}
        & \textbf{BambooSR}
        & \textbf{FFN}
        & \textbf{WIRE} \\
        \midrule

        \multirow{3}{*}{
            \makecell[l]{100--4,000 PE\\$N=3,066$}
        }
        & $\sigma_{\mathrm L}$
        & 13.0653
        & \best{7.9314}
        & 8.2386
        & \second{7.9386} \\

        & $w_{68}$
        & 9.6595
        & \best{4.9279}
        & \second{5.6734}
        & 6.7201 \\

        & MAE
        & 8.1747
        & \best{4.1947}
        & \second{4.8710}
        & 5.5578 \\

        \midrule

        \multirow{3}{*}{
            \makecell[l]{4,000--5,900 PE\\$N=1,078$}
        }
        & $\sigma_{\mathrm L}$
        & 8.2582
        & \best{4.9441}
        & \second{5.1579}
        & 6.5609 \\

        & $w_{68}$
        & 6.9787
        & \best{3.6237}
        & \second{4.1402}
        & 5.3789 \\

        & MAE
        & 5.6588
        & \best{2.9540}
        & \second{3.4171}
        & 4.5560 \\

        \midrule

        \multirow{3}{*}{
            \makecell[l]{$\geq$5,900 PE\\$N=1,439$}
        }
        & $\sigma_{\mathrm L}$
        & 6.8927
        & \best{4.3750}
        & \second{4.5088}
        & 5.3386 \\

        & $w_{68}$
        & 6.1390
        & \best{3.3199}
        & \second{3.9825}
        & 4.6397 \\

        & MAE
        & 5.0324
        & \best{2.7062}
        & \second{3.2847}
        & 3.9449 \\

        \bottomrule
    \end{tabular}
\end{table}


\paragraph{{Interpretation of S2-dependent results.}}

\begingroup

BambooSR achieves the lowest point estimates of
$\sigma_{\mathrm L}$, $w_{68}$, and MAE across all three
populated S2 intervals. In the 100--4,000 PE interval,
its fitted inward width is close to that of WIRE
(7.9314 versus 7.9386 mm), while the differences in
$w_{68}$ and MAE are more pronounced.
These complementary metrics characterize different aspects
of the wall-residual distribution. Small differences between
point estimates should not be interpreted as statistically
significant without a corresponding uncertainty analysis.

Notably, the 1,439 real events in the $\geq$5,900 PE interval
have masked LR total charges exceeding the observed range
of the simulated training inputs. BambooSR nevertheless
maintains the lowest point estimates across all three
wall-residual metrics in this interval, with
$\sigma_{\mathrm L}=4.3750$ mm,
$w_{68}=3.3199$ mm, and MAE $=2.7062$ mm.
This provides evidence of reconstruction performance beyond
the training input's observed signal-strength range for the
evaluated wall-event population. 

\endgroup


\subsection{Interpretation and Scope}
\label{app:wall_interpretation}

The wall-event study is intended as a real-data downstream validation
of the reconstructed S2 representation rather than an independent
measurement of absolute two-dimensional position accuracy.
Because true event-level interaction coordinates are unavailable,
the reported metrics characterize the calibrated radial spread of a
known boundary population rather than the Euclidean error between a
reconstructed and true interaction position.

The comparison is deliberately controlled across readouts.
The same 5,583 events, the same COG estimator, the same polygonal wall
geometry, and the same two-fold sector calibration are applied to the
original LR readout and to every reconstructed HR readout.
Consequently, differences in the resulting wall widths measure how the
upstream signal representation affects a fixed downstream estimator,
rather than differences in event selection or downstream model
capacity.

This evaluation is particularly relevant to signal super-resolution
because the objective is not only to reduce simulated channel-level
errors, but also to recover spatial structure that remains useful for
real detector analysis.
A narrower calibrated wall distribution therefore provides evidence
that improvements observed under paired simulation transfer to
position reconstruction on real detector data.

At the same time, this measure is boundary-specific and does not
provide event-level two-dimensional ground-truth errors.
It should also not be interpreted as evidence of improved energy
reconstruction or dark-matter sensitivity.
Its role here is specifically to evaluate the downstream utility of
the reconstructed S2 representation under a simple and common position
estimator.

\section{Reproducibility and Statistical Robustness}
\label{app:reproducibility}

\subsection{Reproducibility Protocol}
\label{app:repro_protocol}

The experiments in this work are defined by specified data splits,
sensor geometries, model configurations, and evaluation protocols.
The paired simulation benchmark contains 112,890 events generated at
11,289 source positions, with ten stochastic realizations per
position.
The split is performed by source position, yielding 90,330 training
events, 11,280 validation events, and 11,280 test events, with no
source position shared across partitions.

All learned methods use the same paired LR--HR benchmark, physical
PMT mask, virtual HR geometry, and evaluation metrics.
For BambooSR, checkpoint selection is based on validation Poisson NLL.
The main training configuration uses Adam with a learning rate of
$10^{-4}$, batch size 8, 32 sampled HR channels per event during
training, a maximum of 160 epochs, and early stopping with patience
15.
Additional implementation and optimization details are provided in
Appendix~\ref{app:model_details} and
Appendix~\ref{app:baselines}.

The real-data downstream evaluation uses a fixed sample of 5,583
PandaX-4T Run~2 wall events.
All compared readouts are evaluated using the same event sample,
charge-centroid estimator, 24-sector detector-boundary model, and
two-fold radial cross-calibration described in
Appendix~\ref{app:wall_reconstruction}.
No event-level true interaction coordinates are used in this
evaluation.


\subsection{{
Statistical Robustness and Independent Evaluation}}
\label{app:statistical_robustness}


\paragraph{{Training-Seed Robustness.}}

\begingroup

We assess training-seed robustness for the three INR methods
evaluated in both the simulated signal-reconstruction benchmark
and the real-data downstream study: BambooSR, FFN, and WIRE.
Each method is independently trained with three random seeds,
using the same data splits, training configurations, and
validation-based checkpoint selection protocol.
All runs follow the original upstream and downstream evaluation
procedures.

Table~\ref{tab:seed_robustness} reports the mean and sample
standard deviation across the three runs.
BambooSR achieves the lowest mean error across all eight
upstream metrics and all three downstream metrics.
In particular, its upstream RMSE is
$2.1971\pm0.0118$ PE/channel, compared with
$2.4132\pm0.1175$ for FFN and
$2.3572\pm0.0735$ for WIRE.
BambooSR also has the smallest run-to-run standard deviation
in six upstream metrics and all three downstream metrics.

\endgroup

\begin{table}[!htbp]
    \centering
    \caption{
    {
    Reconstruction metrics across 3 training seeds
    (mean $\pm$ sample standard deviation).
    Best and second-best mean values are highlighted.
    All metrics are lower-is-better.
    }
    }
    \label{tab:seed_robustness}

    \footnotesize
    \setlength{\tabcolsep}{4pt}
    \renewcommand{\arraystretch}{1.12}

    \begin{tabular}{@{}lccc@{}}
        \toprule
        \textbf{Metric}
        & \textbf{BambooSR}
        & \textbf{FFN}
        & \textbf{WIRE} \\
        \midrule

        \multicolumn{4}{l}{
        \textit{Upstream: simulated HR reconstruction}} \\
        \addlinespace[2pt]

        RMSE (PE/ch)
        & \best{$2.1971\pm0.0118$}
        & $2.4132\pm0.1175$
        & \second{$2.3572\pm0.0735$} \\

        MAE (PE/ch)
        & \best{$0.6376\pm0.0001$}
        & $0.6521\pm0.0106$
        & \second{$0.6437\pm0.0041$} \\

        Poisson deviance
        & \best{$0.7563\pm0.0004$}
        & $0.7665\pm0.0034$
        & \second{$0.7623\pm0.0015$} \\

        Total relative MAE (\%)
        & \best{$2.5831\pm0.0155$}
        & \second{$3.1277\pm0.1087$}
        & $3.2086\pm0.4257$ \\

        Absolute total bias (\%)
        & \best{$0.6319\pm0.5020$}
        & $0.7872\pm0.4693$
        & \second{$0.7621\pm0.8915$} \\

        Shape TV
        & \best{$0.1688\pm0.0004$}
        & $0.1707\pm0.0036$
        & \second{$0.1700\pm0.0016$} \\

        PMT3-region RMSE (PE/ch)
        & \best{$2.5539\pm0.2670$}
        & \second{$2.9578\pm0.3217$}
        & $3.0852\pm0.0455$ \\

        Edge RMSE (PE/ch)
        & \best{$2.2803\pm0.0595$}
        & \second{$2.5366\pm0.1663$}
        & $2.6779\pm0.1835$ \\

        \midrule
        \multicolumn{4}{l}{
        \textit{Downstream: real wall-event reconstruction}} \\
        \addlinespace[2pt]

        $\sigma_{\mathrm L}$ (mm)
        & \best{$6.5201\pm0.1525$}
        & \second{$6.7428\pm0.2000$}
        & $6.7797\pm0.2829$ \\

        $w_{68}$ (mm)
        & \best{$4.2519\pm0.0576$}
        & \second{$4.5467\pm0.2834$}
        & $5.0470\pm0.7084$ \\

        MAE (mm)
        & \best{$3.6100\pm0.0339$}
        & \second{$3.9395\pm0.2238$}
        & $4.3190\pm0.5639$ \\

        \bottomrule
    \end{tabular}
\end{table}


\paragraph{{Paired Bootstrap Uncertainty.}}

\begingroup

We estimate evaluation-sample uncertainty using 1,500 paired
bootstrap resamples of the fixed models reported in the
original main tables. For each baseline, we define
$\Delta$ as the BambooSR metric minus the baseline metric;
negative values therefore favor BambooSR.
We report the original-sample difference and its pointwise
95\% confidence interval, obtained from the 2.5th and
97.5th percentiles of the bootstrap difference distribution.

For simulated reconstruction, bootstrap resampling is
performed at the source-position level.
The original test set contains 1,128 source positions,
each with ten photon realizations.
Each replicate samples 1,128 source-position groups with
replacement and retains all events from the sampled groups.
The same sampling indices are applied to all methods.

Table~\ref{tab:bootstrap_simulation} summarizes the results.
All eight confidence intervals favor BambooSR over FFN.
Against WIRE, six intervals exclude zero in favor of
BambooSR, while the Shape TV and PMT3-region RMSE intervals
include zero.

\endgroup


\begin{table}[!htbp]
    \centering
    \caption{
    {
    Paired source-position bootstrap on the simulated test
    set (1,500 resamples).
    Differences are BambooSR minus baseline.
    Values are original-sample differences with pointwise
    95\% confidence intervals.
    }
    }
    \label{tab:bootstrap_simulation}

    \footnotesize
    \setlength{\tabcolsep}{4pt}
    \renewcommand{\arraystretch}{1.08}

    \begin{tabular}{@{}llrr@{}}
        \toprule
        \textbf{Metric}
        & \textbf{Baseline}
        & $\boldsymbol{\Delta}$
        & \textbf{95\% CI} \\
        \midrule

        \multirow{2}{*}{RMSE}
        & WIRE & $-0.225868$
        & $[-0.287864,-0.166292]$ \\
        & FFN  & $-0.360980$
        & $[-0.389507,-0.330483]$ \\

        \addlinespace[2pt]

        \multirow{2}{*}{MAE}
        & WIRE & $-0.007017$
        & $[-0.009236,-0.004797]$ \\
        & FFN  & $-0.026684$
        & $[-0.028648,-0.024638]$ \\

        \addlinespace[2pt]

        \multirow{2}{*}{Poisson deviance}
        & WIRE & $-0.006248$
        & $[-0.008231,-0.004422]$ \\
        & FFN  & $-0.014371$
        & $[-0.015611,-0.013081]$ \\

        \addlinespace[2pt]

        \multirow{2}{*}{Total relative MAE}
        & WIRE & $-1.109957$
        & $[-1.264300,-0.964577]$ \\
        & FFN  & $-0.436873$
        & $[-0.526341,-0.353810]$ \\

        \addlinespace[2pt]

        \multirow{2}{*}{Absolute total bias}
        & WIRE & $-1.694123$
        & $[-1.832615,-1.519600]$ \\
        & FFN  & $-1.086640$
        & $[-1.212648,-0.951444]$ \\

        \addlinespace[2pt]

        \multirow{2}{*}{Shape TV}
        & WIRE & $-0.000187$
        & $[-0.001111,0.000717]$ \\
        & FFN  & $-0.005943$
        & $[-0.006535,-0.005324]$ \\

        \addlinespace[2pt]

        \multirow{2}{*}{PMT3-region RMSE}
        & WIRE & $-0.350267$
        & $[-1.178782,0.320874]$ \\
        & FFN  & $-0.581482$
        & $[-1.076227,-0.088857]$ \\

        \addlinespace[2pt]

        \multirow{2}{*}{Edge RMSE}
        & WIRE & $-0.577515$
        & $[-0.783970,-0.362951]$ \\
        & FFN  & $-0.401775$
        & $[-0.480239,-0.329274]$ \\

        \bottomrule
    \end{tabular}

    \par\vspace{2pt}
    \begin{minipage}{\linewidth}
    \footnotesize
    {
    \emph{Units:} Count-error differences are in PE/channel;
    percentage-metric differences are in percentage points.
    Shape TV and Poisson deviance are dimensionless.
    }
    \end{minipage}
\end{table}


\begingroup

For real wall events, we perform paired event-level bootstrap
resampling within the original two folds.
Each replicate preserves the fold sizes and re-estimates
the sector-wise cross-calibration from the opposite resampled
fold. We then recompute the calibrated residuals,
refit $\sigma_{\mathrm L}$, and evaluate $w_{68}$ and MAE.
All 1,500 bootstrap replicates are valid.

As shown in Table~\ref{tab:bootstrap_wall}, all six confidence
intervals lie below zero, supporting lower calibrated
wall-residual errors for BambooSR under the common downstream
evaluation protocol. These bootstrap intervals characterize
evaluation-sample uncertainty for fixed models, separately
from the training-seed variability examined above.

\endgroup

\begin{table}[!htbp]
    \centering
    \caption{
    {
    Paired bootstrap differences on real wall events
    (1,500 resamples).
    Original-sample differences and pointwise 95\%
    confidence intervals are reported in mm.
    Negative differences favor BambooSR.
    }
    }
    \label{tab:bootstrap_wall}

    \small
    \setlength{\tabcolsep}{5pt}
    \renewcommand{\arraystretch}{1.12}

    \begin{tabular}{@{}llrr@{}}
        \toprule
        \textbf{Metric}
        & \textbf{Baseline}
        & $\boldsymbol{\Delta}$ (mm)
        & \textbf{95\% CI (mm)} \\
        \midrule

        \multirow{2}{*}{$\sigma_{\mathrm L}$}
        & WIRE & $-0.384$
        & $[-0.851,-0.019]$ \\
        & FFN  & $-0.304$
        & $[-0.689,-0.043]$ \\

        \addlinespace[2pt]

        \multirow{2}{*}{$w_{68}$}
        & WIRE & $-1.663$
        & $[-1.912,-1.467]$ \\
        & FFN  & $-0.642$
        & $[-0.808,-0.520]$ \\

        \addlinespace[2pt]

        \multirow{2}{*}{MAE}
        & WIRE & $-1.377$
        & $[-1.515,-1.272]$ \\
        & FFN  & $-0.610$
        & $[-0.693,-0.542]$ \\

        \bottomrule
    \end{tabular}
\end{table}


\paragraph{{Fresh Independent Simulated Test Set.}}

\begingroup

Model checkpoints were selected using validation data rather
than test performance. Although aggregate test diagnostics
were examined during early method development, they were
not used for checkpoint selection.

To provide an additional independent evaluation, we generated
a new simulated test set after freezing the final models and
evaluation protocol. The new set follows the original simulation
configuration and contains 1,000 new source positions with
ten photon realizations each, totaling 10,000 events.
None of the new source positions exactly overlaps with
the original dataset.

BambooSR, FFN, and WIRE are evaluated using their original
main-table checkpoints, whose hashes were recorded before
the new data were generated.
No retraining, fine-tuning, or checkpoint reselection is
performed.

Table~\ref{tab:fresh_holdout} reports the results.
BambooSR achieves the lowest error in seven of eight
metrics. Its RMSE is 2.1573 PE/channel, compared with
2.5131 for FFN and 2.3618 for WIRE, corresponding to
reductions of 14.16\% and 8.66\%, respectively.
WIRE achieves a slightly lower PMT3-region RMSE.
The new test set therefore provides additional independent
evidence of BambooSR's RMSE advantage under the same
simulation configuration.

\endgroup

\begin{table}[!htbp]
    \centering
    \caption{
    {
    Signal reconstruction on the newly generated
    10,000-event independent simulated test set.
    Original frozen checkpoints are used for all methods.
    Lower values indicate better performance.
    }
    }
    \label{tab:fresh_holdout}

    \small
    \setlength{\tabcolsep}{5pt}
    \renewcommand{\arraystretch}{1.1}

    \begin{tabular}{@{}lccc@{}}
        \toprule
        \textbf{Metric}
        & \textbf{BambooSR}
        & \textbf{FFN}
        & \textbf{WIRE} \\
        \midrule

        RMSE (PE/ch)
        & \best{2.157281}
        & 2.513060
        & \second{2.361794} \\

        MAE (PE/ch)
        & \best{0.627664}
        & 0.653342
        & \second{0.633883} \\

        Poisson deviance
        & \best{0.749079}
        & 0.763434
        & \second{0.755137} \\

        Total relative MAE (\%)
        & \best{2.582762}
        & \second{3.098439}
        & 3.585716 \\

        Absolute total bias (\%)
        & \best{0.080492}
        & \second{1.063582}
        & 1.496337 \\

        Shape TV
        & \best{0.169652}
        & 0.175511
        & \second{0.169925} \\

        PMT3-region RMSE (PE/ch)
        & \second{2.571732}
        & 3.279291
        & \best{2.525910} \\

        Edge RMSE (PE/ch)
        & \best{2.257469}
        & \second{2.635282}
        & 2.760775 \\

        \bottomrule
    \end{tabular}
\end{table}


\section{Scope and Limitations}
\label{app:limitations}

BambooSR is developed as a detector-reconstruction method rather than
as a complete dark-matter analysis pipeline.
The scope of this work is to test whether spatial information lost
under sparse and incomplete S2 readout can be recovered through a
continuous signal representation, and whether the recovered structure
remains useful for downstream detector reconstruction.
We directly evaluate the first step using paired LR--HR simulation and
the second using real PandaX-4T Run~2 wall events.
In particular, the real-data study shows that the improved S2
representation can sharpen wall-event position reconstruction under a
common downstream estimator.

The scientific impact of improved position reconstruction can extend
beyond the position metric itself.
More accurate transverse reconstruction can improve
position-dependent signal corrections, sharpen fiducial-volume
boundaries, and reduce the apparent inward migration of
surface-background events~\citep{Qian_2025}.
These effects can propagate to reconstructed energy quantities and
background rejection and may therefore improve the sensitivity of
rare-event searches.
Quantifying the resulting change in the final dark-matter sensitivity,
however, requires the complete downstream physics-analysis chain and
is beyond the scope of the present study.

The HR supervision used in this work is simulation-derived.
{
The virtual HR targets are constructed by aggregating the
same propagated photon realizations over different photocathode
geometries, rather than by operating a second physical sensor array.} As detailed in Appendix~\ref{app:pair_construction}, the virtual HR
labels therefore represent geometry-derived finite-area photon counts
and do not include a complete small-PMT-specific photo-detection and
electronics response.
The present results establish the utility of this physically motivated
virtual sensing configuration, while experimental validation with an
actual denser readout remains a separate step.


\begingroup

Although the implicit representation can be queried continuously in the detector plane, our cross-layout evaluation is limited to three co-centered HR layouts (397, 1,261, and 1,951 channels) paired with the same physical 169-channel PandaX-4T top array. Generalization to different physical LR sensor configurations and detector geometries remains to be evaluated.
\endgroup

\begingroup

Finally, physics cuts select real PandaX-4T wall events
originating from the detector boundary, but cannot determine
each event's exact interaction location along the wall.
Event-level ground-truth coordinates are therefore
experimentally unavailable for these events.
Accordingly, the reported real-data resolution is evaluated
using the calibrated radial spread of the wall-event
population, rather than event-wise two-dimensional position
errors. This boundary-based evaluation provides a
physically motivated assessment of position reconstruction
for surface events under the available experimental
conditions.
\endgroup



\begingroup

\section{{Additional Direct-Prediction Baselines}}
\label{app:direct_prediction_baselines}
\endgroup

\begingroup

To further examine the role of the proposed signal reconstruction
approach, we introduce two direct prediction baselines.
The first directly predicts HR channel counts from LR readouts,
evaluating signal reconstruction under a fixed output layout.
The second directly predicts two-dimensional positions from LR
readouts, comparing direct position estimation with the two-stage
pipeline of signal super-resolution followed by position reconstruction.
Each baseline is implemented using an MLP with a trainable parameter
count comparable to that of BambooSR.

\endgroup


\begingroup

\subsection{{Direct HR Channel Count Prediction}}
\label{app:direct_count_prediction}
\endgroup

\begingroup

The direct count-prediction MLP takes the same masked LR readout
as BambooSR. Specifically, the charge fractions from the 169 channels
are concatenated with a total-charge condition, forming a
170-dimensional input. The network architecture is:

\[
170 \rightarrow 128 \rightarrow 32 \rightarrow 44 \rightarrow 1261.
\]

The first two layers (170 $\rightarrow$ 128 $\rightarrow$ 32)
form the input encoder, while the subsequent layers
(32 $\rightarrow$ 44 $\rightarrow$ 1261) constitute the direct
count-prediction head. ReLU activations are applied after the
128-dimensional and 44-dimensional hidden layers. The output is
passed through a Softplus activation to ensure non-negative
predictions, and then scaled by the input total charge to recover
the count scale. This scaling does not enforce equality between
the predicted HR total and the input LR total. The network contains
\textbf{84,213 trainable parameters}, comparable to the
\textbf{85,447 parameters} of BambooSR.

The baseline uses the same source-location-exclusive data splits,
inactive-channel masks, and HR channel-count targets as BambooSR.
It is trained using the Poisson negative log-likelihood loss and
the Adam optimizer, with a learning rate of $10^{-4}$ and a batch
size of 8. During training, 32 HR target channels are sampled per
batch. Training is performed for up to 160 epochs, with early
stopping if the validation loss does not improve for 15 consecutive
epochs. The checkpoint with the lowest validation Poisson negative
log-likelihood is selected. Both validation and test evaluation
use the complete 1,261-channel output.

We evaluate the baseline on the same simulated test events as
BambooSR. Table~\ref{tab:direct_count_baseline} reports the eight
upstream reconstruction metrics used in the main paper, covering
channel-level count accuracy, event-level total signal, spatial
distribution, and reconstruction performance in challenging
detector regions.

\endgroup


\begin{table}[!htbp]
    \centering
    \caption{
    {
    Upstream reconstruction comparison between the direct
    count-prediction MLP and BambooSR.
    PMT3-region and edge errors measure performance near the
    inactive channel and for near-wall source positions,
    respectively. Lower values indicate better performance.
    }
    }
    \label{tab:direct_count_baseline}
    \renewcommand{\arraystretch}{1.15}
    \setlength{\tabcolsep}{4pt}
    \resizebox{\linewidth}{!}{%
    \begin{tabular}{l ccc ccc cc}
        \toprule
        \multirow{2}{*}{\textbf{Method}}
        & \multicolumn{3}{c}{Pixel-level Fidelity}
        & \multicolumn{3}{c}{Event-level Fidelity}
        & \multicolumn{2}{c}{Challenging Regions} \\
        \cmidrule(lr){2-4}
        \cmidrule(lr){5-7}
        \cmidrule(lr){8-9}
        & \makecell{RMSE$\downarrow$\\{[PE/ch]}}
        & \makecell{MAE$\downarrow$\\{[PE/ch]}}
        & \makecell{Poisson\\Dev.$\downarrow$}
        & \makecell{Total Rel.\\MAE$\downarrow$ [\%]}
        & \makecell{$|$Total Bias$|$\\$\downarrow$ [\%]}
        & \makecell{Shape\\TV$\downarrow$}
        & \makecell{PMT3 RMSE$\downarrow$\\{[PE/ch]}}
        & \makecell{Edge RMSE$\downarrow$\\{[PE/ch]}} \\
        \midrule

        Direct Count MLP
            & 7.744
            & 1.001
            & 1.133
            & 8.762
            & 6.925
            & 0.249
            & 7.454
            & 7.157 \\

        \midrule

        \textbf{BambooSR (Ours)}
            & \best{2.185}
            & \best{0.638}
            & \best{0.756}
            & \best{2.580}
            & \best{0.052}
            & \best{0.169}
            & \best{2.745}
            & \best{2.311} \\

        \bottomrule
    \end{tabular}%
    }
\end{table}


\begingroup

The direct count-prediction MLP yields higher errors across all
eight reported metrics than BambooSR. The differences are
particularly pronounced in overall channel-count reconstruction
and total-signal estimation. These results indicate that directly
predicting a fixed set of HR channel counts from the LR readout
is less effective than the proposed reconstruction approach under
the evaluated configuration. The contributions of the continuous
representation, physics-derived features, and finite-area
integration are further examined through the controlled experiments
in the main paper.

\endgroup


\begingroup

\subsection{{Direct Two-Dimensional Position Prediction}}
\label{app:direct_position_prediction}
\endgroup

\begingroup

The direct position-prediction MLP takes the masked and normalized
charges from the 169 physical channels as input and directly
predicts the two-dimensional event position. Its architecture is:

\[
169 \rightarrow 224 \rightarrow 128 \rightarrow 96
\rightarrow 64 \rightarrow 2.
\]

LeakyReLU activations with a negative slope of 0.1 are applied
after each hidden layer, followed by a linear output layer.
The network contains \textbf{85,602 trainable parameters},
comparable to the \textbf{85,447 parameters} of BambooSR.

This baseline is trained using the true two-dimensional positions
of simulated events as supervision and follows the same
source-location-exclusive data splits. Training uses the AdamW
optimizer with a batch size of 1,024, for up to 100 epochs,
with an early-stopping patience of 20 epochs. The checkpoint is
selected based on the validation two-dimensional position RMSE.
Real wall events are not used for training or checkpoint selection.
In contrast, BambooSR is supervised by HR channel counts and
converts its reconstructed readout into position estimates using COG.

Both methods are evaluated on the same set of 5,583 real wall
events under a unified two-fold, 24-sector radial cross-calibration
protocol. For each evaluation event, its calibration coefficient
is estimated exclusively from the opposite fold. The event list
and calibration folds are kept identical for both methods.

Table~\ref{tab:direct_position_baseline} reports the fitted inward
wall-residual width, $\sigma_L$, together with the fit-free
containment width, $w_{68}$, and mean absolute error (MAE).
These metrics characterize calibrated radial residuals relative
to the detector boundary and do not represent absolute
two-dimensional position errors.

\endgroup


\begin{table}[!htbp]
    \centering
    \caption{
    {
    Real-data wall-event evaluation of the direct position-prediction
    MLP and BambooSR + COG. Lower values indicate better performance.
    }
    }
    \label{tab:direct_position_baseline}
    \renewcommand{\arraystretch}{1.15}
    \setlength{\tabcolsep}{8pt}
    \begin{tabular}{l ccc}
        \toprule
        \textbf{Method}
        & \makecell{$\sigma_L\downarrow$\\{[mm]}}
        & \makecell{$w_{68}\downarrow$\\{[mm]}}
        & \makecell{MAE$\downarrow$\\{[mm]}} \\
        \midrule

        Direct Position MLP
            & 7.52
            & 6.41
            & 5.23 \\

        \midrule

        \textbf{BambooSR + COG}
            & \best{6.65}
            & \best{4.19}
            & \best{3.57} \\

        \bottomrule
    \end{tabular}
\end{table}


\begingroup

BambooSR + COG achieves lower values across all three wall-residual
metrics than the direct position-prediction MLP. The consistent
differences across the fitted and fit-free metrics indicate
improved wall-event reconstruction under the common calibration
protocol. This comparison provides evidence that reconstructing
a higher-resolution signal representation can offer advantages
over directly estimating event positions from the original sparse
readout under the evaluated setting.

\endgroup


\section{{Frozen-Model Evaluation Across Different HR Output Layouts}}
\label{app:hr_layouts}


\subsection{{HR Layout Design and Dimensional Rationale}}
\label{app:hr_layout_design}

\begin{figure}[!htbp]
    \centering
    \includegraphics[width=0.95\linewidth]
    {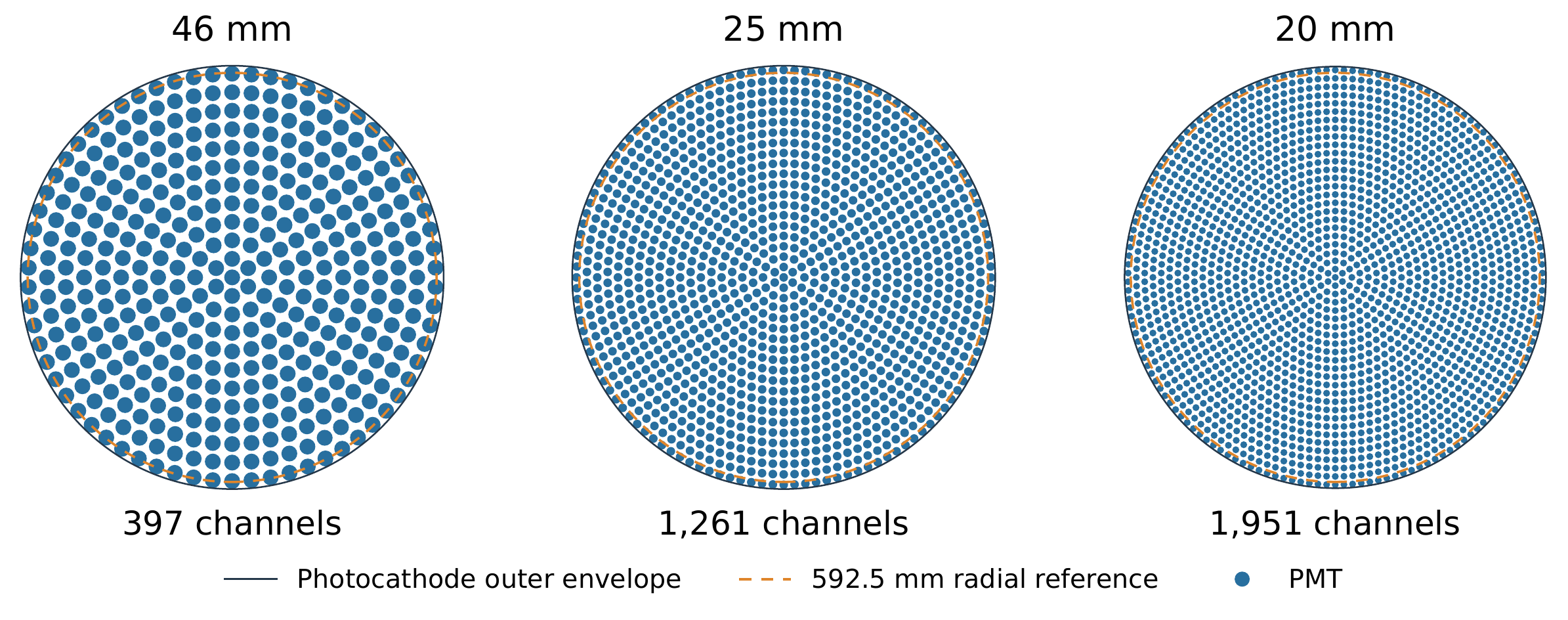}
    \caption{
    {
    Three HR photocathode layouts, shown from left to right:
    46\,mm / 397 channels, 25\,mm / 1,261 channels, and
    20\,mm / 1,951 channels.
    Blue disks indicate the effective photocathode areas,
    dark solid lines indicate their outer envelope, and
    the orange dashed circle denotes the reference radius
    of 592.5\,mm.
    All layouts are shown at the same spatial scale.
    }
    }
    \label{fig:hr_output_layouts}
\end{figure}

\begingroup

To examine the querying and integration capabilities of the
continuous signal representation under different output sensor
densities, we introduce two additional HR layouts alongside
the original 1,261-channel layout: a coarser 397-channel layout
and a denser 1,951-channel layout. All three HR layouts share
the same detector center and readout region, while the input
remains the same 169-channel physical readout.

The original layout uses HR photocathodes with a diameter of
25\,mm, guided by the effective photocathode size of the
Hamamatsu R7057 as a geometric reference~\citep{HamamatsuR7057}.
The two additional layouts use photocathode diameters of
46\,mm and 20\,mm, respectively, corresponding to effective
photocathode dimensions available in existing Hamamatsu products,
such as the R13089 and R4998~\citep{HamamatsuR13089,HamamatsuR4998}.
Thus, the three layouts are grounded in physically available
photocathode dimensions rather than arbitrarily selected
super-resolution scales.

These product specifications are used solely to determine
the geometric dimensions of the HR photocathodes. All layouts
are generated from the same underlying photon propagation
results by aggregating readouts over different photocathode
regions. No model-specific quantum efficiency, collection
efficiency, gain, or electronics response is introduced.
Accordingly, this experiment evaluates count reconstruction
when the output photocathode size and sampling density change,
rather than simulating the detector-specific responses of
individual PMT models.

The three HR layouts are illustrated in Fig.~\ref{fig:hr_output_layouts}.
The HR photocathodes do not overlap, and the outermost photocathodes
in all three layouts intersect a reference circle with a radius
of 592.5\,mm.

\endgroup


\begin{table}[!htbp]
    \centering
    \caption{
    {
    Physical input and HR output layouts.
    The channel-count ratio is calculated relative to the
    169-channel physical input.
    }
    }
    \label{tab:hr_layout_specs}
    \renewcommand{\arraystretch}{1.15}
    \setlength{\tabcolsep}{8pt}
    \begin{tabular}{l ccc}
        \toprule
        \textbf{Layout}
        & \makecell{Photocathode\\diameter [mm]}
        & \makecell{Number of\\channels}
        & \makecell{Channel-count\\ratio} \\
        \midrule

        Physical LR input
            & 64
            & 169
            & 1.00 \\

        Coarser HR layout
            & 46
            & 397
            & 2.35 \\

        Original HR layout
            & 25
            & 1,261
            & 7.46 \\

        Denser HR layout
            & 20
            & 1,951
            & 11.54 \\

        \bottomrule
    \end{tabular}
\end{table}


\subsection{{Frozen Models and Evaluation Protocol}}
\label{app:hr_layout_protocol}

\begingroup

We evaluate the original BambooSR, FFN, WIRE, SIREN, and SASNet
models, which were trained on the 25\,mm / 1,261-channel layout
and selected using the validation set. All model parameters
remain frozen. No retraining, fine-tuning, or checkpoint
reselection is performed for the additional layouts.
For each event, all models receive the same masked LR input
and integrate their predicted continuous fields over the
photocathode regions of each HR layout to obtain the corresponding
channel counts. Finite-area integration uses 128 quadrature
points per channel with the corresponding area weights.

All three layouts are evaluated on the same 11,280 simulated
test events. The ground-truth targets for the additional layouts
are generated by re-aggregating the same underlying photon
realizations over the corresponding HR photocathode regions.
As a consistency check of the aggregation procedure, we also
regenerated the original 25\,mm layout targets for all test
events and verified exact event-wise agreement with the
original targets.

We use the same eight upstream reconstruction metrics as in
the main paper. Because photocathode areas, spacing, and spatial
coverage vary across layouts, the per-channel count scales
also differ. Therefore, methods should be compared within each
layout, rather than interpreting reductions in per-channel
errors across different layouts as direct improvements in
reconstruction accuracy.

\endgroup


\subsection{{Reconstruction Results and Analysis}}
\label{app:hr_layout_results}

\begin{figure}[!htbp]
    \centering
    \includegraphics[width=\linewidth]
    {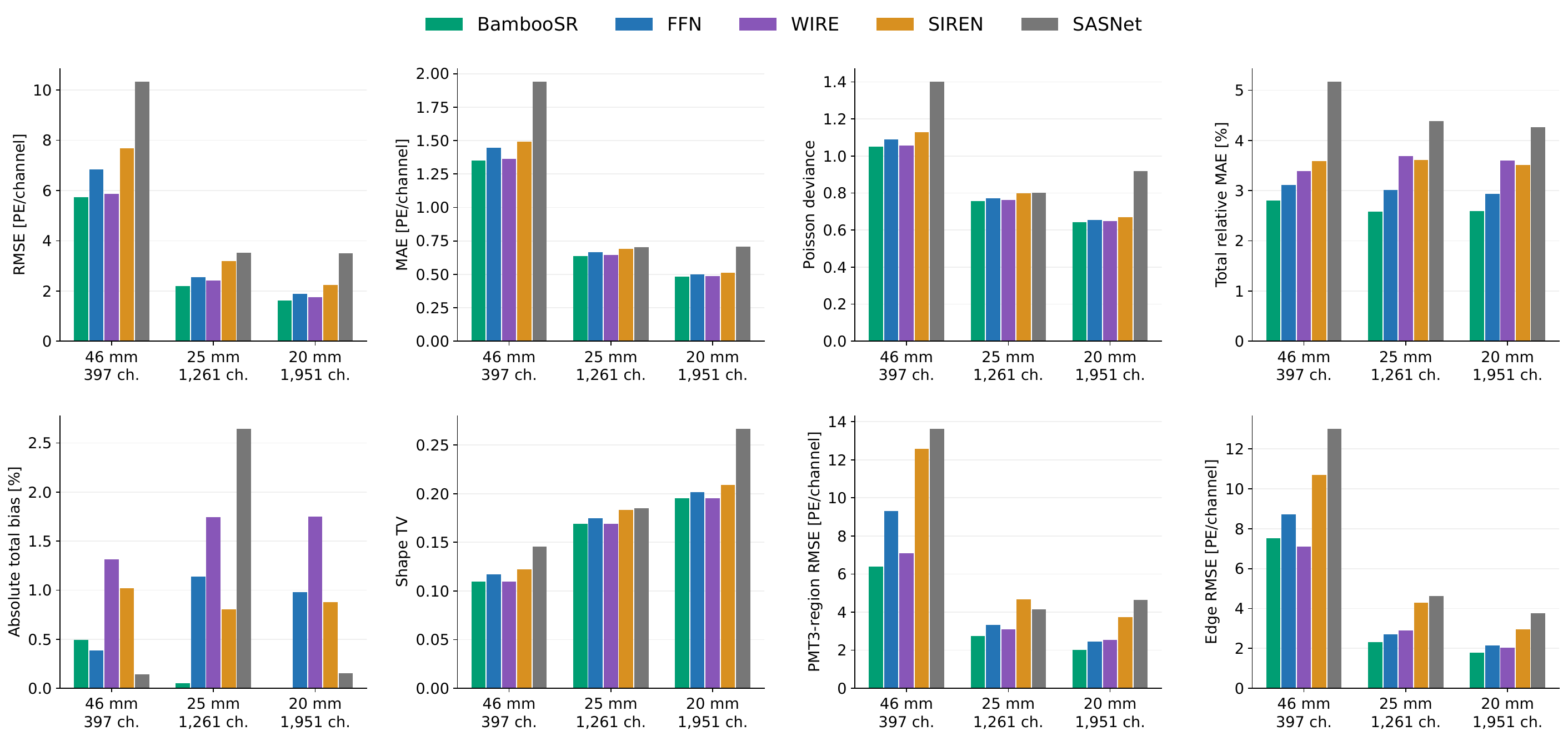}
    \caption{
    {
    Upstream reconstruction metrics of five INR methods across
    three HR output layouts. All methods use their original
    frozen checkpoints, without retraining or fine-tuning
    for the additional layouts.
    Lower values indicate better performance for all eight
    metrics. Each group compares methods within the same layout;
    errors across different layouts are not directly comparable
    because the count scales vary with photocathode area and
    spatial coverage.
    }
    }
    \label{fig:hr_layout_metrics}
\end{figure}

\begingroup

Figure~\ref{fig:hr_layout_metrics} summarizes the eight
reconstruction metrics of the five INR methods across the
three HR output layouts, with complete numerical results
reported in Table~\ref{tab:hr_layout_metrics}.
All models use their original frozen checkpoints, allowing
us to directly evaluate their ability to reconstruct HR
readouts under different photocathode geometries without
retraining.

\endgroup


\begin{table}[!htbp]
    \centering
    \caption{
    {
    Upstream reconstruction results across three HR output
    layouts. All metrics are lower-is-better.
    The best and second-best results within each layout are
    highlighted using green and light-green backgrounds,
    respectively.
    RMSE, MAE, and regional RMSE are reported in PE/channel;
    total relative MAE and absolute total bias are reported
    as percentages.
    }
    }
    \label{tab:hr_layout_metrics}
    \renewcommand{\arraystretch}{1.15}
    \setlength{\tabcolsep}{3pt}
    \resizebox{\linewidth}{!}{%
    \begin{tabular}{ll ccc ccc cc}
        \toprule
        \multirow{2}{*}{\textbf{HR layout}}
        & \multirow{2}{*}{\textbf{Method}}
        & \multicolumn{3}{c}{Pixel-level Fidelity}
        & \multicolumn{3}{c}{Event-level Fidelity}
        & \multicolumn{2}{c}{Challenging Regions} \\
        \cmidrule(lr){3-5}
        \cmidrule(lr){6-8}
        \cmidrule(lr){9-10}
        & &
        \makecell{RMSE$\downarrow$\\{[PE/ch]}}
        & \makecell{MAE$\downarrow$\\{[PE/ch]}}
        & \makecell{Poisson\\Dev.$\downarrow$}
        & \makecell{Total Rel.\\MAE$\downarrow$ [\%]}
        & \makecell{$|$Total Bias$|$\\$\downarrow$ [\%]}
        & \makecell{Shape\\TV$\downarrow$}
        & \makecell{PMT3 RMSE$\downarrow$\\{[PE/ch]}}
        & \makecell{Edge RMSE$\downarrow$\\{[PE/ch]}} \\
        \midrule


        \multirow{5}{*}{46 mm / 397}
        & \textbf{BambooSR}
            & \best{5.7265}
            & \best{1.3496}
            & \best{1.0507}
            & \best{2.7993}
            & 0.4948
            & \second{0.109907}
            & \best{6.3861}
            & \second{7.5139} \\

        & FFN
            & 6.8285
            & 1.4475
            & 1.0901
            & \second{3.1194}
            & \second{0.3852}
            & 0.117009
            & 9.3018
            & 8.7291 \\

        & WIRE
            & \second{5.8623}
            & \second{1.3628}
            & \second{1.0578}
            & 3.3862
            & 1.3146
            & \best{0.109401}
            & \second{7.1049}
            & \best{7.1127} \\

        & SIREN
            & 7.6825
            & 1.4915
            & 1.1296
            & 3.5858
            & 1.0179
            & 0.121975
            & 12.5692
            & 10.6919 \\

        & SASNet
            & 10.3310
            & 1.9405
            & 1.4010
            & 5.1727
            & \best{0.1396}
            & 0.145737
            & 13.6324
            & 13.0151 \\

        \midrule


        \multirow{5}{*}{25 mm / 1,261}
        & \textbf{BambooSR}
            & \best{2.1849}
            & \best{0.6375}
            & \best{0.7561}
            & \best{2.5803}
            & \best{0.0524}
            & \best{0.168823}
            & \best{2.7453}
            & \best{2.3109} \\

        & FFN
            & 2.5458
            & 0.6642
            & 0.7704
            & \second{3.0172}
            & 1.1390
            & 0.174766
            & 3.3268
            & \second{2.7127} \\

        & WIRE
            & \second{2.4107}
            & \second{0.6445}
            & \second{0.7623}
            & 3.6903
            & 1.7465
            & \second{0.169010}
            & \second{3.0956}
            & 2.8884 \\

        & SIREN
            & 3.1800
            & 0.6899
            & 0.7974
            & 3.6156
            & \second{0.8058}
            & 0.183462
            & 4.6688
            & 4.2962 \\

        & SASNet
            & 3.5279
            & 0.7026
            & 0.8007
            & 4.3864
            & 2.6447
            & 0.184999
            & 4.1435
            & 4.6173 \\

        \midrule


        \multirow{5}{*}{20 mm / 1,951}
        & \textbf{BambooSR}
            & \best{1.6302}
            & \best{0.4826}
            & \best{0.6438}
            & \best{2.5897}
            & \best{0.0062}
            & \second{0.195292}
            & \best{2.0055}
            & \best{1.7833} \\

        & FFN
            & 1.8945
            & 0.5004
            & 0.6546
            & \second{2.9359}
            & 0.9820
            & 0.201525
            & \second{2.4518}
            & 2.1328 \\

        & WIRE
            & \second{1.7565}
            & \second{0.4859}
            & \second{0.6479}
            & 3.6010
            & 1.7502
            & \best{0.195248}
            & 2.5280
            & \second{2.0461} \\

        & SIREN
            & 2.2499
            & 0.5131
            & 0.6707
            & 3.5115
            & 0.8787
            & 0.208969
            & 3.7501
            & 2.9447 \\

        & SASNet
            & 3.4923
            & 0.7074
            & 0.9192
            & 4.2649
            & \second{0.1525}
            & 0.266727
            & 4.6396
            & 3.7622 \\

        \bottomrule
    \end{tabular}%
    }
\end{table}


\begingroup

BambooSR achieves the best results in five of the eight metrics
across all three HR output layouts: RMSE, MAE, Poisson deviance,
total relative MAE, and PMT3-region RMSE. Most importantly,
RMSE, the primary metric for channel-level reconstruction
accuracy, is consistently the lowest across all three layouts.
Specifically, BambooSR achieves RMSE values of 5.727, 2.185,
and 1.630\,PE/channel on the 397-, 1,261-, and 1,951-channel
layouts, respectively, outperforming the second-best method,
WIRE, in every case.

The remaining metrics provide complementary information
about reconstruction quality. On the 397-channel layout,
WIRE achieves the best Shape TV and edge RMSE, while SASNet
achieves the lowest absolute total bias. On the original
1,261-channel layout, BambooSR achieves the best results
across all eight metrics. On the 1,951-channel layout, WIRE
achieves a marginally lower Shape TV, while BambooSR leads
in the other seven metrics. These differences highlight the
complementary roles of channel-level accuracy, normalized
spatial shape, total-signal consistency, and regional
reconstruction quality.

Overall, the results demonstrate that the same frozen BambooSR
model can be queried and integrated over HR photocathode regions
with different sizes and sampling densities, generating HR
readouts without retraining. In particular, BambooSR maintains
the lowest RMSE across all three evaluated layouts, including
both additional layouts not used during training. This supports
the applicability of its continuous signal representation to
the tested HR geometries, while validation across different
detector structures and model-specific detector responses
remains an important direction for future work.

\endgroup

\end{document}